\documentclass[journal,onecolumn]{IEEEtran}
\usepackage[T1]{fontenc}
\usepackage[utf8]{inputenc}
\usepackage{amsmath,amssymb,amsthm,mathtools,mathrsfs}
\usepackage{microtype,enumitem,xurl,cite,etoolbox}
\usepackage[hidelinks]{hyperref}
\AtBeginDocument{%
  \addtolength{\abovedisplayskip}{-1pt}%
  \addtolength{\belowdisplayskip}{-1pt}%
  \addtolength{\belowdisplayshortskip}{-1pt}%
}

\makeatletter
\expandafter\patchcmd\csname\string\proof\endcsname
  {\topsep6\p@\@plus6\p@\relax}
  {\topsep3\p@\@plus3\p@\relax}
  {}
  {\PackageError{manuscript}{Proof spacing patch failed}{}}
\makeatother
\newtheorem{theorem}{Theorem}
\newtheorem{proposition}{Proposition}
\newtheorem{lemma}{Lemma}
\newtheorem{corollary}{Corollary}
\theoremstyle{definition}

\newcommand{\R}{\mathbb R}
\newcommand{\E}{\mathbb E}
\newcommand{\dd}{\,\mathrm{d}}
\newcommand{\ii}{\mathrm{i}}
\newcommand{\ee}{\mathrm{e}}
\DeclareMathOperator{\supp}{supp}
\DeclareMathOperator{\dist}{dist}
\hypersetup{pdftitle={Support Asymptotics of the Capacity-Achieving Input Distribution for the Amplitude-Constrained Gaussian Channel via Heat Flow},pdfauthor={Longguang Li}}
\title{Support Asymptotics of the Capacity-Achieving Input Distribution for the Amplitude-Constrained Gaussian Channel via Heat Flow}
\author{Longguang~Li%
\thanks{Longguang Li is with the SJTU Paris Elite Institute of Technology,
Shanghai Jiao Tong University, Shanghai 200240, China
(e-mail: \href{mailto:llg9012@sjtu.edu.cn}{llg9012@sjtu.edu.cn}).}}
\begin{document}
\maketitle
\begin{abstract}
The capacity-achieving input distribution of the amplitude-constrained scalar
Gaussian channel is known to be discrete with finite support. In this paper,
we prove that its support cardinality is asymptotic to
$\frac{3}{4\pi}\bigl(\frac{3\pi}{2}\bigr)^{1/3}A^{4/3}$ as the normalized
peak amplitude $A$ tends to infinity, thus closing the asymptotic gap
between the previously derived lower and upper bounds. Along saturated
amplitudes, the analysis also yields the limiting spatial distribution of
the mass points and local asymptotic estimates for their probability masses.

To establish these asymptotics, we use Gaussian heat flow to connect the optimality conditions for the capacity-achieving input distribution with the spacing between its mass points. We apply the heat flow first to the input distribution and then to the logarithm of the resulting output density. The optimality conditions require the final function to achieve its minimum over the input interval at every mass point. Analyzing this constraint along the two heat evolutions yields an asymptotic law for the local spacing. Integrating the reciprocal spacing gives both the growth order and the exact leading coefficient of the support cardinality.
\end{abstract}

\section{Introduction}\label{sec:introduction}
In a scalar Gaussian channel, a peak-amplitude constraint restricts the
input to a bounded interval on every channel use. The channel capacity is
defined as the supremum of the mutual information between the input and
output over all input distributions supported on that interval.
The study of Gaussian channel capacity under amplitude constraints dates
back to Shannon's seminal paper~\cite{Shannon}, which derived capacity
bounds for a bandlimited Gaussian channel with a peak-power constraint.
This capacity problem is also closely related to that of optical intensity
channels~\cite{LapidothMoserWigger}. However, an explicit characterization
of the capacity for an arbitrary finite peak amplitude remains an open
problem~\cite{Smith,Dytso}.

Existing work on this capacity problem has mainly followed two lines.
The first concerns the structure of the capacity-achieving input
distribution. For the scalar channel, Smith~\cite{Smith} proved that this
distribution is unique, symmetric about the origin, and discrete with
finite support. Sharma and Shamai~\cite{SharmaShamai} studied the
transitions from two to three and from three to four mass points as the
peak amplitude increases. Dytso, Al, Poor, and Shamai~\cite{DytsoSphere}
characterized the threshold up to which the equiprobable distribution on
the two endpoints achieves capacity. For general amplitudes, Dytso, Yagli,
Poor, and Shamai~\cite{Dytso} established lower and upper bounds on the
support cardinality, and later work obtained sharper lower bounds at
capacity and related bounds for inputs operating near
capacity~\cite{Wang,NearOptimal}. These bounds complement the power-law
prediction of Abbott and Machta~\cite{Abbott} for the support cardinality
of the capacity-achieving distribution. More recently, Barletta and
Dytso~\cite{Transitions} proved local continuity of the locations and
probabilities of nonzero mass points and showed that local changes in
support cardinality are confined to the origin. Related structural
results have been obtained for quadrature Gaussian
channels~\cite{ShamaiBarDavid} and isotropic vector Gaussian
channels~\cite{RassouliVector}. In the second line of work,
McKellips~\cite{McKellips} derived an analytic upper bound on the capacity
of the amplitude-constrained scalar Gaussian channel. Subsequent work
established upper and lower bounds for optical intensity
channels~\cite{LapidothMoserWigger} and refined the scalar Gaussian
capacity upper bound~\cite{RassouliScalar}. Capacity bounds have also been
obtained for amplitude-constrained MIMO Gaussian
channels~\cite{DytsoMIMO} and MIMO optical intensity
channels~\cite{LiMoserWangWiggerMIMO}.

We follow the first line of work and study the support cardinality and the
locations and probabilities of mass points of the capacity-achieving input
distribution as the normalized peak amplitude $A$ tends to infinity. The
results most closely related to ours concern the growth of the support
cardinality. Dytso, Yagli, Poor, and Shamai~\cite{Dytso} obtained a lower
bound of $\Omega(A)$ and an upper bound of $O(A^2)$. Wang, Barletta, and
Dytso~\cite{Wang} improved the lower bound to
$\Omega(A\sqrt{\log A})$. For inputs operating near capacity, Barletta and
Dytso~\cite{NearOptimal} bounded the minimum support cardinality in terms
of the allowed gap to capacity. For the capacity-achieving distribution
itself, Abbott and Machta~\cite{Abbott} used a continuum approximation to
the entropy to predict growth proportional to $A^{4/3}$. In this paper, we
prove that the support cardinality is asymptotic to
$\frac{3}{4\pi}\bigl(\frac{3\pi}{2}\bigr)^{1/3}A^{4/3}$,
thus closing the asymptotic gap between the earlier lower and upper bounds.
Independently of the present work, Firdaus, Barletta, and Dytso~\cite{FirdausBarlettaDytso} established a
lower bound of order $A^{4/3}$ on the support cardinality. Fan, Zou, Gao,
and Wang~\cite{FanZouGaoWang} obtained the same leading asymptotics of
the support cardinality, including the exact coefficient. Both works use AI
assistance in developing their proofs. The present proof also draws on
AI-generated arguments, as described in the statement on AI assistance.

Our proof begins by determining how the spacing between consecutive mass
points varies across the input interval. Our approach uses two
Gaussian heat evolutions, the first from the input distribution to the
output density and the second starting from the logarithm of that density.
The channel optimality condition requires the final function to attain its
minimum over the input interval at every mass point. We first analyze
saturated amplitudes, for which the output density has the maximum number
of simple critical points permitted by the support cardinality. Estimates
for the local gaps and masses give a sinusoidal approximation to the
spatial derivative away from the origin and endpoints, with one period
per gap. We propagate this approximation through both heat stages,
including the change caused by taking the logarithm between them. The
terminal minima then force a limiting phase shift of half a period.
Combining this phase constraint with heat attenuation gives a local
relation between neighboring reciprocal gap lengths. Summing the corresponding
changes in their cubes yields the cube-root dependence on the distance to the nearer
endpoint, which determines the support cardinality. The main results
are summarized as follows.
\begin{enumerate}
\item We determine both the $A^{4/3}$ growth order and the exact leading
coefficient for arbitrary amplitudes tending to
infinity. We first integrate the reciprocal gap length along saturated
amplitudes. A comparison with two bracketing saturated amplitudes then
extends the cardinality formula to all sufficiently large amplitudes.
\item Along saturated amplitudes, we determine the limiting spatial
distribution of the mass points. The location of a uniformly chosen mass
point, divided by $A$, converges in distribution to a law whose density
is proportional to the cube root of the distance to the nearer endpoint
of the rescaled input interval.
\item Along the same amplitudes, we determine the leading behavior of the
probability assigned to an interior mass point. This probability is asymptotic to
the length of the gap on its right divided by the length of the input
interval. The estimate is uniform over mass points whose distances from
the origin and both endpoints are at least a fixed positive fraction of
$A$.
\end{enumerate}

We end this section with the \hyperref[sec:notation]{notation} used
throughout the paper. Section~\ref{sec:main-results} formulates the problem
and states the main results. Section~\ref{sec:structure} establishes the
support geometry, root motion, and mass comparisons used in the heat-flow
analysis. Section~\ref{h:section} develops the local spacing estimates and
follows the phase and attenuation through the two heat evolutions.
Section~\ref{sec:support-asymptotics} derives the support cardinality and the
spatial and probability limits, including the comparison with saturated
amplitudes needed to extend the cardinality result to all amplitudes.
Section~\ref{sec:conclusion} concludes the paper. Appendix~\ref{app:canonical-estimates} establishes the uniform
bounds used throughout the analysis. Appendices~\ref{app:variation-proof}
and~\ref{app:translation-proof} prove the zero-counting and translated-contact
lemmas. Appendix~\ref{app:root-motion-proof} establishes the locations
and motion of the ordinary roots. Appendices~\ref{app:depth}--\ref{app:window-proof}
give the spacing, mass, and counting estimates, while
Appendices~\ref{app:initial-comb}--\ref{app:frequency-field} develop the
heat-flow and phase estimates used to derive the support asymptotics.

\subsection*{Notation}\label{sec:notation}
\begingroup
\setlength{\abovedisplayskip}{4pt plus 1pt minus 1pt}
\setlength{\belowdisplayskip}{4pt plus 1pt minus 1pt}
\setlength{\abovedisplayshortskip}{2pt plus 1pt minus 1pt}
\setlength{\belowdisplayshortskip}{2pt plus 1pt minus 1pt}
Throughout the paper, we use natural logarithms and measure information in
nats. Integrals are over $\R$ unless specified, with $\dd x$ denoting
Lebesgue measure. For a probability density $\rho$, the differential entropy is
\begin{equation}\label{eq:notation-entropy}
 \mathcal H(\rho)=-\int\rho(y)\log\rho(y)\dd y,
\end{equation}
when the integral is defined, with $0\log0=0$. If $Y$ has marginal density
$\rho_Y$ and conditional density $\rho_{Y|X}$ given $X$, the mutual information is
\begin{equation}\label{eq:mutual-information}
 I(X;Y)=\E\log\frac{\rho_{Y|X}(Y\mid X)}{\rho_Y(Y)},
\end{equation}
with expectation under the joint law of $X$ and $Y$.

For measures, $\delta_x$ is unit mass at $x$, $|\nu|$ is the total variation
measure of $\nu$, and $\rightharpoonup$ denotes weak convergence of finite measures
against bounded continuous functions. The Kronecker delta $\delta_{ij}$ equals
$1$ if $i=j$ and $0$ otherwise. For a set $E$, $\mathbf1_E$ is its indicator, and the distance from
$x$ to $E$ is
\begin{equation}
 \dist(x,E)=\inf_{y\in E}|x-y|.
\end{equation}
We write $|I|$ for the length of an interval $I$.
For $a\in\R$, we write $(a)_\pm=\max\{\pm a,0\}$.

We write vectors and matrices in boldface, as in $\mathbf v$ and
	$\mathbf M$, respectively. For operators we use sans-serif type, as in the
heat operator $\mathsf P_t$, whose Gaussian kernel for $t>0$ is
\begin{equation}
 \phi_t(x)=(2\pi t)^{-1/2}\ee^{-x^2/(2t)}.
\end{equation}
It acts on a measure $\nu$ by convolution,
\begin{equation}
 \mathsf P_t\nu(x)=\int\phi_t(x-y)\,\nu(\dd y).
\end{equation}
For functions, $\mathsf P_tu=\mathsf P_t(u\dd x)$. The integrals converge
absolutely for locally integrable $u$ of polynomial growth and measures
with $|\nu|([-R,R])$ of polynomial growth in $R$. We set $\phi=\phi_1$ and
take $\mathsf P_0$ to be the identity.

Primes denote spatial derivatives unless another variable is specified.

We write $\|u\|_p$ for the $L^p(\R)$ norm with respect to Lebesgue
measure. For $p=2$, the corresponding inner product is
\begin{equation}
 \langle u,v\rangle_{L^2}=\int u\overline v\,\dd x.
\end{equation}
The $C^m(K)$ norm takes the maximum of the supremum norms of derivatives
on $K$ of total order at most $m$, including mixed derivatives.
For a real function $u$ on $E$, its oscillation is
\begin{equation}
 \operatorname{osc}_E u=\sup_Eu-\inf_Eu.
\end{equation}

With $\ii^2=-1$, the Fourier transform of an integrable $u$ is
\begin{equation}\label{eq:notation-fourier}
 \widehat u(\xi)=\int \ee^{-\ii x\xi}u(x)\dd x.
\end{equation}
The inverse transform of an integrable $v$ is
\begin{equation}
 \mathsf F^{-1}v(x)=\frac{1}{2\pi}\int \ee^{\ii x\xi}v(\xi)\dd\xi.
\end{equation}
Both extend to $L^2(\R)$ and satisfy
\begin{equation}
 \|\widehat u\|_2^2=2\pi\|u\|_2^2.
\end{equation}

In estimates, $c,C>0$ may vary between occurrences and are independent of
the amplitude and admissible reference point unless stated otherwise.
Subscripts indicate dependence on fixed parameters. We write $a\asymp b$
when $cb\le a\le Cb$. In $O$ and $o$ estimates, fixed parameters are held
constant in the indicated limit.
\par\endgroup

\section{Problem formulation and main results}\label{sec:main-results}
Consider the scalar additive Gaussian channel
\begin{equation}\label{eq:channel}
 Y=X+Z,
\end{equation}
where $Z\sim\mathcal N(0,1)$ is independent of $X$. The input satisfies
$|X|\le A$ almost surely for a prescribed peak amplitude $A>0$. For a probability law $P$ supported on $[-A,A]$,
let $X$ have law $P$. The output then has density $\phi*P$. Since the
conditional output density is a translate of $\phi$, its entropy is
$\frac{1}{2}\log(2\pi \ee)$. Thus the capacity is given by
\begin{align}
 \mathcal C(A)
 &=\sup_{P:\,\supp P\subset[-A,A]}I(X;Y)
       \label{eq:capacity-mutual-information}\\
 &=\sup_{P:\,\supp P\subset[-A,A]}
   \left\{\mathcal H(\phi*P)-\frac{1}{2}\log(2\pi \ee)\right\}.
       \label{eq:capacity}
\end{align}
Smith~\cite{Smith} proved that the capacity-achieving input distribution
$P_A^\star$ is unique, symmetric, and finitely supported. To see that $A$ belongs to its support, suppose instead that its largest
mass point is strictly smaller than $A$. A sufficiently small positive
translation would then preserve the input constraint and produce a distinct
input law with the same output entropy, contradicting uniqueness.
Symmetry gives the mass point at $-A$.

Write $\rho_A=\phi*P_A^\star$ for the output density, and enumerate the
mass points as
\begin{equation}\label{eq:ordered-mass-points}
 -A=x_1<\cdots<x_{n(A)}=A,
\end{equation}
where $n(A)$ is the support cardinality. The probability assigned to $x_i$
is $p_i=P_A^\star(\{x_i\})$. We suppress the dependence on $A$ in
indexed quantities such as $x_i$ and $p_i$. To record locations separately
from their probabilities, define the counting measure
\begin{equation}\label{eq:counting-measure-definition}
 N_A=\sum_{i=1}^{n(A)}\delta_{x_i}.
\end{equation}
For a Borel set $B\subseteq\R$, $N_A(B)$ counts each mass point in $B$
once. In particular, $N_A([-A,A])=n(A)$.

\subsection{Support cardinality, spacings, and probabilities}
We express the local spacing through its reciprocal. For $1\le i<n(A)$,
let $g_i=x_{i+1}-x_i$ and define its frequency by
\begin{equation}\label{eq:gap-frequency-definition}
 q_i=\frac{2\pi}{g_i}.
\end{equation}
The corresponding piecewise constant function on $[-A,A]$ is
\begin{equation}\label{eq:piecewise-frequency-definition}
 q_A(x)=
 \begin{cases}
  q_i,&x_i\le x<x_{i+1},\quad 1\le i<n(A),\\
  q_{n(A)-1},&x=A.
 \end{cases}
\end{equation}
Thus $q_A$ uses the gap to the right at each interior mass point and the
last gap at $A$. Each gap contributes $2\pi$ to its integral, so integrating
$q_A$ determines the support cardinality.

The cardinality result below holds as $A\to\infty$ without further
restriction. The finer spatial and probability limits are proved along the following
class of amplitudes. We call $A$ \emph{saturated} if $\rho_A'$ has exactly
$2n(A)-1$ real zeros, all of which are simple. Set
$c_\star=\frac{3\pi}{2}$ and define
\begin{equation}\label{eq:limiting-frequency}
 q_\star(u)=\bigl(c_\star(1-|u|)\bigr)^{1/3},\qquad -1\le u\le1.
\end{equation}
The following theorem identifies $q_\star$ as the limit of the rescaled
frequency $A^{-1/3}q_A(Au)$.

\begin{samepage}
\begin{theorem}[Leading support asymptotics]
As $A\to\infty$, the support cardinality satisfies\label{thm:main}
\begin{equation}\label{eq:cardinality}
 n(A)=\frac{3c_\star^{1/3}}{4\pi}A^{4/3}+o(A^{4/3}).
\end{equation}
Along saturated amplitudes, the rescaled frequency converges in
$L^1([-1,1])$ to $q_\star$, namely,
\begin{equation}\label{eq:frequency-l1}
 \int_{-1}^1|A^{-1/3}q_A(Au)-q_\star(u)|\dd u\longrightarrow0.
\end{equation}
\end{theorem}
\end{samepage}
\begin{proof}
The proof first treats saturated amplitudes. Section~\ref{sec:structure}
establishes the support geometry used to follow the two heat evolutions
in Section~\ref{h:section}. The terminal contacts prescribe a half-period
phase increase. The resulting signed integral of the logarithmic amplitude
derivative, combined with the attenuation identity, gives \eqref{eq:window-frequency-growth}, whose error is bounded
independently of the scaled interval length. Section~\ref{sec:support-asymptotics}
sums this estimate at steps equal to a fixed multiple of the local frequency
and lets that multiple tend to infinity. This determines the cubed
frequency as a function of the distance to the nearer endpoint. The interval count
\eqref{f:intervalcount} controls the integral near the origin and both
endpoints. This gives \eqref{eq:frequency-l1}, whose integral yields
\eqref{eq:cardinality} along saturated amplitudes. The comparison result
\eqref{eq:transfer-all-limit} extends the cardinality limit to all amplitudes.
\end{proof}

The same frequency limit determines the spatial distribution of the mass
points. Away from the origin and endpoints, the uniform frequency limit
also determines individual gap lengths through
\eqref{eq:gap-frequency-definition}.
\begin{corollary}\label{cor:spatial}
As $A\to\infty$ through saturated amplitudes, the rescaled counting measures
satisfy
\begin{equation}\label{eq:density}
 A^{-4/3}\sum_{i=1}^{n(A)}\delta_{\frac{x_i}{A}}
 \rightharpoonup\frac{q_\star(u)}{2\pi}\dd u
\end{equation}
on $[-1,1]$. For every fixed $0<\varepsilon<\frac{1}{2}$, the individual
gap frequencies satisfy
\begin{equation}\label{eq:gaps}
 q_i=A^{1/3}q_\star\bigl(\frac{x_i}{A}\bigr)(1+o(1)),
 \qquad \varepsilon\le\frac{|x_i|}{A}\le1-\varepsilon,
\end{equation}
uniformly over the indicated indices $1\le i<n(A)$.
\end{corollary}
\begin{proof}
Subsection~\ref{sec:spatial-probabilities} derives \eqref{eq:density} from the interval-count
limit \eqref{eq:interval-count-limit} and \eqref{eq:gaps} from the uniform
frequency limit \eqref{g:frequency}.
\end{proof}

The measures on the left of \eqref{eq:density} assign equal weight to
all mass points. Normalizing each measure by its total mass and using
\eqref{eq:cardinality} gives the limiting density
$\frac{2}{3}(1-|u|)^{1/3}$ for the rescaled location of a mass point chosen
uniformly from the support. The next result describes the probabilities
assigned by the capacity-achieving input distribution itself.
\begin{corollary}\label{cor:probabilities}
For every fixed $0<\varepsilon<\frac{1}{2}$, as $A\to\infty$ through
saturated amplitudes,
\begin{equation}\label{eq:probabilities}
 p_i=\frac{\pi}{A^{4/3}q_\star\bigl(\frac{x_i}{A}\bigr)}(1+o(1)),
 \qquad \varepsilon\le\frac{|x_i|}{A}\le1-\varepsilon,
\end{equation}
uniformly over the indicated mass points.
\end{corollary}
\begin{proof}
The proof in subsection~\ref{sec:spatial-probabilities} combines the local mass estimate
\eqref{eq:bulk-mass-coefficient} with the total mass estimate
\eqref{eq:canonical-total-mass}.
\end{proof}

\section{Optimality and support geometry}\label{sec:structure}\label{f:optimization}
We normalize the optimality condition and compare the resulting contact
function with its translates. Their zero counts determine the ordering
of gaps and masses and the motion of the heat-flow critical points.
Integrating the first heat equation over half-gaps then relates the input
masses to the output density, providing the geometric estimates used in
the spacing analysis.

\subsection{The normalized optimality condition}\label{sec:normalized-optimality}
For a fixed amplitude $A$, write $\rho=\rho_A$ and $n=n(A)$. We suppress the amplitude dependence in the
normalized measure and functions introduced below. The subscript $A$ is
retained when different amplitudes must be distinguished. We first express the
channel optimality condition in a form adapted to the heat equation. Define
\begin{equation}\label{eq:mass-normalization}
 m_A:=\ee^{\mathcal H(\rho)}=\ee^{\mathcal C(A)+(1/2)\log(2\pi \ee)},
\end{equation}
where \eqref{eq:capacity} is evaluated at $P_A^\star$, and scale the
capacity-achieving input law by this factor,
\begin{equation}\label{eq:normalized-input-measure}
 \mu:=m_AP_A^\star=\sum_{i=1}^n a_i\delta_{x_i}.
\end{equation}
Here $a_i=m_Ap_i$, and we call the atoms of $\mu$ \emph{sources} when
viewing $\mu$ as the initial measure of the heat evolution.

Let $f_t=\mathsf P_t\mu$ for $t>0$. Since the channel noise density is
$\phi=\phi_1$, the value at time one is $f=f_1=m_A\rho$.
The second heat evolution starts from $v=\log f$ and ends at
$h_A=\mathsf P_1v$. Thus the two stages are related by
\begin{equation}\label{eq:two-stage-heat-flow}
 \mu \;\xrightarrow{\ \mathsf P_1\ }\; f
     \;\xrightarrow{\ \log\ }\; v
     \;\xrightarrow{\ \mathsf P_1\ }\; h_A.
\end{equation}
The normalization $m_A$ makes $h_A$ vanish at every mass point.
The optimality condition gives the following sign properties. We call a zero
of $h_A$ in $[-A,A]$ a \emph{contact}.

\begin{proposition}[{[\citen{Smith}], [\citen{Transitions}]}]\label{f:optimizer}
The function $h_A$ is real analytic on $\R$ and nonnegative on $[-A,A]$.
It vanishes at every mass point and is strictly negative outside
$[-A,A]$. Its derivative vanishes at
every interior contact and satisfies
\begin{equation}\label{eq:terminal-endpoint-slopes}
 h_A'(-A)>0>h_A'(A).
\end{equation}
\end{proposition}
\begin{proof}
Since $v=\log m_A+\log\rho$, Eqs.~\eqref{eq:mass-normalization}
and \eqref{eq:two-stage-heat-flow} give
\begin{equation}\label{eq:terminal-information-gap}
 h_A(x)=\mathcal C(A)
 -\int\phi(y-x)\log\frac{\phi(y-x)}{\rho(y)}\dd y.
\end{equation}
The integral is the marginal information density. Smith's optimality
condition and analyticity result~\cite{Smith} give the nonnegativity of
$h_A$ on $[-A,A]$, equality at every mass point, and real analyticity.
Every interior contact is therefore a differentiable local minimum, so
$h_A'$ vanishes there.

The endpoint inequalities \eqref{eq:terminal-endpoint-slopes} also appear
in Barletta and Dytso~\cite{Transitions}. We derive them together with a
slope estimate needed before terminal time. For $X\sim P_A^\star$, define
the posterior mean by
\begin{equation}
 m_{\mathrm p}(y)=\E[X\mid Y=y].
\end{equation}
Differentiating the finite Gaussian mixture $f=m_A\rho$ then yields
\begin{equation}\label{eq:log-output-score}
 v'(y)=m_{\mathrm{p}}(y)-y.
\end{equation}
The posterior law assigns positive probability to both endpoints, since
$p_1\phi(y+A)>0$ and $p_n\phi(y-A)>0$. Consequently
\begin{equation}\label{eq:posterior-mean-bounds}
 -A<m_{\mathrm{p}}(y)<A,\qquad y\in\R.
\end{equation}
In particular, \eqref{eq:log-output-score} implies
\begin{equation}\label{eq:score-linear-bound}
 |v'(y)|\le A+|y|.
\end{equation}
This bound permits differentiation under the Gaussian expectation and gives
\begin{equation}\label{eq:heat-exterior-slope}
 (\mathsf P_s v)'(x)=\E\,m_{\mathrm{p}}(x+\sqrt{s}Z)-x<A-x,
 \qquad s\ge0.
\end{equation}
Taking $s=1$ and $x=A$ proves $h_A'(A)<0$. Evenness then gives
\begin{equation}
 h_A'(-A)=-h_A'(A)>0,
\end{equation}
which completes \eqref{eq:terminal-endpoint-slopes}.
For $x>A$, \eqref{eq:heat-exterior-slope} gives $h_A'(x)<0$.
Together with $h_A(A)=0$, this implies $h_A(x)<0$ on $(A,\infty)$.
Evenness gives the corresponding conclusion on $(-\infty,-A)$.
\end{proof}

We now use a single time variable to follow the spatial derivatives
through the two evolutions. Set
\begin{equation}\label{h:joined-signal}
 u(t,x)=\begin{cases}
 (\mathsf P_t\mu)'(x),&0<t\le1,\\
 (\mathsf P_{t-1}v)'(x),&1<t\le2.
 \end{cases}
\end{equation}
The bound \eqref{eq:score-linear-bound} also allows us to commute the
spatial derivative with the second-stage Gaussian convolution,
\begin{equation}\label{eq:second-stage-derivative}
 (\mathsf P_{t-1}v)'=\mathsf P_{t-1}v',\qquad 1<t\le2.
\end{equation}
The heat equation for the Gaussian kernel therefore gives
\begin{equation}\label{eq:stage-heat-equation}
 u_t=\frac{1}{2}u_{xx},\qquad t\in(0,1)\cup(1,2),\quad x\in\R.
\end{equation}
At time one, the left trace is $f'$ and the right trace is $v'=f'/f$.
Because $f>0$, these traces have the same zeros, multiplicities, and signs.
Whenever an estimate spans time one, we include both traces and take time
derivatives separately on each stage. At terminal time,
\eqref{h:joined-signal} gives $u(2,\cdot)=h_A'$, whose endpoint signs are
specified by \eqref{eq:terminal-endpoint-slopes}. We call a time $t<2$
\emph{preterminal}. At a fixed time on either stage, $G$ denotes the
corresponding heat potential, with $G=\mathsf P_t\mu$ on the first stage
and $G=\mathsf P_{t-1}v$ on the second. Thus $u(t,\cdot)=G'$.

The preceding construction applies at a fixed amplitude. To study its
behavior as $A$ increases, we need bounds on the initial measure $\mu$
and the logarithmic density $v$ that are uniform in $A$.
\begin{samepage}
\begin{proposition}
There\label{f:canonical} is an absolute constant $C$ such that $\ee^{-2}\le f\le \ee$ on
$[-A,A]$ and $0<f\le \ee$ on $\R$. The normalized measure satisfies
\begin{equation}\label{eq:canonical-unit-mass}
 \sup_y\mu([y,y+1])\le C,
\end{equation}
and its total mass satisfies
\begin{equation}\label{eq:canonical-total-mass}
 0\le m_A-2A\le C.
\end{equation}
For every integer $r\ge0$, there is a constant $C_r$, independent of $A$,
such that
\begin{equation}\label{eq:canonical-log-derivatives}
 |v^{(r)}(y)|\le C_r\{1+\dist(y,[-A,A])^2\}.
\end{equation}
\end{proposition}
\end{samepage}
\begin{proof}
See Appendix~\ref{app:canonical-estimates}.
\end{proof}

\subsection{Zeros and translated contacts}\label{f:geometry}
The contact condition gives zeros of $h_A$ at the mass points. To
compare different mass points, we will also count the zeros forced by
common sites of the support and a translate of that support. The first
lemma supplies the bounds needed for both comparisons.

For a nonzero real analytic function $b$, let $\mathcal Z(b)$ denote
the number of its real zeros, counted with multiplicity. For a signed
atomic measure $\nu$, let $\mathcal V(\nu)$ be the supremum of the
numbers of sign changes in finite ordered lists of its nonzero
coefficients. If $\nu=b\dd x$, use the nonzero values of $b$ at ordered
Lebesgue points instead. We also write $\mathcal V(b)=\mathcal V(b\dd x)$.
For continuous $b$, this is the usual number of sign changes. These
counts are allowed to be infinite until a finite bound is proved.

\begin{lemma}\label{f:variation}
Let $\lambda_1<\cdots<\lambda_r$ be real and let $m_1,\ldots,m_r$ be
positive integers. Every nonzero real linear combination of the functions
\begin{equation}
 x^k \ee^{\lambda_jx},\qquad 1\le j\le r,\quad 0\le k<m_j
\end{equation}
has at most $\sum_{j=1}^r m_j-1$ real zeros, counted with multiplicity.
For either kernel $K(x,y)=\ee^{xy}$ or $K(x,y)=\phi_t(x-y)$, $t>0$,
the determinant at strictly increasing row and column sites\footnote{The row
sites $x_i$ and column sites $y_j$ are the evaluation points of the first and
second arguments, respectively.} satisfies
\begin{equation}
 \det\bigl[K(x_i,y_j)\bigr]_{i,j=1}^n>0.
\end{equation}
The same conclusion holds when repeated sites form complete
confluent blocks.\footnote{At a site repeated $m$ times, the block uses
derivatives of orders $0$ through $m-1$, in that order, in $x$ for rows
and in $y$ for columns.}

Let $\nu$ be a nonzero signed measure with finite support or with a
density of polynomial growth. If $\mathcal V(\nu)<\infty$, then for every
$t>0$ the function $\mathsf P_t\nu$ is not identically zero and satisfies
\begin{equation}\label{eq:gaussian-variation-bound}
 \mathcal Z(\mathsf P_t\nu)\le\mathcal V(\nu).
\end{equation}
\end{lemma}
\begin{proof}
See Appendix~\ref{app:variation-proof}.
\end{proof}

The following zero counts link the initial Gaussian mixture to the
terminal contact function. The multiplicity of a nonzero interior mass
point will determine the sign of the terminal curvature there.

\begin{proposition}\label{f:contacts}
Each stage derivative has at most $2n-1$ real zeros with multiplicity,
and $\mathcal Z(h_A)\le2n$. Every nonzero interior mass point is
a double zero of $h_A$.
\end{proposition}
\begin{proof}
The terminal zero bound and the double-zero assertion are due to
Barletta and Dytso~\cite{Transitions}: \eqref{eq:terminal-information-gap}
identifies $h_A$ with the negative of their contact function. We prove
the derivative bound throughout both heat stages. For $0<t\le1$,
termwise differentiation of the mixture gives
\begin{equation}\label{eq:mixture-spatial-derivative}
 (\mathsf P_t\mu)'(x)=\frac{\ee^{-x^2/(2t)}}{t\sqrt{2\pi t}}
 \sum_i a_i(x_i-x)\ee^{-x_i^2/(2t)}\ee^{x_ix/t}.
\end{equation}
In \eqref{eq:mixture-spatial-derivative} the sum has $n$ distinct exponents
and linear coefficients, so the exponential-polynomial bound in
Lemma~\ref{f:variation} gives at most $2n-1$ real zeros.
At the join, $v'=f'/f$ has the same zeros as $f'$, with the same
multiplicities, because $f>0$. For $1<t\le2$, the stage derivative is
$\mathsf P_{t-1}v'$. Its input $v'$ has at most linear growth by
\eqref{eq:log-output-score}. Applying \eqref{eq:gaussian-variation-bound}
bounds the number of zeros by the number of sign changes of $v'$, hence by $2n-1$.
\end{proof}

The preceding count compares the support with the zeros of one
function. To compare the gaps and masses, we instead translate the
support and subtract the two contact functions. A common mass point
forces a zero of this difference, whereas a mass point belonging to
only one support prescribes its sign. Comparing these forced zeros
with the sign changes of the translated measure gives the following
restriction.
\begin{samepage}
\begin{lemma}
For\label{f:translation} $0<h<2A$, let $\mathsf T_h$ denote translation
of a measure, defined by
\begin{equation}
 (\mathsf T_h\nu)(E)=\nu(E-h).
\end{equation}
Set $\nu_h=\mathsf T_h\mu-\mu$ and define the corresponding difference of
contact functions by
\begin{equation}
 d_h(x)=h_A(x-h)-h_A(x).
\end{equation}
Let $k$ be the number of sites common to $\supp\mu$ and
$\supp\mathsf T_h\mu$, including sites where the coefficient of $\nu_h$
is zero. Let $\nu_h^{\mathrm{ns}}$ be the restriction of $\nu_h$ to
sites in exactly one of these supports. Then
\begin{equation}\label{f:deficit}
 2k+\mathcal V(\nu_h^{\mathrm{ns}})-2\le\mathcal Z(d_h)\le \mathcal V(\nu_h).
\end{equation}
Moreover, the total deficit satisfies
\begin{equation}
 2k+\mathcal V(\nu_h^{\mathrm{ns}})-\mathcal V(\nu_h)\in\{0,2\}.
\end{equation}
Here a block of shared sites means a maximal consecutive group of
common sites in the ordered union of the two supports. Every such block
has a nonshared site on either side. A block not fixed by reflection
about $\frac{h}{2}$ consists of one site whose nonzero coefficient has
the opposite sign to both bounding coefficients. If any block is fixed by
reflection, the total deficit is two. Such a block is either a singleton
at $\frac{h}{2}$ with zero coefficient, or a pair whose two coefficients
alternate in sign with the two bounding coefficients.
For either preterminal potential $G$, the off-center zeros of $G(x-h)-G(x)$
are simple. Its central zero has order at most three and is simple if
the total deficit equals two. In the latter case, if $\frac{h}{2}$ belongs
to neither support, it is also a simple zero of the terminal
difference $d_h$.
\end{lemma}
\end{samepage}
\begin{proof}
See Appendix~\ref{app:translation-proof}.
\end{proof}

\subsection{Ordering, motion, and masses}
We first use Lemma~\ref{f:translation} to compare successive gaps and
masses. Translating the support by a gap length makes the right endpoint
of that gap a shared site. The signs of the neighboring nonshared
coefficients then determine which of the original and translated sites
comes first, and hence which of the adjacent gaps is larger.
\begin{proposition}\label{f:ordering}
The gap lengths increase strictly as their midpoints move away from the
origin. More precisely, on the nonnegative half-axis,
\begin{equation}\label{eq:gap-order}
 g_i<g_{i+1},\qquad 1\le i\le n-2,\quad x_i+x_{i+1}\ge0.
\end{equation}
The masses satisfy $a_i<a_{i+1}$ for $1\le i<n$ with $x_i\ge0$.
Symmetry gives the corresponding order on the negative half-axis.
\end{proposition}
\begin{proof}
Consider a gap with $x_i>0$, and translate by $h=g_i$. Its right
endpoint $c=x_{i+1}=x_i+h$ is a shared site. We first show that its
shared block is not fixed by reflection about $\frac{h}{2}$. Such a
block would also contain the reflected site $-x_i$. The original mass
point $x_i$ lies strictly between $-x_i$ and $c$. If $x_i$ were
nonshared, it would separate the two sites into different blocks. If it
were shared, the fixed block would contain at least three sites.
Both conclusions contradict the fixed-block description in
Lemma~\ref{f:translation}. Thus the block at $c$ is a nonfixed
singleton. By the same lemma, its coefficient is nonzero and has the
opposite sign to both bounding nonshared coefficients.

Immediately to the left of $c$, the nearest original and translated
sites are $c-g_i$ and $c-g_{i-1}$, respectively. To its right, the
nearest translated site is $c+g_i$, and the nearest original site is
$c+g_{i+1}$ if $c<A$. On either side a tie would give a shared site
adjacent to $c$, which the singleton property excludes. Thus the left
neighbor has positive coefficient exactly when $g_{i-1}<g_i$. For
$c<A$, the right neighbor has positive coefficient exactly when
$g_i<g_{i+1}$.

For the outermost such gap, $c=A$, and the right neighbor belongs only
to the translated support. Its coefficient is positive. The left
neighbor must therefore also have positive coefficient, which gives
$g_{i-1}<g_i$. This inequality makes the right neighbor positive in the
comparison for the next gap inward. Repeating the argument proves
\eqref{eq:gap-order}, including the comparison with the central gap
when its midpoint is zero. The coefficient at each shared singleton is
$a_i-a_{i+1}$ and is negative, proving the mass inequality for $x_i>0$.

It remains to compare masses when zero is a mass point. Let $b$ be
its positive neighbor and translate by $h=b$. The shared sites $0,b$
are consecutive in the union and are interchanged by reflection, so
they form a fixed block by Lemma~\ref{f:translation}. If there is
a mass point beyond $b$, \eqref{eq:gap-order} places it
strictly beyond $2b$. Thus the sites bounding the block are $-b$ and
$2b$, with negative and positive coefficients, respectively. By
Lemma~\ref{f:translation}, the two signs inside this fixed block must
then be positive and negative. The coefficient at zero is
$\mu(\{b\})-\mu(\{0\})$, which proves the remaining mass inequality.
\end{proof}

We next use these orderings to locate and follow the critical points of
the heat potentials. Let $x_+$ be the smallest positive mass point.
For consecutive nonnegative mass points $b<c$, put $m=\frac{b+c}{2}$.
We call $(b,m)$ and $(m,c)$ \emph{ordinary half-cells}, omitting
$(0,m)$ when $b=0$. Reflection defines the negative ordinary half-cells.
The following proposition shows that each such half-cell contains one
simple zero of the stage derivative before terminal time. We call this
zero an \emph{ordinary root} and use its limiting position at terminal
time. The interval between consecutive ordinary roots on the same side
of the origin is called an \emph{ordinary lobe}.

\begin{samepage}
\begin{proposition}
Before\label{f:roots} terminal time the stage derivative is negative at every positive
mass point and positive at every positive gap midpoint. At every such
time, each positive ordinary half-cell contains exactly one simple zero
of the derivative.
The corresponding critical point of the potential is a minimum in $(b,m)$
and a maximum in $(m,c)$.

Each positive ordinary root moves strictly toward the origin before terminal
time. If $r(t)$ denotes its position, then
\begin{equation}\label{eq:root-velocity}
 r'(t)=-\frac{u''(t,r(t))}{2u'(t,r(t))}\ne0,\qquad t\in(0,1)\cup(1,2),
\end{equation}
where $u$ is the stage derivative defined in \eqref{h:joined-signal}.
The one-sided velocities of the root agree at the logarithmic join, and
the velocity has a finite nonpositive limit at terminal time. At terminal
time the derivative remains positive at every positive gap midpoint.
The minimum from $(b,m)$ reaches $b$, while the maximum from $(m,c)$
reaches the unique maximum of $h_A$ in $(m,c)$. Reflection gives the
corresponding positions on the negative side.

For every $0<t\le2$, the ordinary roots and one multiplicity at the
origin account for all but at most two of the real zero multiplicities. Any remaining multiplicities lie in
$(-x_+,x_+)$ if the origin is not a mass point and in
$(-\frac{x_+}{2},\frac{x_+}{2})$ if it is a mass point.
\end{proposition}
\end{samepage}
\begin{proof}
See Appendix~\ref{app:root-motion-proof}.
\end{proof}

Proposition~\ref{f:roots} locates the extrema of the heat potential.
We now compare their values. The resulting order of the lobe areas
will control the local maxima during heat propagation.
\begin{proposition}\label{f:level-nesting}
At a fixed time on either heat stage, let $G$ be the heat potential.
If $0<r_1<r_2<r_3$ are three consecutive ordinary roots, then
\begin{equation}\label{f:nesting}
 \int_{r_1}^{r_2}|G'(x)|\dd x
 \le\int_{r_2}^{r_3}|G'(x)|\dd x.
\end{equation}
\end{proposition}
\begin{proof}
We first exclude equal values at distinct nonnegative critical points
before terminal time. If $0\le y<r\le A$ are such points and
$G(y)=G(r)$, put $h=r-y$. Then
\begin{equation}\label{eq:equal-critical-value}
 G(r-h)-G(r)=G'(r-h)-G'(r)=0.
\end{equation}
The translated difference therefore has a multiple zero at $r>h/2$,
contrary to Lemma~\ref{f:translation}.

For small $t$, consider $f_t=\mathsf P_t\mu$ in a gap $(b,c)$ of
midpoint $m$ and length $\ell$. On $[m,c]$, the normalized Gaussian
contributions from mass points other than $c$ tend uniformly to zero.
The contribution from $c$ is at most $\mu(\{c\})$ and equals it at $c$,
so
\begin{equation}
 \sqrt{2\pi t}\,\max_{m\le y\le c}f_t(y)\longrightarrow\mu(\{c\}).
\end{equation}
When $b>0$, every point of $[b,m]$ lies within $\ell/2$ of $b$, while
$m$ lies at distance at least $\ell/2$ from every mass point. Thus the
minimum $M_t$ on $[b,m]$ satisfies
\begin{equation}\label{eq:small-time-gap-minimum}
 \mu(\{b\})\le\sqrt{2\pi t}\,\ee^{\ell^2/(8t)}M_t\le m_A.
\end{equation}
These are the ordinary maximum and minimum by Proposition~\ref{f:roots}.
By Proposition~\ref{f:ordering}, both masses and gap lengths increase
strictly outward. Thus, for sufficiently small $t$, the ordinary maximum
values increase outward and the ordinary minimum values decrease outward.

By Proposition~\ref{f:roots}, each ordinary critical point and its
value vary continuously on each heat stage. If the outward order of
two ordinary maximum values, or of two ordinary minimum values, changed
before terminal time, the two values would agree at some time. The
first paragraph excludes this equality. Their small-time order therefore
persists on the first stage. The strictly increasing logarithm preserves
it at the join, and the same argument applies on the second stage.
Continuity gives the non-strict order at terminal time.

It remains to compare the lobe areas. On a positive ordinary lobe
$(r_-,r_+)$, the derivative $G'$ has constant sign. Hence
\begin{equation}\label{eq:ordinary-lobe-area}
 \int_{r_-}^{r_+}|G'(x)|\dd x=|G(r_+)-G(r_-)|.
\end{equation}
For the two lobes in \eqref{f:nesting}, the common endpoint is $r_2$.
If it is a maximum, the other endpoints are minima and
$G(r_1)\ge G(r_3)$. If it is a minimum, the other endpoints are maxima
and $G(r_1)\le G(r_3)$. In either case,
\eqref{eq:ordinary-lobe-area} gives \eqref{f:nesting}.
\end{proof}

The derivative signs in Proposition~\ref{f:roots} also compare the
input masses with the amount of mass in each half-gap after the first
heat evolution. The comparison follows by integrating the heat equation
over the half-gap.
\begin{lemma}\label{f:masscell}
For $0<x_i<A$, denote the midpoints of the two gaps adjacent to $x_i$ by
\begin{align}
 m_-&=\frac{x_{i-1}+x_i}{2},\\
 m_+&=\frac{x_i+x_{i+1}}{2}.
\end{align}
The normalized mass $a_i$ then satisfies
\begin{equation}\label{eq:half-cell-mass}
 2\int_{m_-}^{x_i}f(y)\dd y<a_i<2\int_{x_i}^{m_+}f(y)\dd y.
\end{equation}
The left inequality also holds at $x_i=A$ with $m_-=\frac{x_{n-1}+A}{2}$.
In particular, the mass at the endpoint of $[x_i,x_{i+1}]$ farther
from zero exceeds $\ee^{-2}g_i$. For a gap centered at zero this bound holds at both
endpoints, which have equal masses.
\end{lemma}
\begin{proof}
Write $f_t=\mathsf P_t\mu$. Each half-gap $[\alpha,\beta]$ in the
statement contains only $x_i$, at one endpoint. Its mass under $f_t$
therefore tends to $a_i/2$ as $t\downarrow0$, since the Gaussian at
$x_i$ assigns limiting probability one half and all other components
assign zero. Integrating the heat equation first over the half-gap and
then over $[\varepsilon,1]$, and letting $\varepsilon\downarrow0$, gives
\begin{equation}\label{eq:half-cell-flux}
 2\int_\alpha^\beta f(y)\dd y-a_i
 =\lim_{\varepsilon\downarrow0}\int_\varepsilon^1
       \bigl(f_t'(\beta)-f_t'(\alpha)\bigr)\dd t.
\end{equation}
All differentiations are justified by the finite Gaussian mixture.
By Proposition~\ref{f:roots}, $f_t'(x_i)<0$, while the midpoint derivative
is positive, or zero by evenness when $m_-=0$. The right-hand side
of \eqref{eq:half-cell-flux} is consequently negative for the left
half-gap and positive for the right half-gap. This proves
\eqref{eq:half-cell-mass}, including the left half-gap at $A$.

For a gap with positive outward endpoint $x_i$, combine this inequality
with the density lower bound in \eqref{eq:canonical-log-interior-lower}
to obtain
\begin{equation}\label{eq:outer-half-gap-mass}
 a_i>2\int_{m_-}^{x_i}f(y)\dd y
 \ge 2\ee^{-2}(x_i-m_-)=\ee^{-2}(x_i-x_{i-1}).
\end{equation}
Reflection gives the corresponding version of \eqref{eq:outer-half-gap-mass}
at a negative outward endpoint and equality
of the two masses when the gap is centered at zero.
\end{proof}

\section{Heat evolution from the sources to the contacts}
\label{h:section}\label{sec:mesh}
We now connect the support geometry of Section~\ref{sec:structure}
with the phase of the two-stage heat evolution. The depth and
interpolation estimates first give local uniformity of the gaps and
masses at saturated amplitudes. This allows an initial comparison
with the heat evolution of equally spaced mass points. We then
propagate its first harmonic through both heat stages, keeping track
of the moving zeros and the change from $f'$ to $v'$ at time one.
The terminal contact condition determines the phase increase.
Combining this increase with an attenuation identity gives the
frequency estimate used in Section~\ref{sec:new-correction}.

\subsection{Spacing and masses near an interior mass point}\label{f:localization}
We first estimate the normalized masses and the output density in
terms of the distance from the endpoints. These estimates hold at every
amplitude. Saturation will be needed only when we pass to interval
counts and asymptotic uniformity of the gaps and masses.

For $x\in[-A,A]$, let $d(x)=A-|x|$ be its distance to the nearer
endpoint, and set $d_i=d(x_i)$. We apply the contact condition with a
weight centered at $x$ to estimate both the local
$L^2$ norm of $v$ and the $L^2$ norm of the Gaussian convolution of the
weighted difference between $\mu$ and Lebesgue measure. A test function
with bounded Fourier support then controls the individual masses.
A local averaging argument then gives the derivative bounds needed
at the logarithmic join.

\begin{proposition}\label{f:depth}
There is an absolute constant $C>0$ such that the normalized masses satisfy
\begin{equation}\label{eq:depth-mass}
 a_i\le C(1+d_i)^{-1/3},\qquad 1\le i\le n(A).
\end{equation}
For each integer $r\ge0$, there are constants $c_r,C_r>0$,
depending only on $r$, such that, whenever $x\in[-A,A]$ and $d(x)\ge3$,
\begin{equation}\label{eq:depth-derivatives}
 |(f-1)^{(r)}(x)|\le C_r\ee^{-c_rd(x)^{2/3}}.
\end{equation}
\end{proposition}
\begin{proof}
See Appendix~\ref{app:depth}.
\end{proof}

Combining the half-cell bound \eqref{eq:outer-half-gap-mass} with
\eqref{eq:depth-mass} gives an upper bound on each gap length.
For the interpolation argument, we also need estimates relating the
normalized mass $a_n$ at $A$ to the slope of the contact function there.
Set $s_A=-h_A'(A)>0$, where positivity follows from
\eqref{eq:terminal-endpoint-slopes}. The next proposition gives the gap
bound and a lower bound on the endpoint product needed for interpolation.

\begin{proposition}\label{f:endpoint}
There are absolute constants $C,A_0>0$ with the following properties.
For each $1\le i<n(A)$ and every $x\in[x_i,x_{i+1}]$,
\begin{equation}\label{eq:depth-gap}
 g_i\le C(1+d(x))^{-1/3}.
\end{equation}
For $A\ge A_0$, the endpoint mass and slope satisfy
\begin{equation}\label{eq:productresult}
 a_ns_A\ge\frac12.
\end{equation}
\end{proposition}
\begin{proof}
See Appendix~\ref{app:endpoint}.
\end{proof}

Gaussian interpolation provides the complementary lower bound on the
gaps. The proof uses functions that vanish at every mass point and have
prescribed derivatives there. The least squared norm of such a function
is its interpolation cost. Crowding mass points in an interval forces
this cost to be large. At saturated amplitudes, a comparison between
costs transfers the endpoint estimates to the interior and bounds the
number of mass points in that interval. The gap ordering
\eqref{eq:gap-order} then gives the lower spacing bound. The resulting
interval counts also control the origin and endpoint contributions
when the spacing law is integrated.

\begin{proposition}\label{f:costcount}
There are absolute constants $c,C>0$ and $A_0\ge1$ such that, at every
saturated amplitude $A\ge A_0$, the following bounds hold. For every
bounded interval $I\subset\R$,
\begin{equation}\label{f:intervalcount}
 N_A(I)\le C\bigl(|I|(1+A)^{1/3}+(1+A)^{2/3}\bigr).
\end{equation}
The individual gaps also satisfy a lower bound in terms of the depth
of their left endpoints. Combining it with \eqref{eq:depth-gap}, for
$1\le i<n(A)$ with $x_i\ge A^{1/3}$ we obtain
\begin{equation}\label{f:twogaps}
 c(1+A-x_i)^{-1/3}\le g_i\le C(1+A-x_i)^{-1/3}.
\end{equation}
\end{proposition}
\begin{proof}
See Appendix~\ref{app:source-count-proof}.
\end{proof}

The next consequence bounds the number of mass points at any distance
from a reference point away from the origin. For small radii we use
\eqref{f:twogaps}, and for larger radii we use
\eqref{f:intervalcount}. This estimate will be used to bound interpolation costs and the
contribution of distant mass points in the heat-propagation argument.

\begin{corollary}\label{f:localcount}
Let $A\ge A_0$ be saturated, where $A_0$ is as in
Proposition~\ref{f:costcount}. For any $x_0\in[2A^{1/3},A]$, set
$d=1+A-x_0$. There is an absolute constant $C$, independent of
$A$ and $x_0$, such that
\begin{equation}\label{f:localtail}
 N_A([x_0-r,x_0+r])\le C[1+r(d+r)^{1/3}],\qquad r>0.
\end{equation}
\end{corollary}
\begin{proof}
Write $J=[x_0-r,x_0+r]$ and first suppose that $r\le\frac{x_0}{2}$.
For any gap $[x_k,x_{k+1}]\subseteq J$, its left endpoint satisfies
\begin{align}
 x_k&\ge\frac{x_0}{2}\ge A^{1/3},\\
 1+A-x_k&\le d+r.
\end{align}
Thus \eqref{f:twogaps} bounds its length below by $c(d+r)^{-1/3}$.
When $J$ contains two or more mass points, they
delimit $N_A(J)-1$ gaps whose lengths sum to at most $2r$. Hence
\begin{equation}
 c(d+r)^{-1/3}\bigl(N_A(J)-1\bigr)\le2r.
\end{equation}
This proves \eqref{f:localtail} for $r\le\frac{x_0}{2}$, including
the case $N_A(J)\le1$.

If $r>\frac{x_0}{2}$, the assumptions on $x_0$ give $r>A^{1/3}$ and
\begin{equation}
 d+r\ge1+\frac{A}{2}.
\end{equation}
Since $A\ge1$, we also have $(1+A)^{1/3}\le Cr$. Applying
\eqref{f:intervalcount} to $J$ therefore gives
\begin{equation}
 N_A(J)\le Cr(1+A)^{1/3}\le Cr(d+r)^{1/3},
\end{equation}
which proves \eqref{f:localtail} in the remaining case.
\end{proof}

To approximate the heat evolution near an interior mass point, we need
the gaps and masses throughout a neighborhood to have asymptotically
the same size. The gap ordering gives a useful comparison on the two
sides of this neighborhood. Inward of it the gaps are at most its
smallest gap, which bounds the interpolation cost from below. Outward
of it they are at least its largest gap, which bounds the cost from
above. Comparing these costs controls the variation of the gaps inside
the neighborhood. The half-cell bounds~\eqref{eq:half-cell-mass} then
determine the masses.

As $A\to\infty$ through saturated amplitudes, consider a family
of mass points $x_i\in(0,A)$, with the index $i$ allowed to depend
on $A$. For these positive mass points, $d_i=A-x_i$.
We call the family \emph{admissible} if
\begin{equation}\label{eq:admissible-family-conditions}
 \min\left\{\frac{x_i}{A^{1/3}},d_i\right\}\longrightarrow\infty.
\end{equation}
These conditions allow an interval about $x_i$ whose radius is large
compared with $q_i$ and small compared with both $x_i$ and $d_i$.

\begin{theorem}[Local uniformity of the gaps and masses]\label{f:windows}
For every admissible family, $q_i\asymp d_i^{1/3}$.
Define the radius
\begin{equation}\label{eq:window-radius}
 R_i=\sqrt{q_i\min\{x_i,d_i\}}.
\end{equation}
The radius satisfies $q_i=o(R_i)$ and
\begin{equation}
 R_i=o\bigl(\min\{x_i,d_i\}\bigr).
\end{equation}
For mass points within distance $\frac{R_i}{2}$ of $x_i$, the gaps
and normalized masses satisfy
\begin{equation}\label{f:windowflat}
 \sup_{\substack{1\le j<n(A)\\|x_j-x_i|\le R_i/2}}
 \left\{\left|\frac{q_ig_j}{2\pi}-1\right|
 +\left|\frac{q_ia_j}{2\pi}-1\right|\right\}\longrightarrow0.
\end{equation}
These conclusions hold uniformly over sets of chosen mass points
when both limits in the definition of admissibility hold uniformly
over those sets.
\end{theorem}
\begin{proof}
See Appendix~\ref{app:window-proof}.
\end{proof}

\subsection{First-harmonic approximation of the local heat field}\label{sec:initial-harmonic}
Fix an admissible reference mass point $x_0$ and put $q=q_A(x_0)$.
On the nearly uniform window supplied by Theorem~\ref{f:windows},
we compare the first heat evolution with that of
an equally spaced discrete measure. The comparison time is chosen so
that both the higher harmonics and the error from unequal gaps and masses
are negligible relative to the first harmonic.
Define the dimensionless window size by
\begin{equation}\label{eq:source-window-scale}
 M=\frac{1}{4}\sqrt{\frac{\min\{x_0,A-x_0\}}{q}}.
\end{equation}
The physical radius $Mq$ is one quarter of the radius in
\eqref{eq:window-radius} for the chosen mass point. Thus
Theorem~\ref{f:windows} gives $M\to\infty$ and
\begin{equation}\label{eq:outer-window-relative-radius}
 Mq=o\bigl(\min\{x_0,A-x_0\}\bigr).
\end{equation}
Its uniform estimates therefore apply on $[x_0-Mq,x_0+Mq]$.

We denote the combined source gap and mass error by
\begin{equation}\label{h:source-window}
 \varepsilon_{\mathrm{s}}
 :=q^{-1}+\sup_{\substack{1\le i<n(A)\\|x_i-x_0|\le Mq}}
 \left(\left|\frac{qg_i}{2\pi}-1\right|
       +\left|\frac{a_i}{g_i}-1\right|\right)\longrightarrow0.
\end{equation}
The convergence follows from the two estimates in \eqref{f:windowflat},
which give the gap error above and, on taking their ratio, the
mass-to-gap error. The definition also gives
$\varepsilon_{\mathrm{s}}\ge q^{-1}$.

The comparison retains the exact location of every mass point
through the continuous piecewise affine phase
\begin{equation}\label{eq:source-phase-affine}
 \vartheta_A(x)=2\pi i+q_i(x-x_i),
 \qquad x\in[x_i,x_{i+1}],\quad 1\le i<n(A).
\end{equation}
The formulas agree at shared endpoints because $q_ig_i=2\pi$.
In particular, $\vartheta_A(x_i)=2\pi i$ and
$\vartheta_A'=q_A$ inside each gap.
For sufficiently large $A$, we have $0<\varepsilon_{\mathrm{s}}<1$.
Define the dimensionless comparison time by
\begin{equation}\label{eq:initial-comparison-scale}
 T_q=\sqrt{\log\frac{1}{\varepsilon_{\mathrm{s}}}},
\end{equation}
and the corresponding physical time by
\begin{equation}\label{h:cutoff}
 \tau=\frac{T_q}{q^2}.
\end{equation}
Since $\varepsilon_{\mathrm s}\to0$, we have $T_q\to\infty$.
The lower bound $\varepsilon_{\mathrm s}\ge q^{-1}$ also gives
\begin{equation}
 T_q\le\sqrt{\log q}=o(\log q).
\end{equation}
Together with \eqref{h:cutoff}, this implies $\tau\to0$.
Moreover,
\begin{equation}\label{eq:initial-comparison-smallness}
 \varepsilon_{\mathrm{s}}\ee^{T_q}
 =\exp(-T_q^2+T_q)\longrightarrow0,
\end{equation}
which allows division of the approximation error by the
first-harmonic amplitude $\ee^{-T_q/2}$.

\begin{lemma}\label{h:comb}
At the time $\tau$ defined in \eqref{h:cutoff}, the joined derivative
$u$ from \eqref{h:joined-signal} satisfies
\begin{equation}\label{eq:first-harmonic}
 \partial_x^m u(\tau,x)
 =-2q^{m+1}\ee^{-T_q/2}
 \left\{\sin\!\left(\vartheta_A(x)+\frac{m\pi}{2}\right)+o(1)\right\},
 \qquad 0\le m\le4.
\end{equation}
The error tends to zero uniformly in $x$ over all cells
$[x_i,x_{i+1}]$ meeting $[x_0-\frac{Mq}{2},x_0+\frac{Mq}{2}]$,
and for the five indicated derivative orders. The convergence is
also uniform over collections of reference mass points for which
the admissibility conditions of Theorem~\ref{f:windows} hold uniformly.
\end{lemma}
\begin{proof}
See Appendix~\ref{app:initial-comb}.
\end{proof}

The function $u$ satisfies \eqref{eq:stage-heat-equation} on each stage
and has terminal value $u(2,x)=h_A'(x)$. At the join its traces satisfy
\begin{equation}\label{eq:joined-derivative-ratio}
 u(1+,x)=\frac{u(1-,x)}{f(x)} .
\end{equation}
To follow its phase, we combine $u$ and its spatial derivative in
the complex field
\begin{equation}\label{eq:complex-heat-field}
 u_{\mathrm{c}}(t,x)=u(t,x)-\frac{\ii u_x(t,x)}{q}.
\end{equation}

We also need control at the logarithmic join. The depth throughout the
outer window satisfies
\begin{equation}
 d(x)=(A-x_0)(1+o(1)),\qquad |x-x_0|\le Mq,
\end{equation}
uniformly in $x$. Since $q\asymp(A-x_0)^{1/3}$ by \eqref{f:twogaps},
\eqref{eq:depth-derivatives} bounds the derivatives
of $f-1$ there and gives $f\ge\frac{1}{2}$ for large $A$.
Applying the chain rule to $v=\log f$ then yields, for each fixed
integer $m\ge0$,
\begin{equation}\label{h:flat-join}
 \sup_{|x-x_0|\le Mq}
 \left\{|(f-1)^{(m)}(x)|+|v^{(m)}(x)|\right\}
 \le C_m \ee^{-c_mq^2},
\end{equation}
where $c_m,C_m>0$ depend only on $m$.

\subsection{Heat propagation between consecutive zeros}\label{sec:heat-propagation}
We now propagate the initial spacing through both heat stages.
Write $r_j(t)$ for the ordinary roots of Proposition~\ref{f:roots}, in
increasing order and continued through the join. Half-cell trapping bounds
each lobe length by $C/q$, while Proposition~\ref{f:level-nesting} orders
their areas. These comparisons control the relative maxima and the
spacing of the moving zeros.

Fix $R>0$. Throughout this subsection, the limits are uniform over
ordinary lobes meeting $[x_0-Rq,x_0+Rq]$ and over $\tau\le t\le2$,
unless a smaller time interval is specified. Both traces at $t=1$ are
included. Since $M\to\infty$, \eqref{eq:outer-window-relative-radius}
places these windows and their fixed enlargements in $(0,A)$ for all
sufficiently large $A$.
The estimates of subsection~\ref{sec:initial-harmonic} apply on each
such enlargement.
Consecutive ordinary roots delimit the lobe
\begin{equation}
 I_j(t)=(r_j(t),r_{j+1}(t)).
\end{equation}
Write $\ell_j(t)$ for its length and denote the absolute slope at its
left endpoint by
\begin{equation}
 s_j^u(t)=|u_x(t,r_j(t))|.
\end{equation}

To state the approximation and its consequence for the spatial phase,
put
\begin{equation}\label{eq:lobe-numerator-definition}
 n_u=u_x^2-u\,u_{xx}.
\end{equation}
In the proof, the zeros in a block around a given lobe are removed
from the heat field. Bounds on the remaining factor enter the equation
for the motion of those zeros. Once their rescaled spacing is known,
the same factorization gives the sinusoidal limit on the lobe,
including its endpoints and derivatives.
\begin{theorem}[Sinusoidal approximation between consecutive zeros]\label{h:shape}
The consecutive ordinary roots satisfy
\begin{equation}\label{eq:lobe-length}
 q\ell_j(t)=\pi+o(1).
\end{equation}
On each closed lobe, rescaling space to $[0,1]$ gives
\begin{equation}\label{eq:lobe-sine}
 u(t,r_j(t)+\ell_j(t)y)
 =\frac{u_x(t,r_j(t))\ell_j(t)}{\pi}
   \left\{\sin(\pi y)+o_{C^4([0,1])}(1)\right\}.
\end{equation}
Here the error and its first four derivatives with respect to $y$
tend to zero uniformly.
In particular, the endpoint slopes are asymptotically equal,
\begin{equation}\label{eq:lobe-slopes}
 \frac{s_{j+1}^u(t)}{s_j^u(t)}=1+o(1).
\end{equation}
The same approximation gives, uniformly on each closed lobe,
\begin{equation}\label{eq:lobe-numerator}
 n_u(t,x)=(1+o(1))(s_j^u(t))^2,
\end{equation}
and therefore
\begin{equation}\label{eq:lobe-phase-ratio}
 \frac{n_u}{u_x^2+q^2u^2}=1+o(1).
\end{equation}
\end{theorem}
\begin{proof}
See Appendix~\ref{app:shape-proof}.
\end{proof}

\subsection{The phase increase prescribed by the contacts}\label{sec:phase-increase}
The sinusoidal approximation in Theorem~\ref{h:shape} allows us to
follow a continuous spatial phase through each heat stage. We retain
the reference point $x_0$ and the parameters $q$ and $\tau$ from
subsection~\ref{sec:initial-harmonic}. All estimates in this subsection
are uniform for $|x-x_0|\le Rq$, with $R>0$ fixed, and both traces
at the logarithmic join are included.

By \eqref{eq:lobe-numerator}, $n_u>0$ on this interval. Hence the
complex field $u_{\mathrm c}$ in \eqref{eq:complex-heat-field} is
nonzero on each stage rectangle. Choose a continuous argument
$\theta$ on the first-stage rectangle.

To specify the branch after the join, differentiate
\eqref{eq:joined-derivative-ratio} and use $f'=u(1-,\cdot)$. This gives
\begin{equation}\label{h:complex-join}
 u_{\mathrm c}(1+,x)
 =\frac{u_{\mathrm c}(1-,x)}{f(x)}
  \left(1+\frac{\ii u(1-,x)^2}{qf(x)u_{\mathrm c}(1-,x)}\right).
\end{equation}
The first factor $\frac{1}{f}$ is positive. By \eqref{h:flat-join} and
$|u_{\mathrm c}|\ge|u|$, the parenthesized factor differs from one
by $O(\ee^{-cq^2})$. Choose the second-stage branch so that its jump
is the principal argument of this factor. In particular,
\begin{equation}\label{eq:phase-join-jump}
 \sup_{|x-x_0|\le Rq}
 |\theta(1+,x)-\theta(1-,x)|\le C\ee^{-cq^2}.
\end{equation}

Define the logarithmic amplitude associated with $n_u$ by
\begin{equation}\label{h:complex-signal}
 v_u(t,x)=\frac{1}{2}\log n_u(t,x).
\end{equation}
Taking the imaginary part of $\frac{u_{\mathrm c,x}}{u_{\mathrm c}}$ gives
\begin{equation}\label{eq:field-phase-space}
 \theta_x=\frac{q n_u}{q^2u^2+u_x^2}.
\end{equation}
For the time derivative, differentiating \eqref{eq:lobe-numerator-definition}
in space gives
\begin{equation}
 \partial_x n_u=u_xu_{xx}-uu_{xxx}.
\end{equation}
Together with the heat equation, this identity yields on each stage
\begin{equation}\label{eq:field-phase-time}
 \theta_t=\frac{q\,\partial_x n_u}{2(q^2u^2+u_x^2)}
          =v_{u,x}\theta_x.
\end{equation}
Thus a curve of constant phase moves with velocity $-v_{u,x}$.
At a zero of $u$, this agrees with the root velocity in
\eqref{eq:root-velocity}.

We determine the phase increase by following the minimum assigned
to the left half of each positive source gap. Its phase is constant
along the root curve, including at the join, while its position moves
from near the midpoint of the gap to the left mass point. The spatial
phase estimate converts this displacement into the phase increase
in the following lemma. The second assertion gives the signed logarithmic-amplitude integral
used to average attenuation over fixed spatial intervals.

\begin{lemma}\label{h:half-turn}
The phase has net increase
\begin{equation}\label{eq:half-turn}
 \theta(2,x)-\theta(\tau,x)=\pi+o(1).
\end{equation}
The logarithmic amplitude satisfies
\begin{equation}\label{eq:half-turn-variation}
 q\int_\tau^2v_{u,x}(t,x)\dd t=\pi+o(1).
\end{equation}
Both limits are uniform for $|x-x_0|\le Rq$, for each fixed $R>0$.
The time integral is taken over the two heat stages, with the join
omitted from the integration.
\end{lemma}
\begin{proof}
See Appendix~\ref{app:half-turn}.
\end{proof}

\subsection{From attenuation to the source frequency}\label{sec:local-field-bounds}
We next relate heat attenuation to the source frequency. Integration
against the first sine mode gives an attenuation estimate on each moving
lobe, with a correction caused by the changing lobe length. Summing
over neighboring cells controls this correction by the total root
motion. Together with \eqref{eq:half-turn-variation}, the resulting
averaged identity bounds the variation of $q_A^2$.

Index the fixed ordinary half-cells by their assigned roots $r_j$,
writing each cell as $[y_j,y_{j+1}]$. Its length is
$h_j=y_{j+1}-y_j$, and its frequency is
\begin{equation}\label{eq:fixed-half-cell-frequency}
 \bar k_j=\frac{\pi}{h_j}.
\end{equation}
Each half-cell is half of one source gap, so
$\bar k_j=q_A(x)$ for $x\in[y_j,y_{j+1})$. The moving lobe
$I_j(t)$ has the length $\ell_j(t)$ defined in subsection
\ref{sec:heat-propagation}, with frequency
\begin{equation}\label{eq:moving-lobe-frequency}
 k_j(t)=\frac{\pi}{\ell_j(t)}.
\end{equation}
For a complete block of half-cells $I=[y_a,y_{b+1}]$, with $a\le b$, sums over the
block run from $j=a$ to $j=b$.
We consider blocks in $[x_0-Rq,x_0+Rq]$ and use the preceding estimates
on a fixed larger interval containing their neighboring cells.

In the scaled coordinate $s=\frac{x-x_0}{q}$, define the normalized
logarithmic amplitude by
\begin{equation}\label{eq:normalized-field-log-modulus}
 v_q(s,t)=\log\!\left(\frac{|u_{\mathrm c}(t,x_0+qs)|}{2q}\right)
             +\frac{tq^2}{2}.
\end{equation}
The following estimate expresses its attenuation in terms of the
source frequency, after integration over a block of fixed half-cells.
\begin{lemma}\label{h:action}
Let $I$ be a complete block of fixed half-cells such that the scaled
interval $J=(I-x_0)/q$ has length between one and two. Then
\begin{equation}\label{h:stopped-action}
 \left|\int_J\left[v_q(s,T)+\frac{T-\tau}{2}
       \bigl(q_A(x_0+qs)^2-q^2\bigr)\right]\dd s\right|
 \le C,\qquad \tau\le T\le2.
\end{equation}
The constant $C$ is absolute. For every fixed $R$, the estimate holds
uniformly over these blocks $J\subset[-R,R]$ and all stated times,
including both traces at $T=1$, once $A$ exceeds a threshold depending on $R$.
\end{lemma}
\begin{proof}
See Appendix~\ref{app:nodal-action}.
\end{proof}

Integrating \eqref{h:stopped-action} in time and combining it
with \eqref{eq:half-turn-variation} gives the following bound for the
variation of the source frequency.
\begin{proposition}\label{h:frequency-bound}
At every admissible reference mass point, for every fixed $R>0$ and
all sufficiently large $A$, the source frequency satisfies
\begin{equation}\label{eq:window-frequency-growth}
 |q_A(x_0+qs)^2-q^2+\pi s|\le C,\qquad |s|\le R,
\end{equation}
with an absolute $C$. The threshold for $A$ may depend on $R$.
\end{proposition}
\begin{proof}
See Appendix~\ref{app:frequency-field}.
\end{proof}

\section{Derivation of the support asymptotics}
\label{sec:support-asymptotics}\label{sec:new-correction}\label{sec:count}
The signed phase increase and the attenuation identity of Section~\ref{h:section}
give a frequency estimate with an absolute error. Integration of its
increments determines the cubic frequency law and the support cardinality. Comparison
with saturated amplitudes then extends the cardinality result to arbitrary
amplitudes. The local estimates for the frequency, mass-point locations and
probabilities hold along saturated amplitudes.

\subsection{The frequency law and support cardinality}
\label{sec:frequency-cardinality}\label{f:continuity}
The error in \eqref{eq:window-frequency-growth} is bounded independently
of the length of the scaled interval. Taking a sufficiently long scaled
interval makes this error small relative to the principal increment.
Integrating the corresponding cubic frequency increments relates an
interior value to the endpoint region. Throughout the following
proposition the amplitude is saturated.

\begin{proposition}\label{g:cubic}
Let $x=x(A)\in(0,A)$ satisfy
\begin{equation}\label{eq:interior-point-conditions}
 \min\left\{\frac{x}{A^{1/3}},A-x\right\}\longrightarrow\infty.
\end{equation}
Then
\begin{equation}\label{g:cubic-law}
 q_A(x)^3=c_\star(A-x)+o(A-x).
\end{equation}
The convergence is uniform over sets of points for which
\eqref{eq:interior-point-conditions} holds uniformly.
In particular, for every fixed $0<\varepsilon<\frac{1}{2}$,
\begin{equation}\label{g:frequency}
 A^{-1/3}q_A(Au)\longrightarrow q_\star(u)
\end{equation}
uniformly for $\varepsilon\le|u|\le1-\varepsilon$.
\end{proposition}
\begin{proof}
Fix $x$ satisfying \eqref{eq:interior-point-conditions} and put $d=A-x$.
For fixed $L\ge2$, set $h=Ld^{1/3}$ and $y_L=A-\frac{d}{L}$.
Since $h=o(d)$, the interval $[x,y_L+h]$ remains inside $(0,A)$.
For $y$ in this interval, let $x_i$ be the left endpoint of its gap.
Eq.~\eqref{eq:depth-gap} gives
\begin{equation}\label{eq:cubic-proof-gap-displacement}
 0\le y-x_i\le C(\frac{d}{L})^{-1/3}.
\end{equation}
Thus these endpoints satisfy \eqref{eq:interior-point-conditions}
uniformly, and their depths differ from $A-y$ by $o(1)$.
Eqs.~\eqref{f:twogaps} and~\eqref{eq:gap-frequency-definition} consequently give
\begin{equation}\label{eq:interior-frequency-order}
 c(\frac{d}{L})^{1/3}\le q_A(y)\le Cd^{1/3},\qquad x\le y\le y_L+h,
\end{equation}
with absolute constants.

For $y\in[x,y_L]$, apply \eqref{eq:window-frequency-growth} at the
left endpoint $x_i$ of its gap. The scaled displacement to $y+h$ is
bounded by $CL^{4/3}$, while the scaled displacement to $y$ is
$O(q_i^{-2})$. The reference points are uniformly admissible, so
\begin{equation}\label{eq:cubic-proof-square-increment}
 q_A(y+h)^2-q_A(y)^2=-\frac{\pi h}{q_A(y)}+O(1),
 \qquad x\le y\le y_L.
\end{equation}
The constant in $O(1)$ is absolute, once $A$ exceeds a threshold
depending on $L$. For fixed $L$, Eqs.~\eqref{eq:interior-frequency-order}
and~\eqref{eq:cubic-proof-square-increment} bound the squared-frequency
increment by $O_L(1)$. Factoring the differences of cubes and squares
therefore gives the conversion factor
\begin{equation}\label{eq:cubic-increment-factor}
 \frac{q_A(y+h)^2+q_A(y+h)q_A(y)+q_A(y)^2}{q_A(y+h)+q_A(y)}
 =\frac32q_A(y)+O_L\!\left(\frac{1}{q_A(y)}\right),
\end{equation}
uniformly for $x\le y\le y_L$. Multiply
\eqref{eq:cubic-proof-square-increment} by
\eqref{eq:cubic-increment-factor} and divide by $h=Ld^{1/3}$.
The error $O(1)$ contributes at most $C/L$ by
\eqref{eq:interior-frequency-order}, while the remaining error tends
to zero for fixed $L$. Hence
\begin{equation}\label{eq:cubic-proof-cube-increment}
 \left|\frac{q_A(y+h)^3-q_A(y)^3}{h}+c_\star\right|
 \le\frac{C}{L}+o_L(1),\qquad x\le y\le y_L.
\end{equation}

We sum \eqref{eq:cubic-proof-cube-increment} along a finite mesh. Let
\begin{equation}
 m=\left\lfloor\frac{y_L-x}{h}\right\rfloor.
\end{equation}
For sufficiently large $A$, we have $m\ge1$. Apply
\eqref{eq:cubic-proof-cube-increment} at $y=x+jh$ for $0\le j<m$.
Summing these inequalities gives
\begin{equation}\label{eq:cubic-proof-telescoping}
 \left|q_A(x)^3-q_A(x+mh)^3-c_\star mh\right|
 \le\left(\frac{C}{L}+o_L(1)\right)mh.
\end{equation}
The last mesh point lies in $[y_L-h,y_L]$. Hence the lower gap bound
in \eqref{f:twogaps} and \eqref{eq:cubic-proof-gap-displacement} give
\begin{equation}
 0\le q_A(x+mh)^3+c_\star(d-mh)
 \le C\left(\frac{d}{L}+h\right).
\end{equation}
Since $mh\le d$, \eqref{eq:cubic-proof-telescoping} now yields
\begin{equation}
 \left|\frac{q_A(x)^3}{d}-c_\star\right|
 \le\frac{C}{L}+o_L(1)+\frac{Ch}{d}.
\end{equation}
First let $A\to\infty$ with $L$ fixed, so that $h/d\to0$.
Letting $L\to\infty$ proves \eqref{g:cubic-law} on every sequence
satisfying \eqref{eq:interior-point-conditions}, hence with the stated uniformity.

For $\varepsilon\le u\le1-\varepsilon$, take $x=Au$ in
\eqref{g:cubic-law}, divide by $A$, and take cube roots.
If $x=Au<0$ and $x\in[x_i,x_{i+1})$, its gap reflects to
$[-x_{i+1},-x_i]$. The right-hand convention in
\eqref{eq:piecewise-frequency-definition} gives
\begin{equation}
 q_A(x)=q_A(-x_{i+1}).
\end{equation}
The two positive comparison points satisfy
\begin{equation}
 \bigl||x|-(-x_{i+1})\bigr|\le g_i=O_\varepsilon(A^{-1/3})
\end{equation}
in the indicated negative interval, by \eqref{eq:depth-gap}.
The positive limit just proved, and continuity and evenness of $q_\star$,
give \eqref{g:frequency} also for these $u$.
\end{proof}

The frequency law has so far been proved along saturated amplitudes.
To extend the cardinality limit, we compare a given amplitude with
the first amplitudes at which the support cardinality crosses two
successive integer levels. The contact zero count detects saturation
at these crossings.

\begin{proposition}\label{f:transfer}
For every sufficiently large $A$, there are saturated amplitudes
$A_-\le A\le A_+$ such that
\begin{equation}\label{eq:transfer-cardinalities}
 n(A_-)+1=n(A)=n(A_+)
\end{equation}
and $\lim_{A\to\infty}A_-=\infty$. If, through saturated amplitudes,
\begin{equation}\label{eq:transfer-saturated-limit}
 \lim_{s\to\infty}\frac{n(s)}{s^{4/3}}
 =c_\infty\in(0,\infty),
\end{equation}
then
\begin{equation}\label{eq:transfer-all-limit}
 \lim_{A\to\infty}\frac{n(A)}{A^{4/3}}=c_\infty.
\end{equation}
\end{proposition}
\begin{proof}
We first establish the local cardinality bound of Barletta and
Dytso~\cite{Transitions} by continuity and zero counting. Fix $a_0>0$
and choose $R>a_0+1$. Every input supported in $[-R,R]$ has output
density satisfying
\begin{equation}
 \phi(|y|+R)\le\rho(y)\le\phi((|y|-R)_+).
\end{equation}
Consequently,
\begin{align}
 |\log\rho(y)|&\le C_R(1+y^2),\label{eq:transition-log-envelope}\\
 |\rho(y)\log\rho(y)|
 &\le C_R(1+y^2)\ee^{-(|y|-R)_+^2/2}.
 \label{eq:transition-entropy-envelope}
\end{align}
Weak convergence of such inputs gives pointwise convergence of their
output densities, because $x\mapsto\phi(y-x)$ is bounded and continuous.
The integrable envelope in \eqref{eq:transition-entropy-envelope}
therefore proves continuity of output entropy.

Consider any sequence $a\to a_0$. Compactness gives a weakly convergent
subsequence of $P_a^\star$, whose limit is supported in $[-a_0,a_0]$.
The distribution of $(a/a_0)X$, with $X\sim P_{a_0}^\star$, is admissible
at amplitude $a$. Comparing its output entropy with that of $P_a^\star$
and passing to the limit shows that every subsequential limit is optimal
at $a_0$. Uniqueness then gives
\begin{equation}
 P_a^\star\rightharpoonup P_{a_0}^\star,\qquad a\to a_0.
\end{equation}
Choose disjoint neighborhoods of the finitely many mass points of
$P_{a_0}^\star$. Each carries positive limiting mass, so weak convergence
implies that each contains a mass point of $P_a^\star$ for all
sufficiently close $a$. Hence $n(a)\ge n(a_0)$.

The entropy convergence also gives $\log m_a\to\log m_{a_0}$.
Using \eqref{eq:transition-log-envelope}, differentiate the Gaussian
kernel in the outer convolution defining $h_a$. For each fixed derivative
order, the kernel and its translates over a compact interval admit an
integrable Gaussian envelope times a polynomial. Dominated convergence
therefore gives convergence of $h_a$ and all its fixed-order derivatives
locally uniformly to those of $h_{a_0}$.
By Proposition~\ref{f:optimizer}, all real zeros of these functions lie
in $[-R,R]$. Around each zero of $h_{a_0}$ of multiplicity $k$, choose
a small interval on which $h_{a_0}^{(k)}$ never vanishes. The same is
true of $h_a^{(k)}$ when $a$ is sufficiently close to $a_0$.
Repeated Rolle's theorem bounds the total multiplicity of zeros of
$h_a$ in that interval by $k$. Uniform convergence excludes zeros
on the compact complement of these intervals. Thus
\begin{equation}\label{eq:transition-contact-count}
 2n(a)-2\le\mathcal Z(h_a)
 \le\mathcal Z(h_{a_0})\le2n(a_0),
\end{equation}
where the first inequality counts the two endpoints once and each
interior mass point at least twice, and the last is
Proposition~\ref{f:contacts}. We have proved
\begin{equation}\label{eq:local-cardinality}
 n(a_0)\le n(a)\le n(a_0)+1
\end{equation}
for all sufficiently close $a$.

If $n(a)=n(a_0)+1$ occurs arbitrarily close to $a_0$,
\eqref{eq:transition-contact-count} forces
$\mathcal Z(h_{a_0})=2n(a_0)$.
Rolle's theorem and \eqref{eq:gaussian-variation-bound}, applied to
$h_{a_0}'=\mathsf P_1v'$, then give
\begin{equation}\label{eq:transition-zero-count}
 2n(a_0)-1\le\mathcal Z(h_{a_0}')\le\mathcal V(v')
 =\mathcal V(f')\le\mathcal Z(f')\le2n(a_0)-1.
\end{equation}
Here $f,v$ are taken at $a_0$, and the final bound is
Proposition~\ref{f:contacts}. Equality of the sign-change and
multiplicity counts makes every zero of $f'$ simple, so $a_0$ is saturated.

We construct the comparison amplitudes by a first crossing of a
cardinality threshold. Eqs.~\eqref{eq:canonical-unit-mass}
and~\eqref{eq:canonical-total-mass} give
\begin{equation}\label{eq:transfer-cardinality-divergence}
 2A\le m_A=\sum_{i=1}^{n(A)}a_i\le Cn(A).
\end{equation}
Thus, for $b>0$ and an integer $k>n(b)$, the set defining
\begin{equation}\label{eq:transfer-first-crossing}
 s(b,k)=\inf\{a\ge b:n(a)\ge k\}
\end{equation}
is nonempty. The lower bound in \eqref{eq:local-cardinality} makes
this set relatively open in $[b,\infty)$. Since $b$ is outside the set,
its infimum $s$ is outside it as well. Choose $a_j$ in the set with $a_j\downarrow s$. For large $j$,
the upper bound in \eqref{eq:local-cardinality} gives
\begin{equation}\label{eq:transfer-crossing-count}
 k\le n(a_j)\le n(s)+1\le k.
\end{equation}
Hence $n(s)=k-1$, and the preceding equality argument makes $s$ saturated.

For sufficiently large $A$, choose $A_-=s(1,n(A))$ and
$A_+=s(A,n(A)+1)$. Their defining sets give $A_-\le A\le A_+$,
and \eqref{eq:transfer-crossing-count} gives
\eqref{eq:transfer-cardinalities}. A finite subcover of the neighborhoods in
\eqref{eq:local-cardinality} bounds $n$ on every compact subinterval
of $(0,\infty)$. Since $A_-\ge1$ and
\begin{equation}
 n(A_-)=n(A)-1\longrightarrow\infty,
\end{equation}
we have $A_-\to\infty$ and therefore also $A_+\to\infty$.

The ordering $A_-\le A\le A_+$ and the cardinalities in
\eqref{eq:transfer-cardinalities} give the direct bounds
\begin{equation}\label{eq:transfer-cardinality-squeeze}
 \frac{n(A_+)}{A_+^{4/3}}
 \le\frac{n(A)}{A^{4/3}}
 \le\frac{n(A_-)+1}{A_-^{4/3}}.
\end{equation}
Since both comparison amplitudes tend to infinity,
\eqref{eq:transfer-saturated-limit} makes both outer expressions tend to
$c_\infty$. This proves \eqref{eq:transfer-all-limit}.
\end{proof}

To count mass points in an interval $I\subseteq[-A,A]$, use the source
phase in \eqref{eq:source-phase-affine}. The increasing map
$x\mapsto\vartheta_A(x)/(2\pi)$ takes the mass points precisely to the
integers $1,\ldots,n(A)$. Its image of $I$ is an interval of length
\begin{equation}
 \frac{1}{2\pi}\int_I q_A(x)\dd x .
\end{equation}
The number of integers in an interval differs from its length by at most
one, for every choice of included endpoints. Thus
\begin{equation}\label{g:cell-count}
 \left|N_A(I)-\frac{1}{2\pi}\int_I q_A(x)\dd x\right|\le1 .
\end{equation}
For the full interval the image is $[1,n(A)]$ and its length is exactly
$n(A)-1$.

The interval count controls the integral of the rescaled frequency near
the origin and both endpoints, where \eqref{g:frequency} does not apply.

\begin{proof}[Proof of Theorem~\ref{thm:main}]
First let $A$ tend to infinity through saturated amplitudes and define
the rescaled frequency by
\begin{equation}
 \widetilde q_A(u)=A^{-1/3}q_A(Au).
\end{equation}
For an interval $J\subseteq[-1,1]$ write $AJ=\{Au:u\in J\}$.
Changing variables and applying \eqref{g:cell-count} and \eqref{f:intervalcount}
gives, uniformly over such intervals,
\begin{align}
 \int_J\widetilde q_A(u)\dd u
 &\le \frac{2\pi}{A^{4/3}}\bigl(N_A(AJ)+1\bigr)\\
 &\le C\bigl(|J|+A^{-2/3}\bigr).
\end{align}
Fix $0<\varepsilon<1/2$. On $\varepsilon\le|u|\le1-\varepsilon$,
\eqref{g:frequency} gives uniform convergence to $q_\star$. The complement
consists of a central interval and two endpoint intervals of total length
$4\varepsilon$. The displayed estimate bounds the integral of $\widetilde q_A$
there by $C(\varepsilon+A^{-2/3})$, and $q_\star$ is bounded. Hence
\begin{equation}
 \limsup_{A\to\infty}\|\widetilde q_A-q_\star\|_{L^1([-1,1])}\le C\varepsilon.
\end{equation}
Letting $\varepsilon\downarrow0$ proves \eqref{eq:frequency-l1}.

We apply \eqref{g:cell-count} once more and use \eqref{eq:frequency-l1}
after changing variables. This gives one estimate for both the
total count and its distribution,
\begin{equation}\label{eq:interval-count-limit}
 \left|A^{-4/3}N_A(AJ)-\frac{1}{2\pi}\int_Jq_\star(u)\dd u\right|
 \le A^{-4/3}+\frac{1}{2\pi}
      \|\widetilde q_A-q_\star\|_{L^1([-1,1])}\longrightarrow0 .
\end{equation}
For $J=[-1,1]$, the count is $n(A)$ and \eqref{eq:limiting-frequency} gives
\begin{equation}\label{eq:integrated-limiting-frequency}
 \int_{-1}^1q_\star(u)\dd u=\frac32\,c_\star^{1/3}.
\end{equation}
This proves \eqref{eq:cardinality} along saturated amplitudes. Since
the coefficient $3c_\star^{1/3}/(4\pi)$ is positive, \eqref{eq:transfer-all-limit}
gives the same limit for arbitrary amplitudes tending to infinity.
\end{proof}

\subsection{Locations and probabilities of the mass points}
\label{sec:spatial-probabilities}
The integral convergence in \eqref{eq:frequency-l1} also determines the
distribution of the rescaled mass points. The uniform frequency limit
\eqref{g:frequency} gives their gap lengths, and the local mass comparison
\eqref{f:windowflat} then determines their probabilities. Throughout this
subsection, $A$ tends to infinity through saturated amplitudes, as
required by these local estimates.

\begin{proof}[Proof of Corollary~\ref{cor:spatial}]
Eq.~\eqref{eq:interval-count-limit} gives convergence against every
interval indicator and hence every step function on $[-1,1]$. Taking
$J=[-1,1]$ also bounds the total masses uniformly. Approximating any
continuous test function uniformly by step functions therefore gives
\eqref{eq:density}.

At each mass point $q_i=q_A(x_i)$ by the right-hand convention.
In the range of uniform convergence in \eqref{g:frequency}, the limiting
frequency satisfies
\begin{equation}
 q_\star\bigl(\frac{x_i}{A}\bigr)\ge(c_\star\varepsilon)^{1/3}>0,
 \qquad \varepsilon\le \frac{|x_i|}{A}\le1-\varepsilon .
\end{equation}
This lower bound turns the uniform error estimate into the relative
convergence \eqref{eq:gaps}.
\end{proof}

\begin{proof}[Proof of Corollary~\ref{cor:probabilities}]
Fix $0<\varepsilon<1/2$. Each mass point in
$[\varepsilon A,(1-\varepsilon)A]$ is uniformly admissible, because
\begin{equation}
 \min\left\{\frac{x_i}{A^{1/3}},d_i\right\}
 \ge\varepsilon A^{2/3}\longrightarrow\infty.
\end{equation}
Applying \eqref{f:windowflat} at the reference index itself gives
\begin{equation}
 q_i a_i=2\pi(1+o(1)).
\end{equation}
Substituting \eqref{eq:gaps} yields
\begin{equation}\label{eq:bulk-mass-coefficient}
 a_i=\frac{2\pi}{A^{1/3}q_\star(x_i/A)}(1+o(1)).
\end{equation}
Now $p_i=a_i/m_A$ by \eqref{eq:normalized-input-measure} and
$m_A/(2A)\to1$ by \eqref{eq:canonical-total-mass}, which proves
\eqref{eq:probabilities} on the positive interval. The negative
interval follows by reflection, since the reflected atom has the
same probability and $q_\star$ is even.
\end{proof}

\section{Conclusion}\label{sec:conclusion}
This paper studied the support of the capacity-achieving input distribution
for the amplitude-constrained scalar Gaussian channel through Gaussian heat
flow. As the peak amplitude $A$ tends to infinity, we determined the
support cardinality to be asymptotic to
$
 \frac{3}{4\pi}\bigl(\frac{3\pi}{2}\bigr)^{1/3}A^{4/3},
$
including both the growth order and the exact leading coefficient. The analysis connects the channel optimality condition to the
phase evolution along two heat stages, thereby determining the asymptotic spacing
between consecutive mass points at saturated amplitudes. Integrating the
reciprocal spacing gives the support cardinality along these amplitudes,
and comparison with
these amplitudes extends the cardinality asymptotics to arbitrary amplitudes
tending to infinity.

Along saturated amplitudes, we also characterized the limiting spatial
distribution of the rescaled mass points and the leading behavior of their
probabilities. The limiting density of the mass point locations is largest
at the origin and decreases toward the endpoints. The individual
probabilities are asymptotically proportional to the local gap lengths,
uniformly on fixed rescaled intervals separated from the origin and
endpoints.

\appendices
\section{Proof of Proposition~\ref{f:canonical}}\label{app:canonical-estimates}
We use a Gaussian-mixture identity for both the curvature and the
higher derivatives of $v$. The posterior probabilities are
\begin{equation}\label{eq:canonical-posterior-weights}
 \pi_i(y)=\frac{p_i\phi(y-x_i)}{\rho(y)},\qquad 1\le i\le n.
\end{equation}
For fixed $y,c\in\R$, completing the square gives
\begin{equation}\label{eq:canonical-log-increment}
 v(y+t)-v(y)=-(y-c)t-\frac{t^2}{2}
      +\log\sum_i\pi_i(y)\ee^{t(x_i-c)}.
\end{equation}
The exponential sum equals one at zero. Its first two derivatives there
are the posterior first and second moments of $X-c$, so differentiating
its logarithm twice gives
\begin{equation}\label{eq:log-output-curvature}
 v''(y)=\sum_i\pi_i(y)\bigl(x_i-m_{\mathrm p}(y)\bigr)^2-1
 =\operatorname{Var}(X\mid Y=y)-1\ge-1.
\end{equation}
The Gaussian mixture $f$ tends to zero at infinity, so $v$ has a
maximizer $y_0$. Eqs.~\eqref{eq:log-output-score} and
\eqref{eq:log-output-curvature} give posterior mean $y_0$ and variance
at most one there. Convexity of $v(y)+y^2/2$ implies
\begin{equation}\label{eq:log-tangent-at-maximum}
 v(y)\ge v(y_0)-\frac{(y-y_0)^2}{2}.
\end{equation}
Set $y=x_i+Z$ and average over the mass points with weights $\pi_i(y_0)$.
The contact conditions and the posterior variance bound give
\begin{equation}\label{eq:canonical-log-maximum}
 v(y_0)\le\sum_i\pi_i(y_0)h_A(x_i)
       +\frac{1+\sum_i\pi_i(y_0)(x_i-y_0)^2}{2}\le1.
\end{equation}
Thus $0<f\le\ee$ on $\R$.

To obtain a lower bound on $v$ inside the input interval, apply the
convexity of $v(y)+\frac{1}{2}y^2$ at the midpoint of $x$ and $x+2z$.
After rearrangement, this gives
\begin{equation}\label{eq:log-midpoint}
 2v(x+z)\le v(x)+v(x+2z)+z^2.
\end{equation}
Take expectations in \eqref{eq:log-midpoint} with $z=Z$. Since
$\E v(x+Z)=h_A(x)$, \eqref{eq:canonical-log-maximum} and $\E Z^2=1$ give
\begin{equation}\label{eq:canonical-log-interior-lower}
 v(x)\ge 2h_A(x)-2\ge-2,\qquad |x|\le A.
\end{equation}
Thus $f\ge\ee^{-2}$ on the input interval.

The upper bound for $f$ also controls the mass in every unit interval.
At the midpoint of $[y,y+1]$, every atom in that interval contributes
at least its mass times $\phi(\frac{1}{2})$ to $f=\phi*\mu$. Thus
\begin{equation}
 \ee\ge f(y+\frac{1}{2})\ge\phi(\frac{1}{2})\mu([y,y+1]).
\end{equation}
Taking the supremum over $y$ gives \eqref{eq:canonical-unit-mass}
with $C=\frac{\ee}{\phi(1/2)}$.

For the uniform input on $[-A,A]$, convolution with $\phi$ preserves the
upper bound $1/(2A)$ on the density. The output entropy is therefore at
least $\log(2A)$, and optimality gives $m_A\ge2A$ by
\eqref{eq:mass-normalization}. For the opposite bound, McKellips's
capacity bound~\cite{McKellips} and the same normalization give
\begin{equation}
 m_A=\sqrt{2\pi\ee}\,\ee^{\mathcal C(A)}
 \le\sqrt{2\pi\ee}\left(1+\frac{2A}{\sqrt{2\pi\ee}}\right)
 =2A+\sqrt{2\pi\ee}.
\end{equation}
This proves \eqref{eq:canonical-total-mass}.

It remains to bound the derivatives of $v$. Let $c$ be the projection
of $y$ onto $[-A,A]$ and put $z_i=|x_i-c|$. Completing the square gives
\begin{equation}\label{eq:canonical-exponential-moment}
 \sum_i\pi_i(c)\ee^{z_i}
 \le\frac{\ee^{1/2}}{f(c)}\bigl(f(c-1)+f(c+1)\bigr)\le C,
\end{equation}
using \eqref{eq:canonical-log-interior-lower} and $f\le\ee$.
Put $s=|y-c|$. Since $|y-x_i|=s+z_i$, the posterior formula gives
\begin{equation}\label{eq:canonical-posterior-tilt}
 \sum_i\pi_i(y)\ee^{z_i}
 =\frac{\sum_i\pi_i(c)\ee^{z_i}\ee^{-sz_i}}
        {\sum_i\pi_i(c)\ee^{-sz_i}}.
\end{equation}
The functions $\ee^z$ and $\ee^{-sz}$ are respectively nondecreasing
and nonincreasing in $z$. Hence
\begin{equation}
 \sum_{i,j}\pi_i(c)\pi_j(c)
 (\ee^{z_i}-\ee^{z_j})(\ee^{-sz_i}-\ee^{-sz_j})\le0.
\end{equation}
Expanding the sum and using $\sum_i\pi_i(c)=1$ shows that the numerator
in \eqref{eq:canonical-posterior-tilt} is at most its denominator times
$\sum_i\pi_i(c)\ee^{z_i}$. Thus \eqref{eq:canonical-exponential-moment}
also bounds the exponential moment at $y$.
Using $z^k\le k!\ee^z$ for $z\ge0$ gives
\begin{equation}\label{eq:canonical-projected-moments}
 \sum_i\pi_i(y)|x_i-c|^k\le Ck!,\qquad k\ge1.
\end{equation}

The exponential sum in \eqref{eq:canonical-log-increment} equals one
at $t=0$. Repeated differentiation therefore expresses the derivatives
of its logarithm there as polynomials in the signed moments of $x_i-c$.
Eq.~\eqref{eq:canonical-projected-moments} bounds these moments, so
\begin{align}
 |v'(y)|&\le |y-c|+C_1,\\
 |v^{(r)}(y)|&\le C_r,\qquad r\ge2.
\end{align}
Integrating the first bound from $c$ to $y$ and using $-2\le v(c)\le1$
gives
\begin{equation}
 |v(y)|\le2+C_1|y-c|+\frac{|y-c|^2}{2}.
\end{equation}
Since $c$ is the projection of $y$,
\begin{equation}
 |y-c|=\dist(y,[-A,A]).
\end{equation}
The preceding estimates therefore prove
\eqref{eq:canonical-log-derivatives} for every $r\ge0$.

\section{Proof of Lemma~\ref{f:variation}}\label{app:variation-proof}
The zero bound for the indicated independent exponential polynomials
is classical~\cite{AldazKounchevRender}. Fix distinct ordered columns
for $\ee^{xy}$. A singular matrix at distinct ordered rows would give a
nontrivial exponential polynomial with $n$ zeros. The determinant has
therefore constant sign as the ordered rows vary. At $x_i=i-1$ it is
the positive Vandermonde determinant in $\ee^{y_1},\ldots,\ee^{y_n}$.
For distinct sites, positivity for the Gaussian follows by factoring
\begin{equation}
 \phi_t(x-y)=(2\pi t)^{-1/2}\ee^{-x^2/(2t)}\ee^{-y^2/(2t)}\ee^{xy/t}.
\end{equation}
For either kernel, approximate repeated sites by equally spaced distinct
sites in each block. Replacing the rows of a block by their successive
forward differences divided by powers of the spacing is a triangular
transformation with positive diagonal. Do the same for the columns and
let the spacings tend to zero. The confluent determinant is nonnegative.
To exclude zero, note that the column functions at a site $y$ of
multiplicity $m$ span $\ee^{xy}$ times the polynomials of degree below
$m$ for the exponential kernel. For the Gaussian, after division by
$\ee^{-x^2/(2t)}$ they span $\ee^{xy/t}$ times the same polynomial space,
since the $k$th column derivative has polynomial degree exactly $k$.
Thus a nontrivial column combination cannot meet the $n$ prescribed
row zeros counted with multiplicity, again by the exponential-polynomial
zero bound. This proves strict positivity.

For \eqref{eq:gaussian-variation-bound} we use a property of Laplace
transforms that will also be needed after removing the zeros of a heat
evolution. Let $\sigma$ be a nonzero signed measure of finite support
or with a density bounded in absolute value by $C\ee^{-c y^2}$ for
some $c,C>0$. Its Laplace transform
\begin{equation}\label{eq:zero-removal-laplace-transform}
 F(b)=\int_\R\ee^{by}\sigma(\dd y)
\end{equation}
is entire and is not identically zero, by uniqueness of the Fourier
transform on the imaginary axis. If $F(r)=0$ for some real $r$, put
\begin{equation}\label{eq:laplace-division-primitive}
 J(z)=\int_{(-\infty,z]}\ee^{ry}\sigma(\dd y).
\end{equation}
Define
\begin{equation}
 \sigma_1(z)=-\ee^{-rz}J(z).
\end{equation}
Since the integral over the entire line is zero, $J(z)$ also equals
the negative of the integral over $(z,\infty)$. The two tail formulas
give Gaussian decay for $\sigma_1$ (compact support in the atomic
case). Integration by parts against $\dd J(z)=\ee^{rz}\sigma(\dd z)$
therefore gives
\begin{equation}\label{eq:laplace-root-division}
 F(b)=(b-r)\int_\R\ee^{bz}\sigma_1(z)\dd z .
\end{equation}
The transform on the right of \eqref{eq:laplace-root-division} is
$F(b)/(b-r)$, so it is not identically zero and division removes exactly
one zero, with multiplicities counted. The new measure
$\sigma_1(z)\dd z$ has Gaussian decay, allowing the same construction
to be repeated.

Division also reduces sign variation by at least one. If $\sigma_1$ has
$k+1$ ordered Lebesgue points of alternating nonzero signs, then $J$
alternates at those points. They may be chosen away from the finitely many
jumps in the atomic case. Add a point on either side where $|J|$ is
smaller than at the nearest chosen point, using $J(\pm\infty)=0$.
The resulting $k+2$ increments have alternating signs. Each increment is
the signed integral on a disjoint half-open interval of the positive
weight $\ee^{ry}$ against $\sigma$. Each interval therefore contains
a site or a Lebesgue point with that sign. Consequently
\begin{equation}
 \mathcal V(\sigma_1)\le\mathcal V(\sigma)-1.
\end{equation}
Each division in \eqref{eq:laplace-root-division} thus removes one real
zero and at least one sign change. When the variation is finite, iteration gives
\begin{equation}
 \mathcal Z(F)\le\mathcal V(\sigma).
\end{equation}

Finally, take
\begin{equation}
 \sigma(\dd y)=\ee^{-y^2/(2t)}\nu(\dd y).
\end{equation}
Its sign variation equals that of $\nu$, and its transform satisfies
\begin{equation}
 (\mathsf P_t\nu)(x)=\frac{\ee^{-x^2/(2t)}}{\sqrt{2\pi t}}\,
 F\!\left(\frac{x}{t}\right).
\end{equation}
The positive factor and the change of scale preserve all real zero
multiplicities, proving \eqref{eq:gaussian-variation-bound}.

\section{Proof of Lemma~\ref{f:translation}}\label{app:translation-proof}
Fix $0<h<2A$ and use the notation of Lemma~\ref{f:translation}.
For either heat potential at a fixed preterminal time, write
\begin{equation}
 G_h(x)=G(x-h)-G(x).
\end{equation}
Translation commutes with Gaussian convolution, so the translated
difference evolves by the heat equation on each stage. At the join,
\begin{equation}\label{eq:translated-logarithmic-join}
 v(x-h)-v(x)
 =\bigl(f(x-h)-f(x)\bigr)
   \int_0^1\frac{\dd\theta}{(1-\theta)f(x)+\theta f(x-h)}.
\end{equation}
The integral in \eqref{eq:translated-logarithmic-join} is a positive
real analytic function of $x$, because $f$ is positive. Thus the
logarithm preserves the signs and zero multiplicities of the difference.
The terminal difference is nonzero, since
\begin{equation}\label{eq:translated-exterior-value}
 d_h(-A)=h_A(-A-h)<0
\end{equation}
by Proposition~\ref{f:optimizer}. No earlier difference can vanish
identically, since convolution and \eqref{eq:translated-logarithmic-join}
would then make the terminal difference zero as well.

Apply \eqref{eq:gaussian-variation-bound} from the initial measure
$\nu_h$ to the chosen time and from that time to the terminal time.
If either interval crosses the join, use
\eqref{eq:translated-logarithmic-join} between its two convolutions.
The initial measure has finite support. Subsequent first-stage inputs
have Gaussian decay, and \eqref{eq:canonical-log-derivatives} gives
polynomial growth for the second-stage inputs, so the lemma applies at
every step. Together with
the fact that each sign change requires a zero, this gives
\begin{equation}\label{eq:translated-heat-counts}
 \mathcal Z(d_h)\le\mathcal V(G_h)\le\mathcal Z(G_h)\le\mathcal V(\nu_h).
\end{equation}

For the lower bound, let $L=h-A$ and $R=A$ be the endpoints of the
overlap, and let $S$ be the set of $k$ shared sites. At each
$x\in S\cap(L,R)$, both $x-h$ and $x$ are interior contacts. Hence
Proposition~\ref{f:optimizer} gives
\begin{equation}
 d_h(x)=d_h'(x)=0,\qquad x\in S\cap(L,R).
\end{equation}
At a shared endpoint we still have $d_h(x)=0$, although one of the
two contacts need not have zero derivative. Multiplying by the endpoint
factors therefore makes the following quotient analytic at all shared
sites. Define
\begin{equation}\label{eq:shared-site-quotient}
 w(x)=\frac{(x-L)(x-R)d_h(x)}{\displaystyle\prod_{s\in S}(x-s)^2}.
\end{equation}
Each endpoint factor adds one zero, and division removes exactly two
multiplicities at each shared site. Hence
\begin{equation}\label{eq:shared-site-zero-count}
 \mathcal Z(w)=\mathcal Z(d_h)+2-2k.
\end{equation}

We claim that at every nonshared site where $w(x)\ne0$, its sign is that
of the coefficient
\begin{equation}
 c_h(x)=\mu(\{x-h\})-\mu(\{x\}).
\end{equation}
At a site belonging only to the original support, the coefficient
$c_h(x)$ is negative and
\begin{equation}
 d_h(x)=h_A(x-h).
\end{equation}
At a site belonging only to the translated support, the coefficient
$c_h(x)$ is positive and
\begin{equation}
 d_h(x)=-h_A(x).
\end{equation}
By the sign of $h_A$ in
Proposition~\ref{f:optimizer}, the nonzero sign of $d_h$ therefore agrees
with that of $c_h$ outside $[L,R]$ and is opposite inside $(L,R)$.
The factor $(x-L)(x-R)$ reverses exactly the latter signs. At a nonshared
endpoint it makes $w$ zero.

This sign agreement implies a lower bound on $\mathcal Z(w)$ even
when $w$ vanishes at a nonshared site. To see this, assign the sign of
$c_h(x)$ to each nonshared site. Around each such site where $w=0$,
choose a small interval containing no other site or zero, and make
these intervals disjoint. Insert the actual signs of $w$ at the two
ends of each interval, retaining the assigned sign in between.
Insertion cannot reduce the number of sign changes. An odd-order zero
has opposite endpoint signs and accounts for exactly one change in
this three-sign list. An even-order zero has order at least two and
accounts for at most two changes. Between these intervals, any change
between strict signs requires another zero. The total variation is
therefore at most the total zero multiplicity. Using
\eqref{eq:shared-site-zero-count}, we obtain
\begin{equation}\label{eq:nonshared-sign-count}
 \mathcal V(\nu_h^{\mathrm{ns}})\le\mathcal Z(w)
 =\mathcal Z(d_h)+2-2k.
\end{equation}
Together with \eqref{eq:translated-heat-counts}, this proves \eqref{f:deficit}.

To deduce the block assertions, insert the shared sites into the ordered
list of nonshared coefficients. The extreme sites $-A$ and $A+h$ are
nonshared, so each maximal block of shared sites has two bounding signs.
For a block of $r\ge1$ sites, let $j$ be the increase in sign changes
between its two bounds, ignoring zero coefficients. Deleting inserted
signs cannot increase the variation, so $j\ge0$. Moreover, $j$ is
even because the parity of the number of changes is fixed by the two
bounding signs. There are at most $r+1$ successive pairs after
insertion, and consequently
\begin{equation}\label{eq:block-variation-increment}
 0\le j\le r+1\le2r.
\end{equation}
Each block thus contributes a nonnegative even integer $2r-j$. Summing $r$ over the blocks counts all $k$ shared
sites, and summing $j$ gives the increase
$\mathcal V(\nu_h)-\mathcal V(\nu_h^{\mathrm{ns}})$ in sign changes.
The total deficit is therefore a sum of nonnegative even integers.
Eq.~\eqref{f:deficit} bounds this sum above by $2$, so it is either $0$ or $2$.

Since $\mu$ is even, reflection gives $c_h(h-x)=-c_h(x)$. Reflected
blocks therefore have the same deficit. Two distinct reflected blocks
must each have deficit zero, for otherwise their combined deficit would
be at least four. Thus
\begin{equation}
 2r=j\le r+1,
\end{equation}
which forces $r=1$ and $j=2$. Such an increase requires equal bounding signs and a nonzero coefficient
of the opposite sign between them. For a block fixed by reflection, the bounding signs are opposite and
already contribute one change. Thus the increase is at most $r$, and
\begin{equation}\label{eq:fixed-block-size}
 r\le2r-j\le2.
\end{equation}
In particular, the fixed block has a positive even deficit, so it
accounts for the entire deficit of two. If $r=1$, the site is
$\frac{h}{2}$ and antisymmetry makes its coefficient zero. If $r=2$,
then $2r-j=2$ gives $j=2$. The opposite bounding signs alone give one
change, so all three successive pairs must change sign after insertion.

Finally, \eqref{eq:translated-heat-counts} gives
\begin{equation}
 \mathcal Z(G_h)-\mathcal V(G_h)
 \le\mathcal V(\nu_h)-\mathcal Z(d_h).
\end{equation}
Substituting the lower bound for $\mathcal Z(d_h)$ in
\eqref{f:deficit} yields
\begin{equation}\label{eq:zero-variation-deficit}
 0\le\mathcal Z(G_h)-\mathcal V(G_h)
 \le 2-\bigl(2k+\mathcal V(\nu_h^{\mathrm{ns}})-\mathcal V(\nu_h)\bigr).
\end{equation}
Only zeros of odd order change sign, so every multiple zero contributes
at least two to $\mathcal Z(G_h)-\mathcal V(G_h)$. Evenness of $G$ makes
$G_h$ odd about $\frac{h}{2}$. A multiple zero away from this point would
have a reflected partner of the same order, and the pair would contribute
at least four. At the center the order is odd, and an order of five or
more would likewise contribute at least four. Inequality~\eqref{eq:zero-variation-deficit}
excludes both possibilities. If the total deficit is two, it also excludes a triple
zero at the center.

For the terminal assertion, a deficit of two makes both bounds in
\eqref{f:deficit} equal. Thus \eqref{eq:nonshared-sign-count} gives
\begin{equation}
 \mathcal Z(w)=\mathcal V(\nu_h^{\mathrm{ns}}).
\end{equation}
If $\frac{h}{2}$
belongs to neither support, all factors multiplying $d_h$ in
\eqref{eq:shared-site-quotient} are finite and nonzero there. If
the central zero of the odd difference $d_h$ had order at least three,
$w(x)/(x-h/2)^2$ would be analytic with the same signs and zero orders
as $w$ at the nonshared sites. The sign count that gave
\eqref{eq:nonshared-sign-count} would then require at least
$\mathcal V(\nu_h^{\mathrm{ns}})$ real zeros for this quotient, whereas
it has exactly $\mathcal Z(w)-2$. This proves simplicity at the center.

\section{Proof of Proposition~\ref{f:roots}}\label{app:root-motion-proof}
At a fixed preterminal time, let $G$ denote the heat potential on the
current stage and let $u=G'$ denote its spatial derivative. For consecutive
nonnegative mass points $b<c$, write $m=\frac{b+c}{2}$.

We first show that the stage derivative cannot vanish at a positive
mass point or a positive gap midpoint before terminal time.
For a positive interior mass point $b$, translation by $h=2b$ gives a
shared site at the center of reflection and hence a fixed block. For
$h=b+c$, reflection interchanges the shared sites $b,c$, and the open
gap between them contains no site of either support. These two sites
also lie in a fixed block. In both cases Lemma~\ref{f:translation}
gives total deficit two and a simple central zero of the translated
difference. Since $G$ is even,
\begin{equation}\label{eq:translated-central-slope}
 \left.\frac{\mathrm d}{\mathrm dx}
       \bigl(G(x-h)-G(x)\bigr)\right|_{x=h/2}
 =-2G'\!\left(\frac{h}{2}\right)\ne0.
\end{equation}
Taking $h=2b$ and $h=b+c$ proves the required nonvanishing at the
interior mass point $b$ and the midpoint $m$, respectively.

To determine the signs, consider the first heat stage as $t\downarrow0$.
At a positive interior mass point, its own term in
\eqref{eq:mixture-spatial-derivative} vanishes. The nearest other mass
point is strictly inward by \eqref{eq:gap-order}, so its contribution
is negative. Each more distant contribution divided by this nearest
contribution tends to zero exponentially, which gives the negative sign
for small $t$. At the midpoint $m$, the nearest mass points are $b$ and
$c$. Their Gaussian factors agree, and their combined contribution is
positive because $\mu(\{c\})>\mu(\{b\})$. The remaining terms are again
exponentially smaller. Eq.~\eqref{eq:translated-central-slope} and continuity preserve these
signs on each stage, while $v'=\frac{f'}{f}$ preserves them at the
join. For $x\ge A$, every term in
\eqref{eq:mixture-spatial-derivative} is nonpositive and at least one
is negative. The second-stage derivative is also negative there by
\eqref{eq:heat-exterior-slope}. This proves the claimed signs at all
positive mass points and excludes exterior roots. Evenness excludes
exterior roots on the left as well.

For $h=b+c$, the midpoint $m$ lies in a gap of each of the two
supports. We have shown that the total deficit for this translation is
two. The terminal assertion of Lemma~\ref{f:translation} thus gives
\begin{equation}
 d_h'(m)=-2h_A'(m)\ne0.
\end{equation}
Continuity from positive preterminal values yields $h_A'(m)>0$.

There are $n-2$ positive ordinary half-cells. Indeed, for $n=2p$ the
$p-1$ gaps between positive mass points each contribute two, whereas
for $n=2p+1$ the innermost of the $p$ gaps on $[0,A]$ contributes only
one. Before terminal time the derivative has opposite signs at the ends
of each ordinary half-cell, negative then positive for a minimum and
positive then negative for a maximum. Each cell therefore contains
an odd total zero multiplicity. Reflection and the zero at the origin
already account for at least $2(n-2)+1=2n-3$ zeros. If one cell had
multiplicity at least three, its reflection would raise the total to
at least $2n+1$, contrary to Proposition~\ref{f:contacts}. Each cell
therefore contains exactly one simple root, which continues on each
stage by the implicit function theorem.

We next determine the direction of motion. Let $r(t)$ be a positive
ordinary root and take $h=2r(t)$ at a fixed preterminal time. Since
$u(t,r(t))=0$, Taylor expansion at $r=r(t)$ gives
\begin{equation}
 G(r-z)-G(r+z)=-\frac{1}{3}u''(r)z^3+O(z^5).
\end{equation}
Lemma~\ref{f:translation} bounds the central zero order by three, so
$u''(r)\ne0$. The root is simple. Differentiating $u(t,r(t))=0$ in time
and using \eqref{eq:stage-heat-equation} therefore proves the identity
and nonvanishing in \eqref{eq:root-velocity}.
For fixed $x\in(b,m)$, the nearest mass point is $b$, so
\eqref{eq:mixture-spatial-derivative} gives $u(t,x)<0$ for sufficiently
small $t$. The unique root changes the sign from negative to positive
and therefore lies to the right of $x$. For fixed $x\in(m,c)$, the
nearest mass point is $c$ and the sign is positive. Its root changes
the sign from positive to negative and again lies to the right of $x$.
Thus each root tends to the right endpoint of its half-cell as
$t\downarrow0$. Its continuous nonzero velocity must be negative,
because the root remains strictly inside that half-cell.

Let $r$ be an ordinary root at the logarithmic join. Its simplicity
gives $f'(r)=0$ and $f''(r)\ne0$. Differentiating $v=\log f$ at $r$ gives
\begin{align}
 v''(r)&=\frac{f''(r)}{f(r)},\\
 v'''(r)&=\frac{f'''(r)}{f(r)}.
\end{align}
Consequently,
\begin{equation}\label{eq:join-root-velocity}
 -\frac{v'''(r)}{2v''(r)}=-\frac{f'''(r)}{2f''(r)}.
\end{equation}
The bounds in \eqref{eq:canonical-log-derivatives} justify
convergence of the second-stage derivatives at the join. Hence the
one-sided root velocities agree, and \eqref{eq:root-velocity} keeps
the second-stage velocity negative as well.

We now identify the terminal limits. Proposition~\ref{f:contacts} and
the nonnegativity of $h_A$ give
\begin{equation}\label{eq:terminal-interior-curvature}
 h_A''(b)>0
\end{equation}
at every positive interior mass point $b$. For each ordinary half-cell
$(b,m)$, count the simple zero of $h_A'$ at $b$ in place of an interior
root. In $(m,c)$, the terminal derivative is positive at $m$ and negative
just to the left of $c$, by \eqref{eq:terminal-interior-curvature} when
$c<A$ and \eqref{eq:terminal-endpoint-slopes} when $c=A$. It therefore
has odd total multiplicity in $(m,c)$. Together with reflection and one
multiplicity at the origin, these zeros already contribute
\begin{equation}\label{eq:terminal-ordinary-root-count}
 2(n-2)+1=2n-3.
\end{equation}
The derivative is positive both just to the right of $b$ and at $m$,
so any zero in $(b,m)$ would add at least two multiplicities. Any excess
over one multiplicity in $(m,c)$ would likewise add at least two.
Reflection would add the same excess on the negative half-axis, giving
at least $2n+1$ zeros, contrary to Proposition~\ref{f:contacts}.
Consequently, there is no zero in $(b,m)$ and exactly one simple
maximum in $(m,c)$.

Each decreasing branch has a terminal limit strictly below the right
endpoint of its half-cell. That limit is a zero of $h_A'$, so it is
$b$ for a minimum branch and the unique maximum in $(m,c)$ for a
maximum branch. There are no zeros at positive gap midpoints or outside
$[-A,A]$, and every nonzero mass-point zero has already been counted.
Thus the at most two multiplicities left by
\eqref{eq:terminal-ordinary-root-count} can occur only in the stated
central interval, as on the preterminal stages.
Finally, all terminal ordinary roots are simple. The numerator and the
nonzero denominator in \eqref{eq:root-velocity} therefore have finite
limits, proving the finite nonpositive terminal velocities.

\section{Proof of Proposition~\ref{f:depth}}\label{app:depth}
Fix $x\in[-A,A]$ with depth $d=A-|x|\ge1$ and put $\lambda=d^{-1/3}$.
Both assertions will follow from a single estimate for the heat convolution
of the signed measure $\nu=\mu-\dd y$ after multiplication by a weight
centered at $x$. Define this weight by
\begin{equation}\label{eq:depth-window-weight}
 w(y)=\frac{1}{\cosh(\lambda(y-x))}.
\end{equation}
Thus $w(x)=1$ and $\mathsf P_1\nu=f-1$. The relation
$\lambda d=\lambda^{-2}$ matches the decay of $w^2$ outside $[-A,A]$
with that of the Gaussian Fourier multiplier at frequencies of order
$\lambda^{-1}$.

\subsection{The contact condition with a local weight}\label{app:depth-contact}
Let $\sigma=\mathsf P_1(w^2\nu)$ and define the error
\begin{equation}\label{eq:depth-cutoff-error}
 r=\sigma-w^2(f-1).
\end{equation}
By \eqref{eq:canonical-unit-mass}, $|\nu|$ is uniformly bounded on
each unit interval. The bound
\begin{equation}\label{eq:depth-weight-decay}
 w(y)\le2\ee^{-\lambda|y-x|},\qquad y\in\R,
\end{equation}
therefore implies that $w|\nu|$ and $w^2|\nu|$ have finite moments of
every order. The polynomial
bound on $v$ in \eqref{eq:canonical-log-derivatives} therefore permits
interchange of the integrals in
\begin{align}
 \int_\R w^2(f-1)v\,\dd y+\int_\R vr\,\dd y
 &=\int_\R w^2 h_A\,\dd\nu \label{eq:depth-cutoff-duality}\\
 &=-\int_\R w^2 h_A\,\dd y
 \le\int_{|y|>A} w^2 |h_A|\,\dd y .\label{f:cutoffoptimality}
\end{align}
Here \eqref{eq:depth-cutoff-duality} uses $h_A=\mathsf P_1v$ and
Gaussian symmetry. Eq.~\eqref{f:cutoffoptimality} uses the vanishing
of $h_A$ on $\supp\mu$ and its nonnegativity on $[-A,A]$.

For $|y|>A$, put $z=|y|-A$. Then $|y-x|\ge d+z$, and
\eqref{eq:canonical-log-derivatives} gives
\begin{equation}
 |v(y)|\le C(1+z^2).
\end{equation}
The same estimate applies to $h_A(y)=\E v(y+Z)$, because
\begin{equation}
 \dist(y+Z,[-A,A])\le z+|Z|.
\end{equation}
Consequently
\begin{equation}\label{eq:depth-exterior-error}
 \int_{|y|>A} w(y)^2\bigl(|h_A(y)|+v(y)^2\bigr)\dd y
 \le C\ee^{-2\lambda d}\int_0^\infty(1+z^4)\ee^{-2\lambda z}\dd z
 \le C\ee^{-1/\lambda^2}.
\end{equation}
The last inequality uses $0<\lambda\le1$ and $\lambda d=\lambda^{-2}$.
The identity
\begin{equation}
 (f-1)v=v^2\int_0^1\ee^{sv}\dd s\ge0
\end{equation}
holds on all of $\R$. By \eqref{eq:canonical-log-interior-lower},
\begin{equation}
 (f(y)-1)v(y)\ge\ee^{-2}v(y)^2,\qquad |y|\le A.
\end{equation}
Splitting the integral of $w^2v^2$ at $\pm A$ therefore gives
\begin{align}
 \ee^{-2}\|wv\|_2^2
 &\le\int_\R w^2(f-1)v\,\dd y+
        \ee^{-2}\int_{|y|>A}w^2v^2\,\dd y\label{eq:depth-split-global}\\
 &\le C\ee^{-1/\lambda^2}+\|wv\|_2\,\|r/w\|_2 ,
       \label{eq:depth-localized}
\end{align}
where \eqref{eq:depth-localized} follows from \eqref{f:cutoffoptimality}
and \eqref{eq:depth-exterior-error}. We next bound the last norm.

\subsection{A Fourier estimate for the weighted convolution}\label{app:depth-translates}
For $\alpha\in\{-1,1\}$ put
\begin{equation}
 \sigma_\alpha(y)=\ee^{\alpha\lambda(y-x)}\sigma(y).
\end{equation}
Both the Fourier decay and the effect of the weight follow by completing
the square in the Gaussian. For each real $s$, Gaussian decay gives absolute
convergence because $|\nu|$ is bounded on every unit interval. Thus
\begin{equation}\label{eq:depth-tilted-output}
 \mathsf P_1\!\left(\ee^{s(\cdot-x)}w^2\nu\right)(y)
 =\ee^{s(y-x)+s^2/2}\sigma(y+s).
\end{equation}
For $s=\alpha\lambda$ the measure on the left has total variation at
most $C/\lambda$. Indeed,
\begin{equation}
 \ee^{\alpha\lambda(y-x)}w(y)\le2,\qquad y\in\R,
\end{equation}
and summing \eqref{eq:depth-weight-decay} on unit intervals gives
\begin{equation}
 \int_\R\ee^{\alpha\lambda(y-x)}w(y)^2\,|\nu|(\dd y)
 \le2\int_\R w(y)\,|\nu|(\dd y)\le\frac{C}{\lambda}.
\end{equation}
Here the last bound uses \eqref{eq:canonical-unit-mass}.
Evaluating \eqref{eq:depth-tilted-output}
at $y-\alpha\lambda$ expresses $\sigma_\alpha$ as a translate of this
heat convolution times $\ee^{\lambda^2/2}$. In particular,
\begin{equation}\label{eq:depth-window-transform-bound}
 |\widehat{\sigma_\alpha}(\xi)|\le(C/\lambda)\ee^{-\xi^2/2}.
\end{equation}
Thus $\sigma_\alpha\in L^2$. Taking the average gives
\begin{equation}
 \frac{\sigma}{w}=\frac{\sigma_1+\sigma_{-1}}{2}\in L^2.
\end{equation}
The same bound on the exponential coefficient gives
\begin{equation}\label{eq:depth-tilted-comparison}
 |\sigma_\alpha(y)|\le\frac{2|\sigma(y)|}{w(y)},\qquad y\in\R.
\end{equation}

Next expand $w(z)^{-2}=\cosh^2(\lambda(z-x))$ into exponentials
in the identity $f-1=\mathsf P_1\nu$.
Using \eqref{eq:depth-tilted-output} with $s=2\alpha\lambda$ yields
\begin{equation}\label{eq:depth-output-recovery}
 (f-1)(y)=\frac{\sigma(y)}2+
 \frac14\sum_{\alpha\in\{-1,1\}}
       \ee^{\alpha\lambda(y-x)}\sigma_\alpha(y+2\alpha\lambda).
\end{equation}
The expansion of $\sigma(y)/w(y)^2$ has the same expression with
$\sigma_\alpha(y)$ in place of $\sigma_\alpha(y+2\alpha\lambda)$.
Subtracting and multiplying by $w(y)$ gives
\begin{equation}\label{eq:depth-transition-error}
 \frac{r(y)}{w(y)}
 =\frac14\sum_{\alpha\in\{-1,1\}}w(y)\ee^{\alpha\lambda(y-x)}
       \bigl[\sigma_\alpha(y)-\sigma_\alpha(y+2\alpha\lambda)\bigr].
\end{equation}
Each coefficient $w(y)\ee^{\alpha\lambda(y-x)}$ is at most two.

Fix $0<\varepsilon<1$. The multiplier of either difference in
\eqref{eq:depth-transition-error} has modulus $2|\sin(\lambda\xi)|$.
For $|\xi|\le\varepsilon/\lambda$ this is at most $2\varepsilon$.
On its complement use $2|\sin(\lambda\xi)|\le2\lambda|\xi|$ and
\eqref{eq:depth-window-transform-bound}. The Fourier norm identity gives
\begin{equation}
 \|\sigma_\alpha-\sigma_\alpha(\cdot+2\alpha\lambda)\|_2
 \le 2\varepsilon\|\sigma_\alpha\|_2+
 C\left(\int_{|\xi|>\varepsilon/\lambda}\xi^2\ee^{-\xi^2}\dd\xi\right)^{1/2}.
\end{equation}
The last term is at most $C\exp(-\varepsilon^2/(4\lambda^2))$
by retaining half the Gaussian exponent in the integral.
Write $R=\|r/w\|_2$ and $D=\|\sigma/w\|_2$.
Eq.~\eqref{eq:depth-tilted-comparison} gives $\|\sigma_\alpha\|_2\le2D$.
Substituting the preceding Fourier estimate into
\eqref{eq:depth-transition-error} therefore yields
\eqref{eq:depth-pairing-translation-bound}, with an absolute constant
independent of $\varepsilon$,
\begin{align}
 R&\le C\varepsilon D+C\exp\!\left(-\frac{\varepsilon^2}{4\lambda^2}\right),
       \label{eq:depth-pairing-translation-bound}\\
 D&\le \ee\|wv\|_2+R .\label{eq:depth-window-output}
\end{align}
For \eqref{eq:depth-window-output}, divide \eqref{eq:depth-cutoff-error}
by $w$ and use the bound
\begin{equation}
 |f-1|=|\ee^v-1|\le\ee |v|,
\end{equation}
which follows from $v\le1$ and the mean value theorem.

Fix $\varepsilon>0$ so that $C\varepsilon\le\ee^{-3}/4$.
Substituting \eqref{eq:depth-window-output} into
\eqref{eq:depth-pairing-translation-bound} and absorbing $C\varepsilon R$
gives
\begin{equation}
 R\le2\ee C\varepsilon\|wv\|_2+C\ee^{-c/\lambda^2}
   \le\frac{\ee^{-2}}2\|wv\|_2+C\ee^{-c/\lambda^2}.
\end{equation}
Eq.~\eqref{eq:depth-localized} consequently implies
\begin{equation}
 \frac{\ee^{-2}}2\|wv\|_2^2
 \le C\ee^{-c/\lambda^2}(1+\|wv\|_2).
\end{equation}
The positive root of this quadratic is at most
$C\ee^{-c/(2\lambda^2)}$. Using \eqref{eq:depth-window-output} and
decreasing $c>0$ therefore yields
\begin{equation}\label{eq:depth-local-convolution}
 \|wv\|_2+\|\sigma/w\|_2\le C\ee^{-c/\lambda^2}.
\end{equation}
Since $w\le1$, this also bounds $\|\sigma\|_2$.

\subsection{Masses and derivatives}\label{app:depth-masses-derivatives}
For the mass bound take $x=x_i$, with $d_i\ge1$. For $L>0$ let
\begin{equation}\label{eq:depth-mass-test-definition}
 k_L(y)=\left|\frac{1}{L}\int_{-L/2}^{L/2}\ee^{\ii y\xi}\dd\xi\right|^2 .
\end{equation}
The kernel is nonnegative and equals one at zero. Expanding the square gives
\begin{equation}\label{eq:depth-mass-test-transform}
 \widehat k_L(\xi)=\frac{2\pi}{L}\max\left\{1-\frac{|\xi|}{L},0\right\}.
\end{equation}
In particular, its integral is the transform value at zero. Splitting
$w^2\mu=w^2\dd y+w^2\nu$ and using $w(x_i)=1$ gives
\begin{align}
 a_i&\le\int_\R k_L(y-x_i)w(y)^2\,\mu(\dd y)\\
 &\le\frac{2\pi}{L}
   +\frac{1}{2\pi}\int_{-L}^L|\widehat k_L(\xi)|
                    \ee^{\xi^2/2}|\widehat\sigma(\xi)|\dd\xi
        \label{eq:depth-local-mass}\\
 &\le\frac{2\pi}{L}
       +C L^{-1/2}\exp\!\left(\frac{L^2}{2}-\frac{c}{\lambda^2}\right).
       \label{eq:depth-mass-frequency-bound}
\end{align}
To justify \eqref{eq:depth-local-mass}, apply Fourier inversion to $k_L$.
Its transform is integrable by \eqref{eq:depth-mass-test-transform},
and the signed measure $w^2\nu$ has finite total variation.
Fubini's theorem and $\sigma=\mathsf P_1(w^2\nu)$ therefore give
\begin{equation}\label{eq:depth-kernel-pairing}
 \int_\R k_L(y-x_i)w(y)^2\,\nu(\dd y)
 =\frac{1}{2\pi}\int_{-L}^L
 \ee^{-\ii\xi x_i}\widehat k_L(\xi)\ee^{\xi^2/2}
 \widehat\sigma(-\xi)\dd\xi.
\end{equation}
Taking absolute values proves \eqref{eq:depth-local-mass}, since
$\sigma$ is real. For \eqref{eq:depth-mass-frequency-bound},
\eqref{eq:depth-mass-test-transform} bounds the kernel transform by
$2\pi/L$ on $[-L,L]$. The integral Cauchy--Schwarz inequality and
\eqref{eq:depth-local-convolution} then give the stated factor $CL^{-1/2}$.
Choose $L=\sqrt c/\lambda$ in \eqref{eq:depth-mass-frequency-bound}. Since
$L^{1/2}\ee^{-L^2/2}$ is bounded, this gives
\begin{equation}
 a_i\le\frac{C}{L}\le C d_i^{-1/3},\qquad d_i\ge1.
\end{equation}
In this range, $1+d_i\le2d_i$. For $d_i<1$, the bound $a_i\le C$
in \eqref{eq:canonical-unit-mass} and $1+d_i<2$ give the same conclusion
with $1+d_i$ in place of $d_i$. This proves \eqref{eq:depth-mass}.

For the derivative bounds, fix an integer $r\ge0$ and a point $x$ with
$d(x)\ge3$. Use the weight centered at $x$ with $\lambda=d(x)^{-1/3}$,
and write $F=f-1$ and $I=[x-1,x+1]$. On $I$ the weight satisfies
$w\ge1/\cosh(1)$. Thus \eqref{eq:depth-local-convolution} and
$|F|\le\ee|v|$ give
\begin{equation}\label{eq:depth-local-output}
 \|F\|_{L^2(I)}\le C\ee^{-cd(x)^{2/3}}.
\end{equation}
The derivatives of the Gaussian satisfy
\begin{equation}
 |\phi^{(r+1)}(y)|\le C_r\ee^{-y^2/4}.
\end{equation}
Partitioning the convolution integral into unit intervals and applying
\eqref{eq:canonical-unit-mass} therefore gives
\begin{equation}\label{eq:depth-uniform-derivative}
 \|F^{(r+1)}\|_\infty\le C_r.
\end{equation}

Choose a fixed nonnegative smooth function $\psi$ supported in $(-1,1)$
with integral one. For $0<\ell\le1$, put
\begin{equation}
 \psi_\ell(y)=\frac{1}{\ell}\psi\!\left(\frac y\ell\right).
\end{equation}
The mean value theorem and \eqref{eq:depth-uniform-derivative} imply
\begin{equation}
 |F^{(r)}(x)-(\psi_\ell*F^{(r)})(x)|\le C_r\ell.
\end{equation}
Integration by parts transfers the $r$ derivatives to $\psi_\ell$.
The function $y\mapsto\psi_\ell^{(r)}(x-y)$ is supported in $I$.
The integral Cauchy--Schwarz inequality gives
\begin{equation}
 |(\psi_\ell*F^{(r)})(x)|
 \le\|\psi_\ell^{(r)}\|_2\|F\|_{L^2(I)}
 \le C_r\ell^{-r-1/2}\|F\|_{L^2(I)}.
\end{equation}
Together with \eqref{eq:depth-local-output}, these estimates yield
\begin{equation}
 |F^{(r)}(x)|\le C_r\left(\ell+
          \ell^{-r-1/2}\ee^{-cd(x)^{2/3}}\right).
\end{equation}
Taking
\begin{equation}
 \ell=\exp\!\left(-\frac{c\,d(x)^{2/3}}{r+3/2}\right)
\end{equation}
makes both terms at most a constant times $\ell$ and proves
\eqref{eq:depth-derivatives} for every $r\ge0$.

\section{Proof of Proposition~\ref{f:endpoint}}\label{app:endpoint}
\subsection{Gap bound}
We first prove \eqref{eq:depth-gap}. By symmetry, it suffices to consider
a gap $[x_i,x_{i+1}]$ with nonnegative midpoint. Then
$x_{i+1}>0$ and $x_{i+1}\ge|x_i|$, so
\eqref{eq:outer-half-gap-mass} applies at the right endpoint, including
when the midpoint is zero. Combining this inequality with
\eqref{eq:depth-mass} gives
\begin{equation}\label{eq:gap-at-outer-mass}
 g_i\le \ee^2a_{i+1}\le C(1+d_{i+1})^{-1/3}.
\end{equation}
In particular, $g_i\le C$. Since $d(x)=A-|x|$, every
$x\in[x_i,x_{i+1}]$ satisfies
\begin{equation}\label{eq:gap-depth-comparison}
 1+d(x)\le 1+d_{i+1}+g_i
 \le(1+C)(1+d_{i+1}).
\end{equation}
Multiplying \eqref{eq:gap-at-outer-mass} by $(1+d(x))^{1/3}$ and
using \eqref{eq:gap-depth-comparison} proves \eqref{eq:depth-gap}.

\subsection{Endpoint product bound}
Since $h_A=\mathsf P_1v$, integration by parts in $\mathsf P_1v''$ gives
\begin{equation}\label{eq:endpoint-heat-identity}
 h_A''(x)+xh_A'(x)=\int_\R y\phi(y-x)v'(y)\dd y.
\end{equation}
The Gaussian tails and the polynomial bounds in
\eqref{eq:canonical-log-derivatives} justify this integration.
Multiply \eqref{eq:endpoint-heat-identity} by $a_i$ at $x=x_i$ and sum.
Since $f=\sum_i a_i\phi(\cdot-x_i)$ and $fv'=f'$, a further integration
by parts yields
\begin{equation}\label{eq:endpoint-contact-identity}
 \sum_i a_i\bigl[h_A''(x_i)+x_i h_A'(x_i)\bigr]
 =\int_\R yf'(y)\dd y=-m_A.
\end{equation}

The interior mass points satisfy $h_A'(x_i)=0$, while the two endpoint
terms sum to $-2Aa_ns_A$. Moreover, the interior contacts have
$h_A''(x_i)\ge0$, and $h_A''=\mathsf P_1v''\ge-1$ by
\eqref{eq:log-output-curvature}. Rearranging
\eqref{eq:endpoint-contact-identity} therefore gives
\begin{equation}\label{eq:endpoint-product-squeeze}
 a_ns_A=\frac{m_A+\sum_i a_i h_A''(x_i)}{2A}
 \ge\frac{m_A-2a_n}{2A}\ge1-\frac{a_n}{A}.
\end{equation}
The last inequality uses $m_A\ge2A$ from
\eqref{eq:canonical-total-mass}. Since $a_n\le C$ by
\eqref{eq:canonical-unit-mass}, choosing $A_0$ sufficiently large proves
\eqref{eq:productresult}.

\section{Proof of Proposition~\ref{f:costcount}}\label{app:source-count-proof}
We compare the interpolation costs at interior mass points with a
bounded-cost endpoint interpolant. A strip estimate then bounds the
number of mass points in a short interval. Covering and the gap ordering
\eqref{eq:gap-order} give the interval counts and spacing bounds.

\subsection{Interpolation costs and the strip estimate}\label{f:interpolation}
We use the real Hilbert space
\begin{equation}\label{eq:interpolation-space}
 \mathscr H=\{\mathsf P_{\frac{1}{2}}k:k\in L^2(\R,\R)\}.
\end{equation}
For $\gamma=\mathsf P_{\frac{1}{2}}k$, define
$\|\gamma\|_{\mathscr H}=\|k\|_2$.
The Fourier multiplier $\ee^{-\xi^2/4}$ never vanishes, so the preimage
$k$ is unique.
For $e_x=\phi_{1/2}(\cdot-x)$ and $\gamma=\mathsf P_{1/2}k$, Gaussian
decay justifies differentiation in $L^2$ and gives
\begin{equation}\label{eq:interpolation-value-representer}
 \gamma^{(r)}(x)=\langle k,\partial_x^r e_x\rangle_{L^2},
 \qquad r=0,1.
\end{equation}
The inner products of these representers follow by differentiating
\begin{equation}\label{eq:interpolation-gram-kernel}
 \langle e_x,e_y\rangle_{L^2}=\phi_1(x-y).
\end{equation}
Let $\mathbf M$ be the Gram matrix of $e_x$ and $\partial_xe_x$,
evaluated at $x=x_j$ in increasing order of $j$. Its determinant is positive by
Lemma~\ref{f:variation}. Define
\begin{equation}\label{f:cardinal}
 c_i=\min\bigl\{\|\gamma\|_{\mathscr H}^2:\gamma\in\mathscr H,
 \gamma(x_j)=0,\ \gamma'(x_j)=\delta_{ij},\quad 1\le j\le n\bigr\}.
\end{equation}
Projection onto the span of the representers preserves the constraints
and decreases the norm. In that span the coefficient vector is uniquely
$\mathbf M^{-1}\mathbf e_{2i}$, where $\mathbf e_{2i}$ selects the derivative
at $x_i$. Thus the minimum exists and equals $(\mathbf M^{-1})_{2i,2i}>0$.
The lower bound on $c_i$ will use the nonnegative strip kernel
\begin{equation}\label{eq:strip-kernel-definition}
 k_{\mathrm{strip}}(s)=-\log\tanh\!\left(\frac{\pi|s|}{2}\right),
 \qquad s\ne0.
\end{equation}
This kernel is integrable because its singularity at zero is
logarithmic and its decay at infinity is exponential.
Its normalization can be computed directly. For $s>0$, the power
series for the logarithm gives
\begin{equation}
 k_{\mathrm{strip}}(s)
 =\log\frac{1+\ee^{-\pi s}}{1-\ee^{-\pi s}}
 =2\sum_{\ell=0}^{\infty}\frac{\ee^{-(2\ell+1)\pi s}}{2\ell+1}.
\end{equation}
All terms are nonnegative. Termwise integration, evenness, and
$\sum_{\ell\ge0}(2\ell+1)^{-2}=\pi^2/8$ therefore give
\begin{equation}\label{eq:strip-kernel-mass}
 \int_{\R}k_{\mathrm{strip}}(s)\dd s
 =\frac{4}{\pi}\sum_{\ell=0}^{\infty}\frac{1}{(2\ell+1)^2}
 =\frac{\pi}{2}.
\end{equation}

\begin{lemma}\label{f:strip}
Let $t,h>0$, let $k\in L^2(\R)$, and put $F=\mathsf P_t k$.
Suppose $F$ vanishes at the points of a finite multiset $\mathcal R$,
with at least their specified multiplicities. Define
\begin{equation}\label{eq:strip-zero-product}
 p_h(z)=\prod_{r\in\mathcal R}\tanh\!\left(\frac{\pi(z-r)}{4h}\right),
 \qquad \mathcal R\subset\R .
\end{equation}
Then, throughout the closed strip $|\operatorname{Im}z|\le h$,
\begin{equation}\label{eq:strip-heat-majorant}
 |F(z)|\le (4\pi t)^{-1/4}\ee^{h^2/(2t)}\|k\|_2\,|p_h(z)|.
\end{equation}
In particular, for each $i$ and every $h>0$, the interpolation cost
in \eqref{f:cardinal} satisfies
\begin{equation}\label{f:stripbound}
 \log c_i\ge -2h^2+2\log h+\frac{1}{2}\log(2\pi)
   +4\sum_{j\ne i}k_{\mathrm{strip}}\!\left(\frac{x_j-x_i}{2h}\right).
\end{equation}
\end{lemma}
\begin{proof}
Convolution with $\phi_t(z-\cdot)$ defines an entire extension of $F$,
since the Gaussian and its complex derivatives have integrable
$L^2$ majorants on compact subsets of $\mathbb C$. For $z=x+\ii y$,
\begin{equation}\label{eq:strip-pointwise-bound}
 |F(z)|\le\|\phi_t(z-\cdot)\|_2\|k\|_2
 =(4\pi t)^{-1/4}\ee^{y^2/(2t)}\|k\|_2 .
\end{equation}
For a real zero $r$, the conformal map
\begin{equation}
 \zeta_r(z)=\tanh\!\left(\frac{\pi(z-r)}{4h}\right)
\end{equation}
sends the open strip onto the unit disk and $r$ to zero. If a bounded
analytic function $H$ on the strip vanishes at $r$, Schwarz's lemma
applied to $H\circ\zeta_r^{-1}$ gives
\begin{equation}
 |H(z)|\le\|H\|_{\infty}|\zeta_r(z)|.
\end{equation}
Thus $H/\zeta_r$ extends analytically through $r$ and has supremum norm
at most $\|H\|_{\infty}$. Apply this operation successively to the zeros
in $\mathcal R$, starting from the uniform bound in
\eqref{eq:strip-pointwise-bound} for $|y|<h$.
This proves \eqref{eq:strip-heat-majorant} in the open strip, and
continuity includes the boundary.

Choose a minimizing interpolant in \eqref{f:cardinal}, so that
$F=\mathsf P_{1/2}k$ with $\|k\|_2^2=c_i$. Include $x_i$ once in
$\mathcal R$ and each other mass point twice. Since $F'(x_i)=1$,
dividing \eqref{eq:strip-heat-majorant} by $|x-x_i|$ and letting
$x\to x_i$ on the real axis gives
\begin{equation}\label{eq:strip-cost-before-log}
 1\le (2\pi)^{-1/4}\ee^{h^2}\sqrt{c_i}\,
       \frac{\pi}{4h}
       \prod_{j\ne i}
       \tanh^2\!\left(\frac{\pi(x_i-x_j)}{4h}\right).
\end{equation}
Here $\pi/(4h)$ is the derivative at $x_i$ of its single factor.
All remaining factors are strictly positive after squaring.
Taking logarithms in \eqref{eq:strip-cost-before-log} and using
\eqref{eq:strip-kernel-definition} gives the right side of
\eqref{f:stripbound} plus $2\log(4/\pi)$. This constant is positive,
which proves the stated bound.
\end{proof}

\subsection{Comparison of interpolation costs}\label{app:comparison}
Saturation determines the number of zeros of $f'$. Their positions and
\eqref{eq:depth-gap} control the change of interpolation cost between
mass points.
 
\begin{lemma}\label{f:cost-comparison}
There is an absolute constant $C$ such that at every saturated amplitude,
the cost at an inward mass point satisfies
\begin{equation}\label{eq:cost-outward-comparison}
 \log\frac{c_i}{c_j}\le C|x_i-x_j|^{2/3},
 \qquad 1\le i,j\le n,\quad |x_i|\le|x_j|.
\end{equation}
\end{lemma}
\begin{proof}
For strictly increasing lists $\mathbf s,\mathbf t$ of length $m$, set
\begin{equation}\label{eq:gaussian-list-determinant}
 D(\mathbf s,\mathbf t)=\det[\phi_1(s_k-t_r)]_{k,r=1}^m.
\end{equation}
We also allow a site to occur twice, representing $e_x$ and
$\partial_xe_x$ in that order. Their inner products are the corresponding
derivatives of \eqref{eq:interpolation-gram-kernel}.
All these determinants are positive by Lemma~\ref{f:variation}.
Define their normalized logarithm by
\begin{equation}\label{eq:normalized-list-determinant}
 \mathcal L(\mathbf s,\mathbf t)
 =\log D(\mathbf s,\mathbf t)
 -\frac{1}{2}\log D(\mathbf s,\mathbf s)
 -\frac{1}{2}\log D(\mathbf t,\mathbf t).
\end{equation}

Let $\mathbf s^{(i)}$ contain $x_i$ once and every other mass point twice.
Deleting the row and column for the derivative at $x_i$ leaves the
Gram matrix for this list. The diagonal cofactor formula therefore gives
\begin{equation}\label{eq:cost-gram-minor}
 c_i=(\mathbf M^{-1})_{2i,2i}
     =\frac{D(\mathbf s^{(i)},\mathbf s^{(i)})}{\det\mathbf M}.
\end{equation}

At the saturated amplitude, let $\mathbf z$ be the increasing
list of the $m=2n-1$ zeros of $f'$. Form the $m\times2n$
array of inner products between the value representers at
$\mathbf z$ and the value-derivative representers at the mass
points. Deleting column $2i$ gives
$D(\mathbf z,\mathbf s^{(i)})>0$, so the array has rank $m$
and a one-dimensional null space.
The vector $(0,a_1,\ldots,0,a_n)^\top$ belongs to this null space because
\begin{equation}\label{eq:cost-root-null-vector}
 \sum_{r=1}^n a_r\partial_{x_r}\phi_1(z_k-x_r)
 =-f'(z_k)=0,\qquad 1\le k\le m.
\end{equation}
Expanding a determinant with a repeated row shows that the
signed column-deletion minors form another null vector.
The derivative columns all have even index, so their signs agree.
Proportionality of the two null vectors therefore yields
\begin{equation}\label{eq:cost-null-minor-ratio}
 \frac{D(\mathbf z,\mathbf s^{(i)})}
      {D(\mathbf z,\mathbf s^{(j)})}
 =\frac{a_i}{a_j}.
\end{equation}
Substituting Eqs.~\eqref{eq:cost-gram-minor} and
\eqref{eq:cost-null-minor-ratio} into
\eqref{eq:normalized-list-determinant}, and using symmetry of $D$, gives
\begin{equation}\label{f:cofactor}
 \mathcal L(\mathbf s^{(i)},\mathbf z)-\mathcal L(\mathbf s^{(j)},\mathbf z)
 =\log\frac{a_i}{a_j}-\frac12\log\frac{c_i}{c_j}.
\end{equation}
It remains to bound the difference on the left.

For strictly increasing lists, write $F=\log D$ and set
$w_{kr}=\partial_{s_k}\partial_{t_r}F$. These mixed partial
derivatives are positive. To see this, let $D^-$ be the minor
obtained by deleting row $k$ and column $r$. Let $D^+$ be the
determinant obtained by inserting the corresponding derivative row
and derivative column immediately after the original row and column.
Elimination of the common block with determinant $D^-$ gives
\begin{equation}\label{f:scalar-determinant-identity}
 D^2w_{kr}
 =D\,\partial_{s_k}\partial_{t_r}D
       -(\partial_{s_k}D)(\partial_{t_r}D)
 =D^-D^+>0.
\end{equation}
The strict inequality follows from Lemma~\ref{f:variation}, applied
to the ordered lists with the inserted derivative conditions.

These derivatives also have unit row and column sums. Differentiating
under a common translation of the column sites and factoring the
Gaussian entries gives
\begin{equation}\label{eq:determinant-list-translation}
 \sum_r\partial_{t_r}F(\mathbf s,\mathbf t)=\sum_k(s_k-t_k).
\end{equation}
Differentiating in $s_k$ yields $\sum_r w_{kr}=1$.
Symmetry of $F$ gives $\sum_k w_{kr}=1$.

We now compare the normalized determinants. Fix $i<j$ and put
$L=x_j-x_i$. For $\delta>0$, add $\delta k$ to coordinate $k$ of
each of the lists $\mathbf s^{(i)},\mathbf s^{(j)},\mathbf z$.
Denote the resulting strictly increasing lists by
$\mathbf S,\mathbf T,\mathbf Z$, respectively.
Interpolate between the first two lists by
\begin{equation}
 \mathbf p(a)=\mathbf T+a(\mathbf S-\mathbf T),\qquad 0\le a\le1.
\end{equation}
Apply the scalar mean value theorem to $\mathcal L(\mathbf p(a),\mathbf Z)$.
For some $0<a<1$, with $\mathbf C=\mathbf p(a)$, symmetry of $F$ in its
two lists makes this difference
\begin{equation}\label{eq:cost-directional-difference}
 \mathcal L(\mathbf S,\mathbf Z)-\mathcal L(\mathbf T,\mathbf Z)
 =\sum_k(S_k-T_k)
   \bigl[\partial_{s_k}F(\mathbf C,\mathbf Z)
        -\partial_{s_k}F(\mathbf C,\mathbf C)\bigr].
\end{equation}
For this fixed $\mathbf C$, apply the scalar mean value theorem to the
sum in \eqref{eq:cost-directional-difference} as its second argument moves
linearly from $\mathbf C$ to $\mathbf Z$. Every intermediate list is
strictly increasing. With $\alpha_k=|S_k-T_k|$ and $\beta_r=|Z_r-C_r|$,
the chain rule and $w_{kr}>0$ give, for some $0<b<1$,
\begin{equation}\label{f:transport}
 \bigl|\mathcal L(\mathbf S,\mathbf Z)-\mathcal L(\mathbf T,\mathbf Z)\bigr|
 \le\sum_{k,r}w_{kr}\alpha_k\beta_r,
\end{equation}
where $w_{kr}$ is evaluated at
$(\mathbf C,\mathbf C+b(\mathbf Z-\mathbf C))$ and has unit row and
column sums. Subtracting the same coordinate perturbation from each list
leaves $\alpha_k$ and $\beta_r$ unchanged.
The odd coordinates of $\mathbf s^{(i)}$ and $\mathbf s^{(j)}$ coincide.
Their even coordinates differ only at indices $2r$ with
$i\le r<j$, where
\begin{equation}\label{eq:cost-source-displacement}
 s_{2r}^{(i)}-s_{2r}^{(j)}=x_{r+1}-x_r=g_r.
\end{equation}
Consequently
\begin{equation}\label{eq:cost-total-displacement}
 \sum_{k=1}^m\alpha_k=\sum_{r=i}^{j-1}g_r=L.
\end{equation}

We next bound the coordinate displacements using the root locations.
At a saturated amplitude all $2n-1$ zeros of $f'$ are simple.
Proposition~\ref{f:roots} locates $2n-4$ ordinary roots.
Besides the origin, the remaining two roots lie in the central gap
when $n$ is even, and one lies in each gap adjacent to the origin when
$n$ is odd, by symmetry. Thus each open source gap contains exactly
two nonzero roots. Restoring the origin in the ordered list gives
\begin{align}
 x_r&<z_{2r}<x_{r+1},\qquad 1\le r<n,\label{eq:cost-root-rank-bound}\\
 x_{\max\{1,r-1\}}&\le z_{2r-1}\le x_{\min\{n,r+1\}},
       \qquad 1\le r\le n.
\end{align}
The odd coordinates of both source lists equal $x_r$.
Their even coordinates, and hence those of $\mathbf C$ after subtracting
the coordinate perturbation, belong to $[x_r,x_{r+1}]$. Therefore
\begin{align}
 \beta_{2r}&\le g_r,\qquad 1\le r<n,\\
 \beta_{2r-1}&\le\max\{g_{r-1},g_r\},\qquad 1\le r\le n,
\end{align}
where we set $g_0=g_n=0$ for these endpoint bounds.
Each gap appears at most three times in these estimates.

Let $C_{\mathrm g}$ be the constant in \eqref{eq:depth-gap}. For
$\lambda>0$, that estimate implies
\begin{equation}
 g_r>\lambda\quad\Longrightarrow\quad
 d(x)<\left(\frac{C_{\mathrm g}}{\lambda}\right)^3,
 \qquad x\in[x_r,x_{r+1}].
\end{equation}
Integrating \eqref{eq:depth-gap} over these disjoint gaps and then over
the two endpoint regions gives
\begin{equation}\label{eq:large-gap-square-tail}
 \sum_{g_r>\lambda}g_r^2
 \le 2C_{\mathrm g}\int_0^{(C_{\mathrm g}/\lambda)^3}
                  (1+t)^{-1/3}\dd t\le C\lambda^{-2}.
\end{equation}
Here $g_r^2$ is the integral of $g_r$ over its gap, and the final
bound follows by integrating $t^{-1/3}$. Split \eqref{f:transport}
at $\beta_r=\lambda$. The row sums bound the first part by $\lambda L$.
In the second part, bound each product by the square of its larger
coordinate. That coordinate exceeds $\lambda$. Using the row and column sums gives
\begin{align}
 \sum_{k,r}w_{kr}\alpha_k\beta_r
 &\le\lambda L+\sum_{\alpha_k>\lambda}\alpha_k^2+
                         \sum_{\beta_r>\lambda}\beta_r^2\\
 &\le\lambda L+C\sum_{g_r>\lambda}g_r^2
 \le\lambda L+C\lambda^{-2}.\label{eq:cost-weighted-tail}
\end{align}
Eq.~\eqref{eq:cost-weighted-tail} uses the gap multiplicities established
in \eqref{eq:cost-source-displacement} and~\eqref{eq:cost-root-rank-bound},
followed by \eqref{eq:large-gap-square-tail} with threshold $\lambda$. With $\lambda=L^{-1/3}$,
Eqs.~\eqref{f:transport} and \eqref{eq:cost-weighted-tail} bound the
normalized difference by $CL^{2/3}$ uniformly in $\delta$.
As $\delta\downarrow0$, replace the second representer in each repeated
pair by its difference from the first, divided by $\delta$. The
representers converge in $L^2$ to the value and derivative representers
at the repeated site. If a list has $p$ repeated pairs, these operations
divide its cross determinant by $\delta^p$ and its self determinant by
$\delta^{2p}$. The powers cancel in \eqref{eq:normalized-list-determinant}.
The limiting determinants are positive by Lemma~\ref{f:variation}, so
their logarithms converge. We may therefore pass to the unperturbed
lists in the normalized difference. The resulting bound is symmetric in $i,j$. If $|x_i|\le|x_j|$,
Proposition~\ref{f:ordering} and symmetry give $a_i\le a_j$.
Rearranging \eqref{f:cofactor} and using these two bounds proves
\eqref{eq:cost-outward-comparison}.
\end{proof}

\subsection{Interval counts and the lower gap bound}\label{app:counts}
To bound the cost at the right endpoint, multiply the contact function by
a Gaussian centered there. Write
\begin{equation}
 F_A(x)=\ee^{-(x-A)^2/2}h_A(x).
\end{equation}
In $h_A=\mathsf P_1v$, changing variables to $A+2y$ and completing the
square gives
\begin{equation}\label{eq:cost-endpoint-gaussian-identity}
 F_A(A+r)=\bigl(\mathsf P_{1/2}[\sqrt2\,\ee^{-(\cdot)^2}
                      v(A+2\,\cdot)]\bigr)(r).
\end{equation}
By \eqref{eq:canonical-log-derivatives}, the preimage is bounded in
modulus by $C(1+y^2)\ee^{-y^2}$, because $A$ lies in the input interval.
Thus $\|F_A\|_{\mathscr H}\le C$ independently of $A$.
The function $F_A$ vanishes at all mass points and has zero derivative
at every interior mass point. Its derivatives at $A$ and $-A$ are
$-s_A$ and $\ee^{-2A^2}s_A$ by evenness of $h_A$. Hence the interpolant
\begin{equation}\label{eq:cost-endpoint-interpolant}
 \gamma_A(x)=\frac{F_A(x)-\ee^{-2A^2}F_A(-x)}
                   {(1-\ee^{-4A^2})h_A'(A)}
\end{equation}
vanishes at all mass points. Its derivative at $-A$ is zero because
the two endpoint contributions cancel, while its derivative at $A$ is
one by the denominator in \eqref{eq:cost-endpoint-interpolant}. Its
derivative also vanishes at every interior mass point. Thus it is an
admissible interpolant for $c_n$. Reflection preserves the norm, so the
triangle inequality bounds its norm by $C/s_A$ for large $A$.
For sufficiently large saturated $A$,
\eqref{eq:productresult} gives $a_ns_A\ge1/2$ and
\eqref{eq:canonical-unit-mass} bounds $a_n$. Therefore
\begin{equation}\label{eq:cost-at-endpoint}
 \sqrt{c_n}\le\|\gamma_A\|_{\mathscr H}\le\frac{C}{s_A}\le C a_n\le C .
\end{equation}
Reflection gives $c_1=c_n$. Applying \eqref{eq:cost-outward-comparison}
with $x_j$ the nearer endpoint yields
\begin{equation}\label{f:cost-depth}
 \log c_i\le\log c_n+C d_i^{2/3}\le C(1+d_i)^{2/3}.
\end{equation}

Fix $d_0\ge0$, put $h=(1+d_0)^{1/3}$, and let $J$ be an interval
of length at most $h$ containing a mass point $x_i$ with $d_i\le d_0$.
Then \eqref{f:cost-depth} gives $\log c_i\le Ch^2$.
For each other mass point in $J$, the argument of the even strip kernel has absolute
value at most $1/2$. Since the kernel is positive and decreasing on
$(0,\infty)$, \eqref{f:stripbound} gives
\begin{equation}\label{eq:cost-short-count}
 N_A(J)-1\le
 \frac{\log c_i+2h^2-2\log h-\frac12\log(2\pi)}
      {4k_{\mathrm{strip}}(1/2)}
 \le Ch^2 .
\end{equation}
The depth restriction is needed only at the selected point $x_i$.
For a general interval $I$, take $d_0=A$ and partition $I$ into
at most $1+|I|/h$ intervals of length at most $h$. Applying
\eqref{eq:cost-short-count} to each part containing a mass point gives
\begin{equation}
 N_A(I)\le C\left(1+\frac{|I|}{h}\right)h^2
         =C(|I|h+h^2).
\end{equation}
With the chosen value of $h$, this proves \eqref{f:intervalcount}.

For $x_i\ge A^{1/3}$ take $d_0=A-x_i$ and $h=(1+d_0)^{1/3}$.
Since $x_i\ge1$, we have $h\le A^{1/3}\le x_i$.
Every gap meeting $J=[x_i-h,x_i]$ in positive length has its right
endpoint in $J$ and has length at most $g_i$ by \eqref{eq:gap-order}.
Indeed $J\subset[0,A]$, and any gap crossing zero is the symmetric
central gap. Summing the lengths of the intersections with $J$ and
using \eqref{eq:cost-short-count} gives
\begin{equation}\label{eq:cost-gap-cover}
 h\le g_i N_A(J)\le Ch^2 g_i .
\end{equation}
Thus $g_i\ge c/h$, as required for the lower bound in \eqref{f:twogaps}.
The upper bound follows from \eqref{eq:depth-gap}.

\section{Proof of Theorem~\ref{f:windows}}\label{app:window-proof}
An upper bound on the gaps gives a lower bound on the interpolation
cost. Conversely, a lower bound on the gaps gives an upper bound on
the cost. We apply these estimates on opposite sides of the reference
mass point and compare the two costs by \eqref{eq:cost-outward-comparison}.

\subsection{One-sided estimates for the interpolation cost}\label{app:inverse}
\begin{lemma}\label{f:inverse}
Let the support $-A=x_1<\cdots<x_n=A$ and the selected mass point $x_i$ vary as $d\to\infty$.
Suppose $q\asymp d^{1/3}$, $q=o(L)$, $L\le d$, and
$[x_i-L,x_i+L]\subset(-A,A)$. Write $N_i^\circ(r)$ for the number of
mass points other than $x_i$ in $[x_i-r,x_i+r]$, and suppose
\begin{equation}\label{eq:cost-local-count-assumption}
 N_i^\circ(r)\le C[1+r(d+r)^{1/3}],\qquad r>0,
\end{equation}
with $C$ independent of $d$. Let $g_{\min}$ and $g_{\max}$ be the least
and greatest lengths of the gaps meeting $[x_i-L,x_i+L]$. A bound on
the greatest length gives
\begin{equation}\label{eq:cost-dense-bound}
 \limsup_{d\to\infty}qg_{\max}\le2\pi
 \quad\Longrightarrow\quad
 \liminf_{d\to\infty}\frac{\log c_i}{q^2}\ge\frac{1}{2} .
\end{equation}
A bound on the least length gives
\begin{equation}\label{eq:cost-separated-bound}
 \liminf_{d\to\infty}qg_{\min}\ge2\pi
 \quad\Longrightarrow\quad
 \limsup_{d\to\infty}\frac{\log c_i}{q^2}\le\frac{1}{2} .
\end{equation}
The limits are uniform whenever the bounds and convergences in their
hypotheses are uniform.
\end{lemma}
\begin{proof}
Gaussian convolution commutes with translations, which preserve the
$L^2$ norm. We may therefore translate $x_i$ to zero and write
$\Delta_j=x_j-x_i$.
For \eqref{eq:cost-dense-bound}, put
\begin{equation}
 H=\max\left\{g_{\max},\frac{2\pi}{q}\right\}.
\end{equation}
Its hypothesis gives $qH\to2\pi$. For every positive integer $m$
with $mH<L$, the $m$th
mass point on either side of $x_i$ is within distance $mH$, because the
intervening gaps have length at most $H$. In \eqref{f:stripbound}
choose $h=q/2$. Monotonicity of $k_{\mathrm{strip}}$ then gives
\begin{align}
 \frac{\log c_i}{q^2}
 &\ge-\frac12+\frac{8}{q^2}\sum_{1\le m<L/H}k_{\mathrm{strip}}(mH/q)+o(1)
       \label{eq:cost-dense-sum}\\
 &\ge-\frac12+\frac{8}{qH}\int_{H/q}^{L/q}k_{\mathrm{strip}}(u)\dd u+o(1).
       \label{eq:cost-dense-integral}
\end{align}
Eq.~\eqref{eq:cost-dense-integral} integrates the decreasing kernel over successive
intervals of length $H/q$, ending the last interval at $L/q$.
Since $H/q\to0$ and $L/q\to\infty$, the integral tends to $\pi/4$ by
\eqref{eq:strip-kernel-mass}. The resulting limit inferior is at least $1/2$.

For the upper bound, first interpolate at the offsets $|\Delta_j|\le L$.
Choose the bandwidth
\begin{equation}
 T=1+\frac{\pi}{g_{\min}}
\end{equation}
and put $\alpha=\pi/(2T)$. The hypothesis of
\eqref{eq:cost-separated-bound} gives
\begin{equation}\label{eq:cost-bandwidth-limit}
 \limsup_{d\to\infty}\frac{2T}{q}\le1.
\end{equation}
Use the kernel
\begin{equation}\label{eq:cost-band-kernel}
 k_T(z)=\frac{\alpha}{2}\int_{-T}^T\cos(\alpha\xi)\ee^{\ii\xi z}\dd\xi .
\end{equation}
The nonnegative weight has integral one. Hence $k_T(0)=1$ and
\begin{equation}
 |k_T(x+\ii y)|\le\ee^{T|y|}.
\end{equation}
Integration on the real axis gives
\begin{equation}
 k_T(x)=\frac{\alpha^2\cos(Tx)}{\alpha^2-x^2},\qquad x\ne\pm\alpha .
\end{equation}
Let $\mathbf K$ be the matrix with entries $k_T(\Delta_j-\Delta_k)$
on the selected offsets. Consecutive offsets are separated by at least
$g_{\min}$. Write
\begin{equation}
 b=\frac{\alpha}{g_{\min}}=\frac{1-T^{-1}}{2}<\frac12.
\end{equation}
The explicit formula for $k_T$ gives
\begin{equation}
 |k_T(x)|\le\frac{b^2}{m^2-b^2},\qquad |x|\ge m g_{\min},\quad m\ge1.
\end{equation}
Consequently every column has off-diagonal sum at most
\begin{equation}
 2\sum_{m=1}^\infty\frac{b^2}{m^2-b^2}
 \le 4b^2\left(2\sum_{m=1}^\infty\frac{1/4}{m^2-1/4}\right)
 =(1-1/T)^2.
\end{equation}
The sum in parentheses telescopes to one. Since the diagonal entries
equal one, the geometric series for $\mathbf K^{-1}$ gives a real solution
of $\mathbf K\mathbf b=\mathbf e_i$, where $\mathbf e_i$ selects the offset
zero. Its coefficients satisfy
\begin{equation}
 \sum_j|b_j|\le\frac{1}{1-(1-1/T)^2}\le T .
\end{equation}
The entire function
\begin{equation}
 \beta(z)=\sum_{|\Delta_j|\le L}b_j k_T(z-\Delta_j)
\end{equation}
therefore equals one at zero, vanishes at the other selected offsets,
and satisfies
\begin{equation}
 |\beta(x+\ii y)|\le T\ee^{T|y|}.
\end{equation}

The remaining offsets can be incorporated at a smaller cost. Define
\begin{equation}
 p_L(z)=\prod_{|\Delta_j|>L}
       \left(1-\frac{z}{\Delta_j}\right)
       \exp\!\left(\frac{z}{\Delta_j}-\frac{z^2}{2\Delta_j^2}\right).
\end{equation}
The sum of the squared reciprocal distances to the remaining offsets satisfies
\begin{align}
 \sigma_L&=\sum_{|\Delta_j|>L}|\Delta_j|^{-2}\\
 &\le 2\int_L^\infty\frac{N_i^\circ(r)}{r^3}\dd r
       \label{eq:cost-tail-layer-integral}\\
 &\le C\left(L^{-2}+\frac{q}{L}+L^{-2/3}\right)=o(1).
       \label{eq:cost-rescaled-tail}
\end{align}
Eq.~\eqref{eq:cost-tail-layer-integral} follows by integrating
$2r^{-3}$ from each offset distance to infinity.
Eq.~\eqref{eq:cost-rescaled-tail} uses
\eqref{eq:cost-local-count-assumption} and $d^{1/3}\asymp q$. The inequality $\log u\le u-1$ at
$u=|1-w|^2$ gives
\begin{equation}
 |(1-w)\ee^{w-w^2/2}|\le\ee^{(\Im w)^2},\qquad w\in\mathbb C .
\end{equation}
Applying this inequality to each factor of $p_L$ yields
\begin{equation}
 |p_L(x+\ii y)|\le\exp(\sigma_L y^2),\qquad x,y\in\R.
\end{equation}

The entire function
\begin{equation}\label{eq:cost-gaussian-interpolant}
 \gamma(z)=z\ee^{-z^2/q}\beta(z)^2p_L(z)^2
\end{equation}
has derivative one at zero and vanishes to order at least two at all
other mass points. To bound its interpolation norm, put
\begin{equation}
 \lambda=1-q^{-1}-2\sigma_L.
\end{equation}
By \eqref{eq:cost-rescaled-tail}, $\lambda\to1$. The preceding bounds give
\begin{equation}
 |\gamma(x+\ii y)|\le T^2(|x|+|y|)
 \exp\!\left(-x^2/q+(1-\lambda)y^2+2T|y|\right).
\end{equation}
Define the heat preimage by averaging in the imaginary direction,
\begin{equation}
 k(x)=\frac{1}{\sqrt\pi}\int_\R\ee^{-y^2}\gamma(x+\ii y)\dd y .
\end{equation}
The integrands at $y$ and $-y$ are conjugates. For $\lambda\ge1/2$, completing the square in the exponent gives
\begin{equation}
 |k(x)|\le C T^2\bigl(|x|+1+T\bigr)\ee^{-x^2/q+T^2/\lambda}.
\end{equation}
In particular $k\in L^2(\R)$. To verify its heat evolution, substitute
the definition of $k$ into $\mathsf P_{1/2}k$. The absolute integrand is
bounded by a constant times a polynomial in $|s|+|y|$ times
\begin{equation}
 \exp\!\left(-s^2-\frac{(x+s)^2}{q}-\lambda y^2+2T|y|\right),
\end{equation}
which is integrable because $\lambda\ge1/2$. Fubini's theorem and polar
coordinates therefore give
\begin{align}
 (\mathsf P_{1/2}k)(x)
 &=\frac{1}{\pi}\int_{\R^2}
 \ee^{-s^2-y^2}\gamma(x+s+\ii y)\dd s\dd y
 \label{eq:cost-inverse-gaussian-integral}\\
 &=\frac{1}{\pi}\int_0^\infty\ee^{-r^2}r
       \int_0^{2\pi}\gamma(x+r\ee^{\ii\theta})\dd\theta\dd r
 \label{eq:cost-inverse-circle-mean}\\
 &=\gamma(x).\label{eq:cost-inverse-heat-identity}
\end{align}
Here \eqref{eq:cost-inverse-circle-mean} is the polar-coordinate
change of variables. The circular mean of the entire function $\gamma$
is $\gamma(x)$, and the radial Gaussian integral equals one half.
This proves \eqref{eq:cost-inverse-heat-identity}.
Since $T=O(q)$, squaring the bound on $k$ and integrating in $x$ gives
\begin{equation}
 \log c_i\le\log\|k\|_2^2\le \frac{2T^2}{\lambda}+O(\log q).
\end{equation}
Dividing by $q^2$ and using $\lambda\to1$ and
\eqref{eq:cost-bandwidth-limit} proves \eqref{eq:cost-separated-bound}.
Applying the argument to any sequence of admissible data proves the
stated uniformity.
\end{proof}

\subsection{Uniformity of gaps and masses}\label{f:window-completion}\label{app:windows}
Write $d=d_i$, $q=q_i$ and $R=R_i$. Eq.~\eqref{f:twogaps} gives
$q\asymp d^{1/3}$. Since $d\le A$, admissibility implies
\begin{align}
 \frac{q}{x_i}&\le\frac{CA^{1/3}}{x_i}\longrightarrow0,\\
 \frac{q}{d}&=O(d^{-2/3})\longrightarrow0.
\end{align}
Since $R=\sqrt{q\min\{x_i,d\}}$, these limits give $q=o(R)$ and
\begin{equation}
 R=o(\min\{x_i,d\}).
\end{equation}
Thus the gaps meeting $[x_i-2R,x_i+2R]$ have depth $d(1+o(1))$ and
left endpoint greater than $2A^{1/3}$ for large $A$, using
\eqref{eq:depth-gap}. Eq.~\eqref{f:twogaps} then gives
\begin{equation}\label{eq:window-frequency-bounds}
 cq\le q_A(x)\le Cq,\qquad |x-x_i|\le2R.
\end{equation}
Let $q_{\max}$ and $q_{\min}$ be the extreme frequencies on
$[x_i-2R/3,x_i+2R/3]$. Choose mass points $x_{j_-},x_{j_+}$ nearest
to $x_i-R,x_i+R$, respectively. Their distances to these targets are
$O(q^{-1})$ by \eqref{eq:window-frequency-bounds}. The windows of
radius $L=R/8$ about these two anchors therefore lie strictly on
opposite sides of the central interval, even after adjoining the
gaps at their ends. By \eqref{eq:gap-order}, the gaps on the inward
window have length at most $2\pi/q_{\max}$ and those on the outward
window have length at least $2\pi/q_{\min}$.
At both anchors \eqref{f:localtail} gives \eqref{eq:cost-local-count-assumption}
with the common comparison depth $d$, since their depths are asymptotic to
$d$. Also both frequencies are comparable to $q$, with $q=o(L)$ and
$L=o(d)$. Applying \eqref{eq:cost-dense-bound} inward and
\eqref{eq:cost-separated-bound} outward therefore gives
\begin{align}
 \frac{q_{\max}^2-q_{\min}^2}{2}
 &\le\log\frac{c_{j_-}}{c_{j_+}}+o(q^2)\label{eq:window-anchor-frequency-difference}\\
 &\le C|x_{j_-}-x_{j_+}|^{2/3}+o(q^2)=o(q^2).
        \label{eq:window-anchor-comparison}
\end{align}
Eq.~\eqref{eq:window-anchor-comparison} uses \eqref{eq:cost-outward-comparison}
and the scale relation
\begin{equation}
 R^{2/3}=o(d^{2/3})=o(q^2).
\end{equation}
Since $q_{\min}\le q\le q_{\max}$,
\begin{equation}\label{eq:cost-frequency-window}
 \sup_{|x-x_i|\le2R/3}\left|\frac{q_A(x)}{q}-1\right|\longrightarrow0 .
\end{equation}
If $|x_j-x_i|\le R/2$, both neighboring gaps are contained in this
larger interval for large $A$, as their lengths are $O(q^{-1})$.
They therefore both have length $(2\pi/q)(1+o(1))$. Moreover,
\eqref{eq:depth-derivatives} with $r=0$ gives $f=1+o(1)$ uniformly
there. Applying the two half-cell bounds~\eqref{eq:half-cell-mass}
to these gaps gives
\begin{equation}
 a_j=\frac{2\pi}{q}(1+o(1)).
\end{equation}
Together with \eqref{eq:cost-frequency-window}, this proves~\eqref{f:windowflat}.
If uniformity failed for a set of centers satisfying the two uniform
admissibility conditions, a sequence of violating centers would
contradict the same argument.

\section{Proof of Lemma~\ref{h:comb}}
\label{app:initial-comb}
Write $T=T_q$ and $\varepsilon=\varepsilon_{\mathrm{s}}$.
We use the comparison time in \eqref{eq:initial-comparison-scale}
with the error bound in \eqref{eq:initial-comparison-smallness}.
Consider a gap $[x_i,x_{i+1}]$ meeting the inner interval
$[x_0-Mq/2,x_0+Mq/2]$. We use the lattice of period $2\pi/q$
with a point at $x_i$. In the coordinate $z=q(x-x_i)$ this lattice
has points $2\pi j$ with rescaled mass $2\pi$ at each point. The
corresponding data of the actual input are
\begin{align}
 z_j&=q(x_{i+j}-x_i),\\
 b_j&=q a_{i+j}.
\end{align} Let $\mathcal I_i$ comprise the indices
for which $x_{i+j}$ lies in $[x_0-Mq,x_0+Mq]$.

For $j\in\mathcal I_i$, sum the gap errors in \eqref{h:source-window}
from $x_i$ to $x_{i+j}$. For the masses, multiply the mass-to-gap
estimate in the same equation by $qg_{i+j}$. These operations give
\begin{align}
 |z_j-2\pi j|&\le C\varepsilon|j|,\\
 |b_j-2\pi|&\le C\varepsilon.
\end{align}
On the chosen gap, $0\le z\le2\pi+C\varepsilon$. For each fixed
$n\ge0$, the Gaussian kernel satisfies
\begin{equation}
 |\phi_T^{(n)}(y)|\le C_n T^{-(n+1)/2}\exp\!\left(-\frac{y^2}{4T}\right).
\end{equation}
Any point between $z_j$ and $2\pi j$ is at distance at least
$c|j|-C$ from this range of $z$. Estimating first the weight error
and then the position error by the mean value theorem gives
\begin{align}
 &\left|\sum_{j\in\mathcal I_i}
   \bigl[b_j\phi_T^{(m+1)}(z-z_j)
         -2\pi\phi_T^{(m+1)}(z-2\pi j)\bigr]\right|
 \nonumber\\
 &\qquad\le C_m\varepsilon\sum_{j\in\mathbb Z}
 \left(T^{-(m+2)/2}+|j|T^{-(m+3)/2}\right)\ee^{-cj^2/T}
 \le C_m\varepsilon,\qquad 0\le m\le4 .
 \label{eq:comb-local-error}
\end{align}
The last bound uses $T\ge1$ and the Gaussian sums $O(\sqrt T)$ and
$O(T)$ for weights $1$ and $|j|$, respectively.

The omitted mass points are at physical distance at least $cMq$
from the selected gap. The omitted lattice points obey the same
bound. Indeed, every gap meeting the outer interval has length $O(q^{-1})$
by \eqref{eq:depth-gap}, so at least $cMq^2$ gaps intervene before
either boundary. Both measures have bounded mass on unit intervals
by \eqref{eq:canonical-unit-mass} for $\mu$ and by periodicity for
the lattice of mass $2\pi/q$ per point. Summing the physical Gaussian
derivative bound over the successive unit intervals beyond $D=cMq$
therefore bounds either omitted sum, in the $z$ coordinate, by
\begin{equation}
 C_m q^{-(m+1)}\tau^{-(m+2)/2}
       \sum_{k\ge0}\ee^{-(D+k)^2/(4\tau)}
 \le C_m q\exp\!\left(-\frac{cM^2q^4}{T}\right)=o(\ee^{-T/2}).
\end{equation}
Here $\tau=T/q^2\le1$ and $D\ge1$, so the sum of the Gaussian tails
is bounded by a constant times its first term. Furthermore,
$M\to\infty$ and $T\le\sqrt{\log q}$ imply
\begin{equation}
 \log q+\frac{T}{2}-\frac{cM^2q^4}{T}\longrightarrow-\infty.
\end{equation}
This proves the stated error relative to $\ee^{-T/2}$.

Gaussian scaling expresses $q^{-(m+1)}\partial_x^mu(\tau,x)$ as
the full sum with weights $b_j$. By \eqref{eq:comb-local-error}
and \eqref{eq:initial-comparison-smallness}, replacing it by the lattice
sum has error $o(\ee^{-T/2})$. The Fourier transform of the Gaussian gives the coefficient
$\ee^{-Tk^2/2}$ at each integer $k$ for the periodized kernel.
Its Gaussian decay permits termwise differentiation, giving
\begin{equation}
 2\pi\sum_{j\in\mathbb Z}\phi_T^{(m+1)}(z-2\pi j)
 =-2\ee^{-T/2}\sin\!\left(z+\frac{m\pi}{2}\right)+O_m(\ee^{-2T}).
\end{equation}
Here $k=\pm1$ gives the sine term, and summing the modes $|k|\ge2$
gives the uniform remainder for $T\ge1$.
Finally \eqref{eq:source-phase-affine} and \eqref{h:source-window} give
\begin{equation}
 |\vartheta_A(x)-2\pi i-z|
 =|q_i-q|\,|x-x_i|\le C\varepsilon .
\end{equation}
Replacing $z$ by $\vartheta_A(x)$ in the leading sine thus proves
\eqref{eq:first-harmonic}. The bounds are uniform over the selected
gaps and over uniformly admissible reference families.

\section{Proof of Theorem~\ref{h:shape}}\label{app:shape-proof}
The roots of the heat field stay in their assigned half-cells, but
two roots in adjacent cells could approach their common boundary.
The proof must exclude this possibility while the amplitude of the
field is decaying. We use the Gaussian heat estimates below and the
ordering of lobe areas in \eqref{f:nesting} to control the maximum on
each lobe. After factoring out a block of real zeros, those maxima
bound the force in the root equation. The inward motion then fixes the
limiting spacing. The same factorization determines the sine and its
spatial derivatives on the closed lobe.

\subsection{Heat attenuation and exterior root estimates}
\label{app:heat-attenuation}

We need matching attenuation bounds before the root spacing is known.
The lower bound follows from the semigroup identity and convexity of
the logarithm of the squared $L^2$ norm. The upper bound uses one prescribed zero in each source
half-cell to recover the exponent $\frac{q^2}{2}$ without assuming
separation of the zeros.

\begin{lemma}\label{h:heat-bounds}
For every $a\ge0$ and nonzero locally absolutely continuous function
$U_0$ with $U_0,U_0'\in L^2(\R)$, Gaussian heat evolution satisfies
the lower bound
\begin{equation}\label{h:heat-lower}
 \|\mathsf P_a U_0\|_2^2\ge\|U_0\|_2^2
       \exp\{-\frac{a\|U_0'\|_2^2}{\|U_0\|_2^2}\}.
\end{equation}

For a pointwise upper bound, let $U_0\in L^2(\mathbb R)$, take
$0<t=t(q)\le2$, and put $U_t=\mathsf P_tU_0$.
Suppose an interval $[x_*-Mq,x_*+Mq]$ is partitioned into
consecutive half-cells of lengths $h_j$ satisfying
\begin{equation}
 |\frac{qh_j}{\pi}-1|\le C\varepsilon_{\mathrm{s}},
\end{equation}
where $\varepsilon_{\mathrm{s}}\to0$ and $M\to\infty$ along the
source-window sequence. Assume that $U_t$ has distinct prescribed
real zeros, one assigned to each half-cell. At terminal time a shared
boundary zero may be assigned only once.
Set $S=tq^2$. If $S\to\infty$, then uniformly for
$|x-x_*|\le Mq/2$,
\begin{equation}\label{h:heat-upper}
 |U_t(x)|\le Ct^{-1/4}\|U_0\|_2\exp\{-S/2+o(S)\}.
\end{equation}
\end{lemma}
\begin{proof}
Put $e(t)=\|\mathsf P_tU_0\|_2^2$. Self-adjointness and the semigroup
identity, followed by the integral Cauchy--Schwarz inequality, give
\begin{equation}\label{eq:heat-norm-midpoint}
 e\!\left(\frac{s+t}{2}\right)
 =\langle\mathsf P_sU_0,\mathsf P_tU_0\rangle_{L^2}
 \le\sqrt{e(s)e(t)},\qquad s,t\ge0.
\end{equation}
Strong continuity on $L^2$ makes $e$ continuous, with $e(0)>0$.
If $e(t)=0$ at a positive time, \eqref{eq:heat-norm-midpoint} would give
$e(t/2^k)=0$ for every positive integer $k$, contradicting continuity
at zero. Therefore $\log e$ is continuous and midpoint convex,
and hence convex.

For positive time, Gaussian smoothing and integration by parts in the
heat equation give
\begin{equation}
 e'(t)=-\|\mathsf P_tU_0'\|_2^2.
\end{equation}
Integrating from a positive time to $t$ and then letting the lower
endpoint decrease to zero yields
\begin{equation}
 e(t)-e(0)=-\int_0^t\|\mathsf P_sU_0'\|_2^2\dd s.
\end{equation}
The passage to zero follows from $L^2$ contraction and strong continuity.
Since $U_0'\in L^2$, the same continuity gives
$e'_+(0)=-\|U_0'\|_2^2$. The supporting-line inequality for $\log e$ now gives
\begin{equation}
 \log\frac{e(a)}{e(0)}
 \ge-\frac{a\|U_0'\|_2^2}{\|U_0\|_2^2},
\end{equation}
which proves \eqref{h:heat-lower}.

For the upper estimate, put $h=tq$ and form $p_h$ in
\eqref{eq:strip-zero-product} from the prescribed zeros, each with
multiplicity one. Bound the cell lengths by
\begin{equation}
 H=(1+C\varepsilon_{\mathrm s})\frac\pi q
\end{equation}
and choose the number of cells
\begin{equation}
 N_0=\left\lfloor\frac{Mq}{4H}\right\rfloor.
\end{equation}
For $|x-x_*|\le Mq/2$, the $k$th full cell on either side of $x$
contains a distinct prescribed zero at distance at most $(k+1)H$,
for $1\le k\le N_0$.

The function $k_{\mathrm{strip}}$ is nonnegative and decreasing on
$(0,\infty)$. Every unselected factor of $p_h$ has modulus at most one
on the real axis. Thus the ordered zeros and an integral comparison give
\begin{align}
 -\log|p_h(x)|
 &\ge2\sum_{k=1}^{N_0}
       k_{\mathrm{strip}}\!\left(\frac{(k+1)H}{2h}\right)\\
 &\ge\frac{4h}{H}
       \int_{H/h}^{(N_0+2)H/(2h)}k_{\mathrm{strip}}(s)\dd s .
\end{align}
The lower endpoint tends to zero because $H/h=O(S^{-1})$.
The upper endpoint tends to infinity because $M\to\infty$ and $t\le2$.
By evenness and \eqref{eq:strip-kernel-mass}, the integral tends to $\pi/4$.
Consequently,
\begin{equation}\label{eq:strip-zero-log-product}
 \log|p_h(x)|\le-\frac{\pi h}{H}+o(h/H)=-S+o(S).
\end{equation}
The Gaussian factor in \eqref{eq:strip-heat-majorant} has exponent
$h^2/(2t)=S/2$. Combining these bounds proves \eqref{h:heat-upper}.
\end{proof}

The root equation also contains contributions from roots outside the
local factor block. We bound these contributions by counting source
cells, so no lower bound on neighboring root separation is needed.
For $0<t\le2$, using either one-sided trace at the join, let
$\mathcal R_t$ be the
multiset of all real zeros of $u(t,\cdot)$, including exceptional
central zeros and repeating each zero according to its multiplicity.
Each source gap contains at most two ordinary roots, and their
positions remain in its closure. The remaining multiplicities total at
most three. Counting the full gaps in an interval $I$ and its two
boundary gaps therefore gives
\begin{equation}\label{eq:root-source-count}
 \mathcal Z_I(u(t,\cdot))\le2N_A(I)+C.
\end{equation}
Here $\mathcal Z_I$ counts real zeros in $I$ with multiplicity.
For $x_*\in[2A^{1/3},A]$ with $1+d(x_*)\asymp q^3$, apply
\eqref{f:localtail} to intervals centered at $x_*$. Integrating the
count in \eqref{eq:root-source-count}, as in
\eqref{eq:cost-tail-layer-integral}, gives
\begin{equation}\label{h:root-tail}
 \sum_{\substack{r\in\mathcal R_t\\|r-x_*|>8q}}|r-x_*|^{-2}
 \le C\int_{8q}^\infty\frac{1+s(q+s^{1/3})}{s^3}\dd s\le C.
\end{equation}
The integral is bounded independently of $q\ge1$, by integrating its
three terms separately. The estimate is uniform in both heat stages.

\subsection{The quotient after removal of the real zeros}
\label{app:affinity}
\label{app:zero-removal}

At each time, let
\begin{equation}\label{eq:real-zero-polynomial}
 p_u(t,x)=\prod_{r\in\mathcal R_t}(x-r)
\end{equation}
contain all real zeros, repeated according to multiplicity. We need a
complex modulus bound for the quotient by this polynomial. The bound
will control both the real curvature and the complex limit after the
exterior factors are restored.

\begin{lemma}\label{h:zero-removal}
At a saturated amplitude, let $G$ be the quotient of the stage derivative
by its real-zero polynomial, and let $t>0$ denote the elapsed time in
that stage. Then
\begin{equation}\label{eq:whole-quotient-vertical}
 |G(x+\ii y)|\le |G(x)|\ee^{y^2/(2t)}(1+y^2/x^2),\qquad x>0,\ y\in\R.
\end{equation}
All quotients take their removable values at the zeros.
\end{lemma}
\begin{proof}
Let $s>0$ and let $U$ be a nonzero odd function with finitely many
sign changes such that $\ee^{-z^2/(2s)}U(z)$ has Gaussian decay.
Completing the Gaussian square expresses the evolved field as
\begin{equation}
 (\mathsf P_sU)(x)=(2\pi s)^{-1/2}\ee^{-x^2/(2s)}F(x/s),
\end{equation}
where the transform is
\begin{equation}
 F(b)=\int_\R\ee^{bz-z^2/(2s)}U(z)\dd z.
\end{equation}
Let $m$ be the number of real zeros of $F$, counted with multiplicity, and
let $p_F$ be their monic polynomial. Divide by its factors successively
using \eqref{eq:laplace-root-division}. After choosing the overall sign, the
result is a Laplace transform with a density $\sigma$ of Gaussian decay,
\begin{equation}
 L(b)=\pm F(b)/p_F(b)=\int_\R\ee^{bz}\sigma(z)\dd z>0,\qquad b\in\R.
\end{equation}
Each division removes at least one sign change, so
\begin{equation}
 \mathcal V(\sigma)\le\mathcal V(U)-m.
\end{equation}
Assume for now that $\mathcal V(U)-m\le2$, as will be verified for both
stages below. The oddness of $F$ makes
$p_F$ odd and $L$ even. Fourier uniqueness on the imaginary axis then
makes $\sigma$ even. Thus $\sigma$ has at most two sign changes.
If $\sigma$ changes sign, it must be nonpositive centrally and
nonnegative outside. Indeed, the opposite order would confine its
positive part to some $[-R,R]$ and leave a negative interval farther
to the right. For suitable $c,\delta>0$, this would give
\begin{equation}
 L(b)\le C\ee^{bR}-c\ee^{b(R+\delta)}<0
\end{equation}
for all sufficiently large $b$, contrary to $L(b)>0$.
Consequently the tail integral satisfies
\begin{equation}\label{eq:zero-removal-positive-tail}
 J(z):=\int_z^\infty\sigma(y)\dd y\ge0,\qquad z\ge0.
\end{equation}
For $\sigma\ge0$ this is immediate. Otherwise $J(0)=L(0)/2>0$,
$J$ increases up to the sign change, and thereafter it is the integral
of a nonnegative function. For $w=b+\ii c$ with $b>0$, integration
by parts gives
\begin{equation}\label{eq:zero-removal-positive-representation}
 L(w)=L(0)+2w\int_0^\infty J(y)\sinh(wy)\dd y.
\end{equation}
The boundary term at zero is $2J(0)=L(0)$, and Gaussian decay removes
the boundary term at infinity. Since $|\cosh(wz)|\le\cosh(bz)$,
\begin{equation}
 |\sinh(wy)|
 =\left|w\int_0^y\cosh(wz)\dd z\right|
 \le\frac{|w|}{b}\sinh(by),\qquad y\ge0.
\end{equation}
Using this inequality and $J\ge0$ in
\eqref{eq:zero-removal-positive-representation} gives
\begin{align}
 |L(w)|&\le L(0)+\frac{|w|^2}{b^2}\bigl(L(b)-L(0)\bigr)
 \label{eq:zero-removal-transform-bound}\\
       &\le\left(1+\frac{c^2}{b^2}\right)L(b).
\end{align}

For the second stage take $U=v'$, whose polynomial growth follows
from \eqref{eq:canonical-log-derivatives}. Its $2n(A)-1$ sign changes are those
of the saturated first trace, since $v'=u(1-,\cdot)/f$ and $f>0$.
The ordinary roots and the central root give at least $2n(A)-3$ zeros,
which verifies the required condition on $m$. Since the zeros of $F(x/s)$
are the zeros of the field,
$G(x)$ is a constant times $\ee^{-x^2/(2s)}L(x/s)$. The bounds on
$L$ now give \eqref{eq:whole-quotient-vertical} with $s=t$.
For a first-stage time $t$, restart at $0<t_0<t$. Saturation at time one
and \eqref{eq:gaussian-variation-bound}, together with the upper bound
in Proposition~\ref{f:contacts}, force both $u(t_0,\cdot)$ and
$u(t,\cdot)$ to have $2n(A)-1$ sign changes and simple zeros. The same
bound applies with $s=t-t_0$. Letting $t_0\downarrow0$ gives the stated
first-stage estimate, since $G$ is independent of the restart.

\end{proof}

\subsection{A symmetric block of real zeros}\label{app:affine-background}
Fix one heat stage and measure time from its start $t_b$. Number the
reference half-cell by zero, write $h=\pi/q$, and let $\bar r_i$
denote the center of its $i$th half-cell. On a symmetric block of
consecutive cells the ordinary roots $r_i(t)$ remain in their
respective cells. Write
\begin{equation}\label{h:factorization}
 u(t_b+t,x)=\pm\exp B(t,x)\prod_{j=-N}^N(x-r_j(t)).
\end{equation}
Here $B$ is the logarithm of the absolute value of the quotient,
defined on the interior of the block by removal at the simple roots.
Eq.~\eqref{eq:root-velocity} now gives
\begin{equation}\label{h:root-equation}
 r_i'(t)=-B_x(t,r_i(t))-\sum_{\substack{|j|\le N\\j\ne i}}
                         \frac{1}{r_i(t)-r_j(t)} .
\end{equation}
The symmetry of the index set permits a direct estimate of $B_x$
from the maxima of $|u|$ in the intervening lobes.

\begin{lemma}\label{h:affinity}
Fix a time and suppress its argument. Let $m,N$ be positive integers
with $10m\le N$ and suppose the half-cell lengths in the factor block satisfy
\begin{equation}
 \left|\frac{h_j}{h}-1\right|\le\varepsilon\le\frac18 .
\end{equation}
For some $K\ge0$, assume $B_{xx}\ge-K$ on $|x-\bar r_0|\le5mh$.
For $|i|\le4m$, choose a point
$z_i^{\star}\in(r_i,r_{i+1})$ where $|u|$ attains its maximum on this lobe.
Suppose $E\ge0$ satisfies
\begin{equation}\label{eq:lobe-maximum-oscillation}
 \operatorname{osc}_{|i|\le4m}\log|u(z_i^{\star})|\le E.
\end{equation}
For $m$ sufficiently large, one has
\begin{equation}\label{h:affinity-bound}
 h\sup_{|x-\bar r_0|\le mh}|B_x(x)|
 \le C\left\{\frac{1+E+\log(2N)+\varepsilon N}{m}
                    +\frac{m}{N}+Kh^2m\right\}.
\end{equation}
\end{lemma}
\begin{proof}
Let $z_-=z_{-2m}^{\star}$ and $z_+=z_{2m}^{\star}$.
In the half-cell indexed by $-3m$, choose $y_-$ from the quarter and
three-quarter points, taking the point farther from the root in that
cell. Define $y_+$ in the same way in the half-cell indexed by $3m$.
Each selected point is at distance at least one-quarter of its cell
length from the root in that cell and from either cell boundary.
Since every other root lies in a different cell, this gives
\begin{equation}\label{eq:affinity-sample-distance}
 |y_\pm-r_j|\ge\frac{7h}{32},\qquad |j|\le N.
\end{equation}
Each $y_\pm$ belongs to a lobe with index $\pm3m$ or $\pm3m-1$.
Thus all the lobes used here are included in
\eqref{eq:lobe-maximum-oscillation}.

Write the polynomial factor in \eqref{h:factorization} as
\begin{equation}
 P(x)=\prod_{j=-N}^N(x-r_j).
\end{equation}
We estimate this product from above at $z_\pm$ and from below at $y_\pm$.
For $x=z_\pm$ use $i=\pm2m$, and for $x=y_\pm$ use $i=\pm3m$.
Trapping gives, when $k=|i-j|\ge4$,
\begin{equation}\label{eq:affinity-distant-factors}
 (1-\varepsilon)(1-2k^{-1})
 \le\frac{|x-r_j|}{hk}
 \le(1+\varepsilon)(1+2k^{-1}).
\end{equation}
The logarithm of the middle quantity has modulus at most
$C(\varepsilon+k^{-1})$. For $k\le3$, the scaled distances at $z_\pm$
are bounded above by an absolute constant. At $y_\pm$ they also have
an absolute positive lower bound by \eqref{eq:affinity-sample-distance}.
Summing the logarithms in \eqref{eq:affinity-distant-factors} gives the
factorial term $\log\{(N+i)!(N-i)!\}$, with an error bounded by
$C(1+\varepsilon N+\log(2N))$ in the required direction.
For $k=|i|\le4m$, its difference from $2\log(N!)$ is
\begin{equation}
 \sum_{\ell=1}^{k}
 \log\left(1+\frac{2\ell-1}{N-\ell+1}\right)
 \le\frac{Ck^2}{N}.
\end{equation}
Define
\begin{align}
 \gamma&=(2N+1)\log h+2\log(N!),\\
 \delta&=C\left(1+\varepsilon N+\log(2N)+\frac{m^2}{N}\right),
\end{align}
where $C$ is an absolute constant large enough for the preceding bounds.
They imply
\begin{align}
 \log|P(z_\pm)|&\le\gamma+\delta,\label{eq:affinity-product-upper}\\
 \log|P(y_\pm)|&\ge\gamma-\delta.\label{eq:affinity-product-lower}
\end{align}
The value $|u(y_\pm)|$ is at most the maximum on its lobe, whereas
$|u(z_\pm)|$ equals the maximum on the selected lobe.
Hence \eqref{eq:lobe-maximum-oscillation} and
Eqs.~\eqref{eq:affinity-product-upper}--\eqref{eq:affinity-product-lower}
give
\begin{equation}\label{eq:affinity-secant-values}
 B(y_\pm)-B(z_\pm)\le E+2\delta.
\end{equation}

For sufficiently large $m$, trapping and the half-cell length bounds
place $[y_-,z_-]$ to the left of $|x-\bar r_0|\le mh$ and
$[z_+,y_+]$ to its right. Both intervals have length at least $cmh$
and lie within $|x-\bar r_0|\le5mh$.
The function $B(x)+K(x-\bar r_0)^2/2$ is convex there. Its secant
bounds, together with \eqref{eq:affinity-secant-values}, yield
\begin{align}
 B_x(x)&\ge-\frac{C(E+\delta)}{mh}-CKmh,\\
 B_x(x)&\le \frac{C(E+\delta)}{mh}+CKmh,
\end{align}
uniformly for $|x-\bar r_0|\le mh$. Multiplying by $h$ and substituting
the value of $\delta$ proves \eqref{h:affinity-bound}.
\end{proof}

\subsection{Rigidity of the trapped roots}\label{app:root-grid}
For an elapsed terminal time $a$ with $a/h^2\to\infty$, the nearly
constant cell widths and the small derivative of $B$ determine the
spacing of the roots at $a$. Their confinement over the preceding
time interval and their inward velocities are both used in this step.

\begin{proposition}\label{h:root-grid}
Consider a sequence of symmetric blocks as in \eqref{h:factorization}
whose roots satisfy \eqref{h:root-equation}. Suppose $h\to0$ and
$N\to\infty$, with the cell lengths satisfying
\begin{equation}
 \sup_{|i|\le N}\left|\frac{h_i}{h}-1\right|\longrightarrow0.
\end{equation}
The simple ordered roots remain in
their cells for $a/2\le t\le a$, and their velocities are nonpositive,
including the one-sided velocities at $a$. Assume $a/h^2\to\infty$
and, for every fixed positive integer $J$,
\begin{equation}\label{eq:rigidity-force-assumption}
 \sup_{\substack{a/2\le t\le a\\ |i|\le J}}
       h|B_x(t,r_i(t))|\longrightarrow0.
\end{equation}
Then for each fixed $i$,
\begin{align}
 \frac{r_{i+1}(a)-r_i(a)}{h}&\longrightarrow1,\label{eq:rigidity-spacing}\\
 hr_i'(a)&\longrightarrow0.\label{eq:rigidity-speed}
\end{align}
\end{proposition}

\begin{proof}
Let $\mathcal I=\{-N,\ldots,N\}$. The reciprocal sum at the fixed
cell centers is
\begin{equation}
 \bar f_i=\sum_{\substack{j\in\mathcal I\\j\ne i}}
             \frac{1}{\bar r_i-\bar r_j}.
\end{equation}
The constant $c_h=-h\bar f_0$ is independent of time. To estimate it
using confinement, measure space in units of $h$ about $\bar r_0$.
The root and its cell center then have coordinates
\begin{align}
 z_i&=\frac{r_i-\bar r_0}{h},\\
 \bar z_i&=\frac{\bar r_i-\bar r_0}{h},
\end{align}
respectively.
The displacement from the center of the cell is
\begin{equation}
 \zeta_i=z_i-\bar z_i,\qquad |\zeta_i|\le \frac{h_i}{2h}\le1
\end{equation}
for all sufficiently small $h$. In the following sums the indices
range over $\mathcal I$, and a dot denotes differentiation in the
scaled time $\sigma=t/h^2$.
Subtracting reciprocal fractions in \eqref{h:root-equation} gives
\begin{align}
\dot \zeta_i&=c_h-\sum_{j\ne i}a_{ij}(\zeta_j-\zeta_i)+e_i.\label{eq:microscopic-offset}\\
\intertext{For distinct indices $i,j\in \mathcal I$, the scalar interaction coefficients are}
a_{ij}&=\frac{1}{(\bar z_i-\bar z_j)(z_i-z_j)}>0.\label{eq:microscopic-coefficients}\\
\intertext{The error term is}
e_i&=-hB_x(t,r_i(t))+h(\bar f_0-\bar f_i).\label{eq:microscopic-force-error}
\end{align}
Eq.~\eqref{eq:microscopic-coefficients} gives $a_{ij}=a_{ji}$.
We next check that $e_i\to0$ uniformly in time on every fixed index block.
The first term of \eqref{eq:microscopic-force-error} tends to zero by \eqref{eq:rigidity-force-assumption}.
For $\bar f_0-\bar f_i$, restrict first to a symmetric radius-$R$ block,
on which the rescaled uniform-grid difference is a difference of
harmonic sums of orders $R-i$ and $R+i$, hence $O_i(R^{-1})$.
The complementary difference of reciprocal fractions also has
rescaled tail $O_i(R^{-1})$. Taking the sequence limit and then
$R\to\infty$ proves the assertion.

We use a cutoff evaluated at the root positions to control both
the common drift and the terminal differences between displacements.
Fix an integer $K\ge2$ and define
\begin{equation}
 \chi_i=\left(1-\frac{\log_2(1+|z_i-z_0|)}{K}\right)_+.
\end{equation}
Trapping gives the separation of cell centers
\begin{equation}
 |\bar z_i-\bar z_j|\ge\frac{|i-j|}{2}.
\end{equation}
Together with $|\zeta_i|\le1$, this implies $\chi_i=0$ for $|i|>J$,
where $J=2^{K+2}$.
We first establish the estimate
\begin{equation}\label{eq:logarithmic-cutoff-energy}
 \frac12\sum_{i\ne j}a_{ij}(\chi_i-\chi_j)^2\le\frac{C}{K},
\end{equation}
uniformly for $a/2\le t\le a$.

Orient each pair so that
\begin{equation}
 p:=1+|z_i-z_0|\le1+|z_j-z_0|,
\end{equation}
and write $k=|i-j|$. The cutoff is zero at both points when $p\ge2^K$.
Otherwise its
difference on this pair satisfies
\begin{equation}
 |\chi_i-\chi_j|\le\frac{1}{K\log2}\log\!\left(1+\frac{|z_j-z_i|}{p}\right).
\end{equation}
For $k=1$ use $\log(1+s)\le s$ in \eqref{eq:microscopic-coefficients}.
The resulting contribution to \eqref{eq:logarithmic-cutoff-energy}
is at most $C/(K^2p^2)$, since trapping bounds the root distance above
and the center distance below. For $k\ge2$, both
distances are comparable to $k$ because the $k-1$ intervening cells
are contained between the two roots. Thus the
sum over $j$ for this $i$ is bounded by
\begin{equation}
 \frac{C}{K^2}\left\{p^{-2}+\sum_{k\ge2}\frac{\log^2(1+Ck/p)}{k^2}\right\}
 \le\frac{C}{K^2p}.
\end{equation}
The sum is bounded by the integral on $(0,\infty)$ since
$s\mapsto\log(1+Cs)/s$ is decreasing and square integrable. Finally,
$p\asymp1+|i|$ by trapping, so the sum of $p^{-1}$ over $p<2^K$ is
$O(K)$. Summing over $i$ proves \eqref{eq:logarithmic-cutoff-energy}.

For $\lambda\in\{-1,1\}$, set $\omega_i=2+\lambda\zeta_i$.
Then $1\le\omega_i\le3$.
Multiply \eqref{eq:microscopic-offset} by
$\lambda\chi_i^2\omega_i$ and sum over $i$.
Pairing the terms indexed by $(i,j)$ and $(j,i)$ gives
\begin{equation}\label{eq:weighted-offset-identity}
 \begin{aligned}
 \frac12\sum_{i\ne j}a_{ij}(\chi_i\omega_i-\chi_j\omega_j)^2
 &=\lambda\sum_i\chi_i^2\omega_i(\dot\zeta_i-c_h-e_i)\\
 &\quad+\frac12\sum_{i\ne j}a_{ij}\omega_i\omega_j(\chi_i-\chi_j)^2.
 \end{aligned}
\end{equation}
The last sum is at most $C/K$ by
\eqref{eq:logarithmic-cutoff-energy}. Write
\begin{equation}
 \varepsilon_h(K)=
 \sup_{\substack{|i|\le J\\a/2\le t\le a}}|e_i(t)|.
\end{equation}
For each fixed $K$, \eqref{eq:microscopic-force-error} implies
$\varepsilon_h(K)\to0$.

Choose $\lambda$ so that $\lambda c_h=|c_h|$.
The left side of \eqref{eq:weighted-offset-identity} is nonnegative,
and the sum of the weights satisfies
\begin{equation}
 \sum_i\chi_i^2\omega_i\ge\omega_0\ge1.
\end{equation}
Dividing by this sum gives
\begin{equation}\label{eq:common-drift-bound}
 |c_h|\le\varepsilon_h(K)
        +3\sum_{|i|\le J}|\dot\zeta_i|+\frac{C}{K}.
\end{equation}
Each displacement is nonincreasing and belongs to $[-1,1]$.
Its total variation is therefore at most two.
Averaging \eqref{eq:common-drift-bound} over the scaled time interval,
whose length is $a/(2h^2)$, yields
\begin{equation}\label{eq:common-drift-average}
 |c_h|\le\varepsilon_h(K)+\frac{12(2J+1)h^2}{a}+\frac{C}{K}.
\end{equation}
For fixed $K$, the first two terms tend to zero.
Taking this limit and then letting $K\to\infty$ proves $c_h\to0$.
The cutoff has not been differentiated in time. Only the fixed
finite sum in \eqref{eq:common-drift-bound} is averaged.

We now apply \eqref{eq:weighted-offset-identity} at $t=a$
with $\lambda=1$. Since $\dot\zeta_i\le0$, it gives
\begin{equation}\label{eq:weighted-offset-energy}
 \frac12\sum_{i\ne j}a_{ij}(\chi_i\omega_i-\chi_j\omega_j)^2
 \le C2^K\bigl(|c_h|+\varepsilon_h(K)\bigr)+\frac{C}{K}.
\end{equation}
Trapping and the asymptotic cell lengths give $a_{01}\ge c>0$
and $|z_1-z_0|\le3$ for sufficiently small $h$.
Thus $\chi_0=1$ and $1-\chi_1\le2/K$.
Retaining the pair $(0,1)$ in \eqref{eq:weighted-offset-energy},
and then taking the limit with $K$ fixed, gives
\begin{equation}
 \limsup_{h\to0}|\zeta_1(a)-\zeta_0(a)|\le CK^{-1/2}.
\end{equation}
Letting $K\to\infty$ gives $\zeta_1(a)-\zeta_0(a)\to0$.
Since $\bar z_1-\bar z_0\to1$, this proves
\eqref{eq:rigidity-spacing} for the pair $(0,1)$.
Centering the same cutoff at any fixed index proves the conclusion
for every fixed neighboring pair.

It remains to obtain the root speed. In
\eqref{eq:microscopic-offset}, each fixed finite part of the interaction
sum tends to zero by the spacing conclusion just proved.
For $|i-j|>R\ge2$, the intervening cells give
\begin{equation}
 a_{ij}\le C|i-j|^{-2}.
\end{equation}
Since the displacements are bounded by one, the remaining sum is
$O(R^{-1})$.
Since $c_h\to0$ and $e_i(a)\to0$, taking the limit first in $h$
and then in $R$ proves \eqref{eq:rigidity-speed}.
\end{proof}

\subsection{Completion of the proof of Theorem~\ref{h:shape}}
\label{app:propagation}
We prove the same assertion for either heat stage. Write $b=\tau$ or
$b=1$, put $U=u(b+,\cdot)$, and use elapsed time $t$, so that the
field is $\mathsf P_tU$ until the end of the stage. Write $r_j(t)$
for its continued roots and $s_j^u(t)$ for their absolute slopes.
At $t=0$, interpolate consecutive multiples of $\pi$ linearly between
the roots to obtain $\vartheta_0$, with the sign of $\sin\vartheta_0$
chosen to agree with $U$. Define $a_0>0$ by linearly interpolating its
logarithm between the values
\begin{equation}
 \log a_0(r_j(0))=\log\!\left(\frac{s_j^u(0)}q\right).
\end{equation}

We first assume that on every fixed slow window the initial field
satisfies, uniformly for $0\le m\le4$,
\begin{align}
 |\vartheta_0'-q|+|(\log a_0)'|&=o(q),
            \label{h:restart-data}\\
 q^{-m}U^{(m)}(x)&=a_0(x)
 \left\{\sin\!\left(\vartheta_0(x)+\frac{m\pi}{2}\right)+o(1)\right\},
            \label{eq:restart-wave-data}
\end{align}
where the first estimate holds almost everywhere. We also use
$a_0\ge\ee^{-Cq^2}$ on these windows. We verify these conditions
below, first at $\tau$ and then at $1+$. The global bound, for a fixed
integer $p$ and any center $z$ in the window, is
\begin{equation}\label{eq:restart-polynomial-envelope}
 \sum_{m=0}^4|U^{(m)}(x)|
 \le Cq^p(1+|x-z|)^p .
\end{equation}
For $b=\tau$ this follows by summing Gaussian derivatives over unit
intervals using $\tau\ge q^{-2}$ and \eqref{eq:canonical-unit-mass}.
For $b=1$, use \eqref{eq:canonical-log-derivatives} and the inequality
\begin{equation}
 \dist(x,[-A,A])\le|x-z|,
\end{equation}
which holds because the center $z$ belongs to $[-A,A]$.
The same bound holds for $\mathsf P_t U$ when $t\le1$.

Choose $R_q\to\infty$ sufficiently slowly that on the window
\begin{equation}
 W=[x_0-R_q q,x_0+R_q q]
\end{equation}
the relative errors in
Eqs.~\eqref{h:restart-data} and~\eqref{eq:restart-wave-data},
and the relative half-cell length error in \eqref{h:source-window}
are bounded
by one number $\varepsilon=\varepsilon_q\to0$. Such a choice follows
by diagonal selection over fixed radii. We may require $R_q\le M/16$.
The lower bound on $a_0$ is required with one fixed $C$ on $W$.

We consider any sequence of terminal elapsed times $a$ within the
stage and write $S=aq^2$. On passing to a subsequence, $S$ either
stays bounded or tends to infinity. In the bounded case, let
$0\le t\le a$ and put $s=tq^2$. At an inner point $x$, substitute
\eqref{eq:restart-wave-data} into $\mathsf P_tU^{(m)}(x)$ with
$y=x+z/q$. For $y\in W$, Eq.~\eqref{h:restart-data} bounds the changes in phase
and logarithmic amplitude by
\begin{align}
 |\vartheta_0(y)-\vartheta_0(x)-z|&\le\varepsilon|z|,\\
 \left|\log\frac{a_0(y)}{a_0(x)}\right|&\le\varepsilon|z|.
\end{align}
The Gaussian measures with variance $s\le S$ have uniformly bounded
exponential moments.
Outside $W$, \eqref{eq:restart-polynomial-envelope} and the lower
bound $a_0(x)\ge\ee^{-Cq^2}$ bound the relative tail by
\begin{equation}
 Cq^{C}\exp\!\left(Cq^2-\frac{cR_q^2q^4}{1+S}\right).
\end{equation}
The Fourier transform of the Gaussian therefore gives
\begin{equation}\label{eq:early-heat-comparison}
 \frac{q^{-m}\partial_x^m\mathsf P_tU(x)}{a_0(x)}
 =\ee^{-s/2}\sin\!\left(\vartheta_0(x)+\frac{m\pi}{2}\right)+o(1),
 \qquad 0\le m\le4 .
\end{equation}
The uniform errors for $m=0,1$ locate each root to within $o(q^{-1})$
of its initial position. Indeed, at distances $\gamma/q$ to either
side of an initial root the function has opposite signs and
its derivative has constant sign between them, for $\gamma\downarrow0$
sufficiently slowly. This holds throughout $[0,a]$, so the continued
root is the one in that interval. Its absolute slope at $a$ satisfies
\begin{equation}
 s_j^u(a)=q a_0(r_j(0))\ee^{-S/2}(1+o(1)).
\end{equation}
Since the initial gap lengths are
$(\pi+o(1))/q$ and the relative amplitude oscillation across a gap
is $o(1)$, \eqref{eq:early-heat-comparison} gives
\eqref{eq:lobe-length} and \eqref{eq:lobe-sine} at time $a$.

Suppose now that $S\to\infty$. The root equation will require only
the leading attenuation exponent, uniformly on $a/2\le t\le a$.
Choose $\kappa\to\infty$ with
\begin{equation}
 \kappa\le\min\{R_q^{1/4},\varepsilon^{-1/4},S^{1/8}\}.
\end{equation}
For $a/2\le t\le a$, put $r=\kappa\sqrt t$ and $D=2rq\sqrt t$.
We shall use Gaussian windows of widths $r$ and $2r$, centered at any
$z$ in the middle half of $W$. For $b_0>0$ write
\begin{align}
 G_{b_0}(x)&=\exp(-x^2/(2b_0^2)),\\
 w_{b_0}(x)&=G_{\sqrt{b_0^2+t}}(x)U(z+x).
\end{align}
For the two chosen widths, completing the Gaussian square with
$\lambda_{b_0}=1+t/b_0^2$ gives
\begin{equation}\label{h:weighted-completion}
 G_{b_0}(x)(\mathsf P_tU)(z+x)=\sqrt{\lambda_{b_0}}\,(\mathsf P_{\lambda_{b_0} t}w_{b_0})(\lambda_{b_0} x).
\end{equation}
The dilation on the right cancels its prefactor in the $L^2$ norm.

We first record the size and frequency of the initial data in these windows.
For $z+x\in W$, Eqs.~\eqref{h:restart-data} and
\eqref{eq:restart-wave-data} give
\begin{equation}
 \sum_{m=0}^2q^{-m}|U^{(m)}(z+x)|
 \le C a_0(z)\ee^{\varepsilon q|x|}.
\end{equation}
Squaring and completing the Gaussian square gives
\begin{equation}\label{eq:restart-function-norm}
 \sum_{m=0}^2q^{-m}\big\|G_{\sqrt{4r^2+t}}U^{(m)}(z+\cdot)\big\|_2
 \le Ca_0(z)\sqrt r\,\ee^{C\varepsilon^2 q^2r^2}+o(a_0(z)\sqrt r).
\end{equation}
Indeed, \eqref{eq:restart-polynomial-envelope} bounds the contribution
of the complement of $W$ to the squared norm in
\eqref{eq:restart-function-norm} by
\begin{equation}
 Cq^C\exp\!\left(-\frac{cR_q^2q^2}{\kappa^2}\right)
 =o(a_0(z)^2r).
\end{equation}
Here we used $a_0(z)\ge\ee^{-Cq^2}$, $r\ge q^{-1}$, and
$R_q^2/\kappa^2\to\infty$.
The exponent in \eqref{eq:restart-function-norm} is $o(S)$.

We next estimate the quotient in \eqref{h:heat-lower} by integration by parts.
Put $G=G_{\sqrt{r^2+t}}$, so $w_r(x)=G(x)U(z+x)$. On $|x|\le D$,
\eqref{eq:restart-wave-data} and $|G'|/(qG)\le2/\kappa$ give
\begin{align}
 |U''(z+x)+q^2U(z+x)|&\le C\varepsilon q^2a_0(z+x),\label{eq:restart-helmholtz-error}\\
 w_r(x)^2+q^{-2}w_r'(x)^2&=(1+o(1))G(x)^2a_0(z+x)^2.
 \label{eq:restart-weighted-pair}
\end{align}
Integrating \eqref{eq:restart-weighted-pair} over $[-r,r]$ and using
\eqref{h:restart-data} gives
\begin{equation}\label{eq:restart-pair-lower}
 \|w_r\|_2^2+q^{-2}\|w_r'\|_2^2
 \ge c a_0(z)^2r\ee^{-2\varepsilon qr}.
\end{equation}
For the exterior terms, the Gaussian weights satisfy
\begin{equation}
 G(x)+q^{-1}|G'(x)|
 \le C\ee^{-cD^2/r^2}G_{\sqrt{4r^2+t}}(x),\qquad |x|\ge D.
\end{equation}
Consequently \eqref{eq:restart-function-norm} bounds each weighted norm
$q^{-m}\|GU^{(m)}(z+\cdot)\|_2$ for $0\le m\le2$ and
$q^{-1}\|G'U(z+\cdot)\|_2$, restricted to $|x|\ge D$, by
\begin{equation}
 a_0(z)\sqrt r\exp(-cS+o(S)).
\end{equation}
The squares of these bounds are negligible relative to
\eqref{eq:restart-pair-lower}, since $\varepsilon qr=o(S)$.
The boundary terms vanish by \eqref{eq:restart-polynomial-envelope},
so integration by parts gives
\begin{align}
 \|w_r'\|_2^2-q^2\|w_r\|_2^2
 &=-\int_\R G(x)^2U(z+x)[U''(z+x)+q^2U(z+x)]\dd x\nonumber\\
 &\quad+\int_\R G'(x)^2U(z+x)^2\dd x
 \label{eq:restart-weighted-identity}\\
 &=o\bigl(q^2\|w_r\|_2^2+\|w_r'\|_2^2\bigr).
 \label{eq:restart-weighted-balance}
\end{align}
On $[-D,D]$, Eq.~\eqref{eq:restart-weighted-balance} follows from
\eqref{eq:restart-helmholtz-error}, \eqref{eq:restart-weighted-pair},
and $|G'|/(qG)\le2/\kappa$. It follows that
\begin{align}
 \frac{\|w_r'\|_2^2}{\|w_r\|_2^2}&=(1+o(1))q^2,\\
 \|w_r\|_2&\ge c a_0(z)\sqrt r\,\ee^{-\varepsilon qr}.
\end{align}
Using \eqref{h:heat-lower} in \eqref{h:weighted-completion} with $b_0=r$
now gives
\begin{equation}\label{eq:restart-lower-attenuation}
 \|G_r(\mathsf P_tU)(z+\cdot)\|_2
 \ge a_0(z)\sqrt r\exp(-tq^2/2-o(S)),
\end{equation}
since $\lambda_r\to1$ and $\varepsilon qr=o(S)$.

For the pointwise upper bound, dilation in \eqref{h:weighted-completion}
changes the prescribed half-cell frequency to $q/\lambda_r$. Use complete
cells from a block of radius comparable to $R_q q$ in
\eqref{h:heat-upper}. At time $\lambda_rt$ its exponent is
\begin{equation}
 -\frac{tq^2}{2\lambda_r}=-\frac{tq^2}{2}+o(S),
\end{equation}
since $\lambda_r\to1$.
Eq.~\eqref{eq:restart-function-norm} bounds
$t^{-1/4}\|w_r\|_2$ by $a_0(z)\sqrt\kappa\exp(o(S))$.
Evaluating \eqref{h:weighted-completion} at its real center, where the
Gaussian factor equals one, therefore gives
\begin{equation}\label{eq:restart-pointwise-attenuation}
 |\mathsf P_tU(z)|\le a_0(z)\exp(-tq^2/2+o(S)).
\end{equation}

To pass from the norm to a specified lobe $I_j(t)$ in the inner eighth of
$W$, choose $z=r_j(t)-2D$ and $I=[z-D,z+D]$. The scale relation
\begin{equation}
 D=O(\kappa tq)=o(R_q q)
\end{equation}
puts this interval to the left of the lobe within the middle half of $W$.
The two Gaussian windows satisfy
\begin{equation}
 \frac{G_r(x)}{G_{2r}(x)}
 \le\exp\!\left(-\frac{3D^2}{8r^2}\right)
 =\exp\!\left(-\frac{3tq^2}{2}\right),\qquad |x|\ge D.
\end{equation} Gaussian convolution is an
$L^2$ contraction, so \eqref{h:weighted-completion} with $b_0=2r$ and
\eqref{eq:restart-function-norm} give
\begin{equation}
 \|\mathbf1_{\{|x|\ge D\}}G_r(\mathsf P_tU)(z+\cdot)\|_2
 \le\ee^{-3tq^2/2}\|w_{2r}\|_2
 \le a_0(z)\sqrt r\exp(-3tq^2/2+o(S)).
\end{equation}
This is negligible relative to \eqref{eq:restart-lower-attenuation}.
Let $U_j(t)$ be the maximum of $|\mathsf P_tU|$ on the target lobe.
At most $C(1+qD)$ lobes meet $I$, and each precedes the target lobe.
By \eqref{f:nesting}, each of their areas is at most the target area,
which is bounded by $CU_j(t)/q$. Moreover,
\eqref{h:restart-data} bounds the oscillation of $\log a_0$ on $I$
by $o(S)$, because
\begin{equation}
 \varepsilon qD=O(\varepsilon\kappa S)=o(S).
\end{equation}
Thus
\eqref{eq:restart-pointwise-attenuation} gives
\begin{align}
 \int_I|\mathsf P_tU(x)|^2\dd x
 &\le\frac{C(1+qD)}q\,U_j(t)\sup_I|\mathsf P_tU|\\
 &\le\frac{C(1+qD)}q\,U_j(t)a_0(z)\exp(-tq^2/2+o(S)).
 \label{eq:restart-lobe-norm-upper}
\end{align}
The exterior norm is negligible and $G_r^2\le1$ on $I$. Comparing
\eqref{eq:restart-lower-attenuation} with
\eqref{eq:restart-lobe-norm-upper} therefore gives
\begin{align}
 U_j(t)&\ge\frac{cqr}{1+qD}\,a_0(z)\exp(-tq^2/2-o(S))\\
       &\ge a_0(r_j(0))\exp(-tq^2/2-o(S)).
       \label{eq:restart-lobe-maximum-lower}
\end{align}
For \eqref{eq:restart-lobe-maximum-lower}, the prefactor satisfies
\begin{equation}
 \frac{qr}{1+qD}\ge\frac{c}{\sqrt S},
\end{equation}
and trapping together with \eqref{h:restart-data} gives
\begin{equation}
 |\log a_0(z)-\log a_0(r_j(0))|
 \le C\varepsilon q(D+q^{-1})=o(S).
\end{equation}
Combining \eqref{eq:restart-pointwise-attenuation} with
\eqref{eq:restart-lobe-maximum-lower}, choose $\eta\to0$ so that the
uniform attenuation errors satisfy
\begin{equation}\label{h:individual-attenuation}
 \left|\log\frac{U_j(t)}{a_0(r_j(0))}+\frac{tq^2}{2}\right|\le\eta S,
 \qquad a/2\le t\le a.
\end{equation}
Let $h=\pi/q$. To estimate the factor in the root equation use the
uniform errors $\eta$ and $\varepsilon$ just obtained. Set
\begin{equation}
 \rho=\eta+\varepsilon+S^{-1/2}
\end{equation}
and take a symmetric factor block centered at the reference half-cell,
using the integers
\begin{align}
 N&=\lfloor S\rfloor,\\
 m&=\lfloor S\sqrt{\rho}\rfloor.
\end{align}
Then $m\to\infty$ and $m/N\to0$. Since $S=aq^2$ and $a\le1$,
the full factor block has radius $O(q)$ and lies inside $W$ for
sufficiently large $q$. The smaller window used in Lemma~\ref{h:affinity}
has radius
\begin{equation}
 mh=O(aq\sqrt{\rho})=o(q).
\end{equation}
The selected cell indices stay fixed as $t$ varies over $[a/2,a]$.

We verify the assumptions on the lobe maxima in
Lemma~\ref{h:affinity}. In \eqref{h:individual-attenuation} the term
$-tq^2/2$ is common to all lobes. The values of
$\log a_0(r_i(0))$ for $|i|\le4m$ differ by at most $C\varepsilon m$
by the bound on $(\log a_0)'$. Thus the logarithms of the lobe
maxima have oscillation at most $C(\eta S+\varepsilon m)$.
This verifies the oscillation assumption of Lemma~\ref{h:affinity} with
\begin{equation}
 E=C(1+\eta S+\varepsilon m),\qquad a/2\le t\le a.
\end{equation}

Let $Q_t$ denote the quotient of $\mathsf P_tU$ by the block polynomial
in \eqref{h:factorization}, so $B(t,x)=\log|Q_t(x)|$ on the block. Put
\begin{equation}\label{eq:restart-background-curvature}
 K=\frac Ca,
\end{equation}
where $C>0$ is an absolute constant chosen below.
For $a/2\le t\le a$ and $|x-\bar r_0|\le5mh$, we claim
\begin{equation}\label{eq:block-quotient-vertical}
 |Q_t(x+\ii y)|\le |Q_t(x)|\,\ee^{K y^2/2},\qquad y\in\R.
\end{equation}
Indeed, \eqref{eq:whole-quotient-vertical} controls the quotient by all
real zeros. Restoring an omitted zero $r$ multiplies its vertical
modulus ratio by $(1+y^2/|x-r|^2)^{1/2}$. For omitted cells within
$8q$ of $\bar r_0$, trapping gives $|x-r_j|\ge ch|j|$ for $|j|>N$,
so their squared reciprocal distances satisfy
\begin{equation}
 \sum_{\substack{|j|>N\\|r_j-\bar r_0|\le8q}}|x-r_j|^{-2}
 \le\frac{C}{h^2N}\le\frac Ca.
\end{equation}
The last inequality uses $h=\pi/q$ and $N=\lfloor aq^2\rfloor$.
For the other zeros, use \eqref{h:root-tail} with center $\bar r_0$
and radius $8q$. By \eqref{eq:outer-window-relative-radius} and
$R_q\le M/16$, we have
\begin{equation}
 R_q q=o\bigl(\min\{x_0,A-x_0\}\bigr).
\end{equation}
Thus $\bar r_0\ge2A^{1/3}$ eventually, $1+d(\bar r_0)\asymp q^3$,
and $mh=o(q)$. Hence each exterior zero satisfies
\begin{equation}
 |x-r|\ge\frac78|r-\bar r_0|,
\end{equation}
and their squared reciprocal distances sum to at most $C\le C/a$.
The factor in \eqref{eq:whole-quotient-vertical} is bounded by
$\exp(Cy^2/a)$ because $t\ge a/2$ and $x\ge1$.
Combining these bounds with $\log(1+s)\le s$ proves
\eqref{eq:block-quotient-vertical} for an absolute constant $C$.
Expanding its logarithm at $y=0$ gives $B_{xx}(t,x)\ge-K$.
The definitions of $E$, $\rho$, $m$, $N$, and $K$ give
\begin{equation}
 \frac{1+E+\log(2N)+\varepsilon N}{m}
       +\frac mN+Kh^2m
 \le C\left(\sqrt{\rho}+
         \frac{1+\log(2S)}{S\sqrt{\rho}}\right)\longrightarrow0.
\end{equation}
Here $S\sqrt{\rho}\ge S^{3/4}$, so the second term also vanishes.
Lemma~\ref{h:affinity} now applies.
Hence
\begin{equation}\label{eq:root-force-small}
 h\sup_{\substack{a/2\le t\le a\\ |x-\bar r_0|\le mh}}
       |B_x(t,x)|\longrightarrow0 .
\end{equation}
This verifies \eqref{eq:rigidity-force-assumption} for every fixed
number of neighboring cells. Proposition~\ref{h:root-grid} gives
\eqref{eq:rigidity-spacing} and~\eqref{eq:rigidity-speed} for all
such cells, uniformly over admissible reference sequences.

We identify the field at time $a$ near the selected root $r_0$. Write
$F=\mathsf P_aU$ and let $P$ be the product in \eqref{h:factorization}.
The numbers $\xi_j=(r_j-r_0)/h$ tend to $j$ for fixed $j$, by
\eqref{eq:rigidity-spacing}. Normalize the remaining entire factor by
\begin{equation}
 H(z)=\frac{(F/P)(r_0+hz)}{(F/P)(r_0)}.
\end{equation}
The quotient $F/P$ has a constant real sign on the block, so
$H(s)>0$ there. Since $\log|(F/P)(x)|=B(a,x)$,
\eqref{eq:root-force-small} and $H(0)=1$ give $H(s)=1+o(1)$ uniformly
on bounded real intervals. By \eqref{eq:block-quotient-vertical},
applied at $x=r_0+hs$ and imaginary displacement $hy$,
\begin{equation}
 |H(s+\ii y)|\le |H(s)|\,\ee^{Kh^2y^2/2}=1+o(1)
\end{equation}
uniformly for bounded $s,y$, since $Kh^2\to0$.
The Cauchy integral formula and the circular mean identity, using $H(0)=1$, give
\begin{align}
 \sup_{|z|\le R}|H(z)-1|^2
 &\le\frac{4}{2\pi}\int_0^{2\pi}|H(2R\ee^{\ii\theta})-1|^2\dd\theta\\
 &=4\left\{\frac{1}{2\pi}\int_0^{2\pi}|H(2R\ee^{\ii\theta})|^2\dd\theta-1\right\}
 \longrightarrow0.
\end{align}
Thus $H\to1$ uniformly on each compact disk.

By differentiating $F=(F/P)P$ at the simple root $r_0$ we have the
exact identity
\begin{equation}\label{eq:local-heat-zero-product}
 \frac{F(r_0+hz)}{hF'(r_0)}=zH(z)\prod_{0<|j|\le N}(1-z/\xi_j).
\end{equation}
The possible linear term in this product vanishes in the limit. Indeed,
\eqref{h:root-equation} at $r_0$ gives
\begin{equation}
 \sum_{0<|j|\le N}\xi_j^{-1}=h\{r_0'(a)+B_x(a,r_0)\}=o(1)
\end{equation}
by \eqref{eq:rigidity-speed} and \eqref{eq:root-force-small}.
Thus multiplying every factor by $\exp(z/\xi_j)$ changes the whole
product by $1+o(1)$ on each compact disk. Trapping gives
$|\xi_j|\ge c(|j|-1)$ for $|j|\ge2$. On $|z|\le R$, the logarithms
of the modified factors with $|j|$ sufficiently large are therefore
bounded in modulus by $C_R/j^2$, using the series for $\log(1-w)+w$.
The tails are uniformly summable, and every fixed pair of factors with
indices $j,-j$ tends to $1-z^2/j^2$. Euler's sine product now gives
\begin{equation}\label{eq:heat-sine-product-limit}
 \frac{F(r_0+hz)}{hF'(r_0)}\longrightarrow z\prod_{j=1}^{\infty}(1-z^2/j^2)
 =\frac{\sin(\pi z)}{\pi}.
\end{equation}
Uniform convergence on compact disks gives convergence of the first
four derivatives there by the Cauchy integral formula. Taking
$z=\ell_0 y/h$ and using $\ell_0/h\to1$ proves \eqref{eq:lobe-sine}
for every sequence with $S\to\infty$. The bounded-$S$ argument then
gives the claimed uniformity on each fixed slow window.

We finish by verifying the initial conditions at both starting times.
At the first-stage start $b=\tau$, \eqref{eq:first-harmonic} at an
ordinary root gives $\sin\vartheta_A=o(1)$. The slope $u_x$ there has the sign of
$-\cos\vartheta_A$. By Proposition~\ref{f:roots}, this slope is positive at
the minimum in the left half of a gap and negative at the maximum in the
right half. Since the source phase increases by $\pi$ on
each half-cell, either root is within $o(q^{-1})$ of its half-cell's
right endpoint. In particular, the minimum $r$ in the gap starting at $x_i$
satisfies, in absolute heat time,
\begin{equation}\label{eq:initial-half-cell-minimum}
 q_i[r(\tau)-x_i]=\pi+o(1).
\end{equation}
The derivative estimate in \eqref{eq:first-harmonic} gives, for either
type of root in the elapsed clock of this proof,
\begin{equation}\label{eq:initial-ordinary-root-slope}
 s_j^u(0)=2q^2\ee^{-T_q/2}(1+o(1)).
\end{equation}
Interpolation of the nodal phases and
logarithmic slopes gives \eqref{h:restart-data} and
\eqref{eq:restart-wave-data}. Also $T_q=o(q^2)$, so
$a_0\ge\ee^{-Cq^2}$ throughout the required window. At the end of
the first stage the lobe maxima satisfy \eqref{h:individual-attenuation},
since $(1-\tau)q^2\to\infty$. By the closed-lobe approximation
\eqref{eq:lobe-sine} and \eqref{eq:lobe-length}, each nodal slope
divided by $q$ equals the adjacent lobe maximum times $1+o(1)$.
Its value is therefore at least $\ee^{-Cq^2}$ with a common $C$.
These estimates hold on slowly increasing windows by diagonal selection.

At the join, \eqref{eq:joined-derivative-ratio} preserves all roots
and divides every nodal slope by $f(r_j)$.
By \eqref{h:flat-join}, subtracting the nodal values $v(r_j)$ from
the logarithmic amplitudes changes their interpolation derivative by at
most $\sup|v'|=O(\ee^{-cq^2})$. The closed-lobe approximation on the
first trace gives the required initial derivative estimates on the
second trace by the product rule and \eqref{h:flat-join}.
This verifies \eqref{h:restart-data}, \eqref{eq:restart-wave-data}
and the amplitude lower bound at $1+$. The one-stage conclusion
therefore holds through time two, including both join traces. Finally
\eqref{eq:lobe-sine} evaluated at the two endpoints gives
\eqref{eq:lobe-slopes}. Combining its first two derivative estimates
with the identity
\begin{equation}
 \sin^2(\pi y)+\cos^2(\pi y)=1
\end{equation}
gives \eqref{eq:lobe-numerator} and
\begin{equation}
 u_x^2+q^2u^2=(1+o(1))(s_j^u)^2.
\end{equation}
Dividing gives \eqref{eq:lobe-phase-ratio}.

\section{Proof of Lemma~\ref{h:half-turn}}\label{app:half-turn}
Fix $R>0$ and work on $[x_0-Rq,x_0+Rq]$, using the estimates on
$[x_0-(R+2)q,x_0+(R+2)q]$ whenever a neighboring gap or lobe is needed.
These intervals lie in $(0,A)$ for sufficiently large $A$.
All estimates below are uniform on the smaller interval. Time integrals
are the sum of the integrals over the two heat stages.

For $x\in[x_i,x_{i+1}]$, let $r(t)$ be the ordinary minimum in
the left half of this gap. Proposition~\ref{f:roots} gives $r(2)=x_i$
and makes $r$ nonincreasing. Since $u_x(t,r(t))>0$, the field
$u_{\mathrm c}$ at this root is purely imaginary with negative imaginary
part. Its lifted argument is therefore constant along the root on each
stage. It also agrees across the join, because \eqref{h:complex-join}
multiplies the field there by the positive factor $1/f(r)$.
Eqs.~\eqref{eq:field-phase-space} and~\eqref{eq:lobe-phase-ratio} give
$\theta_x=q(1+o(1))$ uniformly on the gap. Since its length is $O(q^{-1})$,
integration from
$r(t)$ to $x$ at times $t$ and $\tau$ yields
\begin{equation}\label{eq:halfturn-gap-transfer}
 \theta(t,x)-\theta(\tau,x)=q\,[r(\tau)-r(t)]+o(1).
\end{equation}
The initial position in \eqref{eq:initial-half-cell-minimum}, the terminal
position $r(2)=x_i$, and $q_i/q\to1$ from \eqref{h:source-window}
now give \eqref{eq:half-turn} by taking $t=2$ in \eqref{eq:halfturn-gap-transfer}.

To control the variation between these two times, write
$b=\partial_xv_u$. By \eqref{eq:lobe-sine} and
\eqref{eq:lobe-numerator}, $b=o(q)$ uniformly up to the roots.
Indeed, the leading sine terms cancel on the right of
\begin{equation}
 2n_ub=u_xu_{xx}-uu_{xxx}.
\end{equation}
At each root \eqref{eq:root-velocity} gives
\begin{equation}\label{eq:phase-drift-boundary}
 b(t,r_j(t))=\frac{u_{xx}(t,r_j(t))}{2u_x(t,r_j(t))}=-r_j'(t)\ge0 .
\end{equation}

We compare $-b$ directly with a bounded supersolution. On an open lobe,
put $p=u_x/u$ and
\begin{equation}
 \omega=-p_x=\frac{n_u}{u^2}\ge c_0q^2,
\end{equation}
where the bound follows from \eqref{eq:lobe-sine} and
\eqref{eq:lobe-numerator}. Define
\begin{equation}
 \mathsf E=\partial_t-\frac12\partial_{xx}-(2b-p)\partial_x.
\end{equation}
The heat equation gives
\begin{equation}
 p_t=\frac12p_{xx}+pp_x.
\end{equation}
Differentiating in $x$ and using $\omega=-p_x$ gives
\begin{equation}\label{eq:phase-omega-equation}
 \omega_t=\frac12\omega_{xx}+p\omega_x-\omega^2.
\end{equation}
Put $\gamma=(\log\omega)_x$. Since $n_u=u^2\omega$ and
$v_u=\frac12\log n_u$, we have $b=p+\gamma/2$.
Thus the drift in $\mathsf E$ is $p+\gamma$. The equations for
$p$ and $\omega$ give
\begin{align}
 \mathsf E p&=\omega\gamma,\\
 \mathsf E(\log\omega)&=-\omega-\frac12\gamma^2.
       \label{eq:phase-log-omega}
\end{align}
Differentiating the second identity and accounting for the derivative
of the drift yields
\begin{equation}
 \mathsf E\gamma
 =\partial_x\{\mathsf E(\log\omega)\}+(p+\gamma)_x\gamma
 =-2\omega\gamma.
\end{equation}
It follows that
\begin{equation}\label{eq:phase-drift-equation}
 \mathsf E b=\mathsf E p+\frac12\mathsf E\gamma=0.
\end{equation}
Apply the chain rule to $\omega^{-1}=\exp(-\log\omega)$.
Using \eqref{eq:phase-log-omega} gives
\begin{equation}\label{eq:phase-reciprocal-drift}
 \mathsf E(\omega^{-1})
 =-\frac{1}{\omega}\mathsf E(\log\omega)-\frac{\gamma^2}{2\omega}=1.
\end{equation}
On a stage starting at $t_0$, choose $\varepsilon_q>0$ tending to zero with
$-b(t_0,x)\le\varepsilon_q q$ throughout the enlarged window.
Fix $0<c<(1+c_0^{-1})^{-1}$ and set
\begin{equation}
 B(t,x)=\varepsilon_q q\ee^{-cq^2(t-t_0)}
             \left(1+\frac{q^2}{\omega(t,x)}\right).
\end{equation}
Eq.~\eqref{eq:phase-reciprocal-drift} gives
\begin{equation}\label{eq:phase-barrier-supersolution}
 \mathsf E B=\varepsilon_q q^3\ee^{-cq^2(t-t_0)}
             \left[1-c\left(1+\frac{q^2}{\omega}\right)\right]\ge0.
\end{equation}
Initially $-b\le B$. At either moving root, $\omega^{-1}\to0$ and
\eqref{eq:phase-drift-boundary} gives $-b-B<0$.
The comparison is continuous on the closed lobe, so it is negative in
an interior neighborhood of each boundary. On the remaining truncated
lobe the drift is bounded, and the maximum principle applied to
\eqref{eq:phase-drift-equation} and \eqref{eq:phase-barrier-supersolution}
gives $-b\le B$. Since $\omega\ge c_0q^2$, it follows that
\begin{equation}
 (-b(t,x))_+\le C\varepsilon_q q\ee^{-cq^2(t-t_0)}.
\end{equation}
Integrating on the two stages, with $t_0=\tau$ and $t_0=1+$ respectively,
yields
\begin{equation}\label{eq:reverse-phase-travel}
 \int_\tau^2\sup_{|x-x_0|\le Rq}(-b(t,x))_+\dd t
 \le C\varepsilon_q q\int_0^\infty\ee^{-cq^2t}\dd t=o(q^{-1}).
\end{equation}

Finally, \eqref{eq:field-phase-time} gives $\theta_t=b\theta_x$, with
$\theta_x/q=1+o(1)$ uniformly. Thus \eqref{eq:reverse-phase-travel} implies
\begin{equation}\label{eq:phase-negative-variation}
 \int_\tau^2(\theta_t)_-\dd t=o(1).
\end{equation}
Integrating on the two stages and using \eqref{eq:half-turn} and
\eqref{eq:phase-join-jump}, we obtain
\begin{align}
 \int_\tau^2(\theta_t)_+\dd t
 &=\theta(2,x)-\theta(\tau,x)-[\theta(1+,x)-\theta(1-,x)]+o(1)\\
 &=\pi+o(1).
\end{align}
Since $\theta_x/q\to1$ uniformly, the positive part of $qb$ has the same
integral limit. Its negative part tends to zero by
\eqref{eq:reverse-phase-travel}, proving \eqref{eq:half-turn-variation}.

\section{Proof of Lemma~\ref{h:action}}\label{app:nodal-action}
On a moving lobe $I_j(t)$, define its positive sine mode and the
corresponding weighted integral by
\begin{align}
 \varphi_j(t,x)&=\sin\bigl(k_j(t)(x-r_j(t))\bigr),
                    \label{eq:projection-sine-mode}\\
 c_j^{\mathrm p}(t)&=\int_{I_j(t)}|u(t,x)|\varphi_j(t,x)\dd x .
                    \label{eq:projection-coefficient}
\end{align}
After division by $s_j^u/k_j$ and rescaling the lobe to $[0,\pi]$,
the function $|u|$ converges uniformly to $\sin z$ by \eqref{eq:lobe-sine}. Its integrals
against $\sin z$ and $1$ therefore stay between fixed positive constants.
Since $k_j\asymp q$, we obtain
\begin{equation}\label{eq:projection-slope-conversion}
 c_j^{\mathrm p}\asymp\int_{I_j}|u|\dd x\asymp\frac{s_j^u}{q^2}.
\end{equation}
The comparison constants below are absolute for sufficiently large $A$
on each fixed enlarged window.

On each heat stage, $|u|$ solves the heat equation in $I_j(t)$.
Both $|u|$ and $\varphi_j$ vanish at the endpoints. Differentiating
\eqref{eq:projection-coefficient} and integrating twice by parts therefore give
\begin{equation}\label{h:scalar-action}
 (\log c_j^{\mathrm p})'+\frac{k_j^2}{2}
 =\frac{1}{c_j^{\mathrm p}}
   \int_{I_j}|u|\partial_t\varphi_j\dd x .
\end{equation}
Since $k_j=\pi/\ell_j$ and $\ell_j\asymp q^{-1}$, differentiation of
\eqref{eq:projection-sine-mode} gives
\begin{equation}
 \|\partial_t\varphi_j\|_{L^\infty(I_j)}
 \le Cq(|r_j'|+|r_{j+1}'|).
\end{equation}
Each root moves monotonically within its assigned half-cell and is
continuous at the join. Its displacement $d_{r,j}=r_j-y_j$ thus satisfies
\begin{equation}\label{eq:root-displacement}
 \sup_{\tau\le t\le2}|d_{r,j}(t)|
 +\int_\tau^2|d_{r,j}'(t)|\dd t\le2h_j\le C/q .
\end{equation}
Together with \eqref{eq:projection-slope-conversion}, these bounds show
that the absolute right-hand side of \eqref{h:scalar-action} has time
integral at most $C$. At the join, the ratio
$c_j^{\mathrm p}(1+)/c_j^{\mathrm p}(1-)$ is a weighted average of
$\ee^{-v}$, so \eqref{h:flat-join} bounds its logarithm by
$C\ee^{-cq^2}$. Integrating \eqref{h:scalar-action}, including this jump
when crossed, and using \eqref{eq:projection-slope-conversion} yield
\begin{equation}\label{eq:projection-integrated-action}
 \log\frac{s_j^u(T)}{s_j^u(\tau)}
 =-\frac12\int_\tau^T k_j(t)^2\dd t+O(1).
\end{equation}

The initial slope was computed in \eqref{eq:initial-ordinary-root-slope},
with $T_q=\tau q^2$. At subsequent times, Eqs.~\eqref{eq:lobe-numerator}
and~\eqref{eq:lobe-phase-ratio} give
\begin{equation}\label{eq:complex-field-nodal-size}
 |u_{\mathrm c}(t,x)|=(1+o(1))s_j^u(t)/q,\qquad x\in\overline{I_j(t)} .
\end{equation}
The fixed half-cell $[y_j,y_{j+1}]$ lies in the closures of the
two lobes adjoining $r_j$ taken together. Their slopes have ratio
$1+o(1)$ by \eqref{eq:lobe-slopes}. Hence, on this entire half-cell,
\eqref{eq:normalized-field-log-modulus} and \eqref{eq:projection-integrated-action} give
\begin{align}
 v_q(s,T)&=\log\frac{s_j^u(T)}{2q^2}+\frac{Tq^2}{2}+o(1)
               \label{eq:normalized-field-nodal-log}\\
 &=\frac12\int_\tau^T(q^2-k_j(t)^2)\dd t+O(1).
               \label{h:nodal-action}
\end{align}
In particular, applying the same formula from both sides at their
common endpoint $y_j$ yields
\begin{equation}\label{eq:adjacent-frequency-primitive}
 \sup_{j,\,\tau\le T\le2}
 \left|\int_\tau^T(k_j^2-k_{j-1}^2)\dd t\right|\le C.
\end{equation}

It remains to replace the moving frequency by the fixed frequency in
the block integral. Define the length difference by
\begin{equation}
 \Delta_j(t)=\ell_j(t)-h_j=d_{r,j+1}(t)-d_{r,j}(t).
\end{equation}
For the block $I=[y_a,y_{b+1}]$, summation by parts gives
\begin{equation}\label{eq:block-summation-by-parts}
 \sum_{j=a}^b\Delta_j z_j=d_{r,b+1}z_b-d_{r,a}z_a
 -\sum_{j=a+1}^b d_{r,j}(z_j-z_{j-1}).
\end{equation}
With $z_j=\bar k_j^2$, the two end terms are $O(q)$.
Eq.~\eqref{eq:root-displacement} and the gap ordering
\eqref{eq:gap-order} bound the remaining sum by
\begin{equation}
 \left|\sum_{j=a+1}^b d_{r,j}(\bar k_j^2-\bar k_{j-1}^2)\right|
 \le\frac{C}{q}(\bar k_a^2-\bar k_b^2)=O(q).
\end{equation}
With $z_j=k_j^2$, the end terms are again $O(q)$. For each remaining
term, integrate by parts in time against the primitive in
\eqref{eq:adjacent-frequency-primitive}. The primitive and $d_{r,j}$
are continuous at the join, so no boundary term occurs there.
Eq.~\eqref{eq:root-displacement} gives
\begin{equation}
 \left|\int_\tau^T d_{r,j}(k_j^2-k_{j-1}^2)\dd t\right|
 \le C\left(\sup_{\tau\le t\le T}|d_{r,j}(t)|
          +\int_\tau^T|d_{r,j}'(t)|\dd t\right)\le\frac{C}{q}.
\end{equation}
Since $|I|=q|J|\le2q$ and $h_j\asymp q^{-1}$, the block contains
$O(q^2)$ half-cells. Summing \eqref{eq:block-summation-by-parts}
and integrating in time therefore give
\begin{align}
 \left|\int_\tau^T\sum_{j=a}^b\Delta_j\bar k_j^2\dd t\right|&\le Cq,\\
 \left|\int_\tau^T\sum_{j=a}^b\Delta_j k_j^2\dd t\right|&\le Cq.
\end{align}

Finally $k_j\ell_j=\bar k_jh_j=\pi$ implies
\begin{equation}
 h_j(k_j^2-\bar k_j^2)=-\Delta_j(k_j^2+k_j\bar k_j).
\end{equation}
Since $\Delta_j(\bar k_j-k_j)\ge0$, this gives
\begin{equation}\label{eq:fixed-moving-frequency-squeeze}
 -\Delta_j(k_j^2+\bar k_j^2)
 \le h_j(k_j^2-\bar k_j^2)\le-2\Delta_j k_j^2 .
\end{equation}
Summing and integrating the two bounds therefore gives
\begin{equation}\label{h:gap-action}
 \left|\int_\tau^T\sum_{j=a}^bh_j(k_j^2-\bar k_j^2)\dd t\right|
 \le Cq.
\end{equation}
Each fixed half-cell has scaled length $h_j/q$ and source frequency
$\bar k_j$. Integrating \eqref{h:nodal-action} over $J$ contributes
an error at most $C|J|\le2C$. Eq.~\eqref{h:gap-action}, divided by $q$,
bounds the correction to the source frequency by $C$ and proves
\eqref{h:stopped-action}.

\section{Proof of Proposition~\ref{h:frequency-bound}}
\label{app:frequency-field}
We obtain the frequency bound from spatial averages of the attenuation
identity. Monotonicity of the source frequency turns these averages
into a pointwise bound. Throughout the proof, the slow interval is
enlarged by a fixed amount whenever a neighboring block is needed.
All errors are uniform on each such interval and on both heat stages,
with both join traces retained.
Define the time average of the logarithmic modulus by
\begin{equation}\label{eq:time-averaged-log-modulus}
 \overline v_q(s)=\frac{1}{2-\tau}\int_\tau^2 v_q(s,t)\dd t.
\end{equation}
By \eqref{eq:lobe-phase-ratio} and the definitions of $v_u$ and $v_q$,
\begin{equation}\label{eq:field-log-modulus-comparison}
 v_q(s,t)=v_u(t,x_0+qs)-\log(2q^2)+\frac{tq^2}{2}+o(1)
\end{equation}
uniformly on every fixed box. Subtract this identity at zero from its
value at $s$, integrate $\partial_xv_u$ in space, and average in time.
Interchanging the two integrals and applying
\eqref{eq:half-turn-variation} give, for each fixed $R$,
\begin{equation}\label{h:integrated-log}
 \overline v_q(s)-\overline v_q(0)=\frac{\pi s}{2-\tau}+o_R(1),
 \qquad |s|\le R .
\end{equation}

Next integrate \eqref{h:stopped-action} with respect to $T$ and
divide by $2-\tau$. For every complete scaled block $J$ of length
between one and two, this gives
\begin{equation}\label{h:averaged-action}
 \left|\int_J\left[\overline v_q(s)+\frac{2-\tau}{4}
       \bigl(q_A(x_0+qs)^2-q^2\bigr)\right]\dd s\right|
 \le C.
\end{equation}
Fix $|s|\le R$. Choose one complete block to its left and another
to its right, both of scaled length between one and two and within
distance three of $s$. Such blocks exist in a fixed enlarged window
because the scaled half-cell lengths are $O(q^{-2})$.
By \eqref{h:integrated-log}, the average of $\overline v_q$ on either block
differs from $\overline v_q(0)+\pi s/(2-\tau)$ by $O(1)+o_R(1)$, with an
absolute constant because the block lies within distance three of $s$.
The value $q_A(x_0+qs)^2$ lies between its averages on the two blocks by
monotonicity, including its right-hand value at a mass point. Applying
\eqref{h:averaged-action} to both blocks and dividing by their lengths gives
\begin{equation}
 \left|\overline v_q(0)+\frac{\pi s}{2-\tau}+\frac{2-\tau}{4}
              \bigl(q_A(x_0+qs)^2-q^2\bigr)\right|\le C+o_R(1).
\end{equation}
At $s=0$, we have $q_A(x_0)=q$, so the preceding inequality bounds
$|\overline v_q(0)|$ by an absolute constant. Rearranging it then gives
\begin{equation}
 \left|q_A(x_0+qs)^2-q^2+\frac{4\pi s}{(2-\tau)^2}\right|
 \le C+o_R(1),\qquad |s|\le R.
\end{equation}
For fixed $R$, replacing the coefficient of $s$ by $\pi$ changes the
left-hand side by $o_R(1)$, because $\tau\to0$. This proves
\eqref{eq:window-frequency-growth} with an absolute $C$ after increasing
the threshold for $A$.

\section*{Statement on AI Assistance}
The idea of applying heat flow to this problem arose from the author's
study of work on the evolution of Fisher information under heat flow.
AI-generated arguments supplied the initial derivation of the lower bound
on support cardinality and formed the basis for the subsequent results
and proofs. The author takes responsibility for the final manuscript and its mathematical claims.

\bibliographystyle{IEEEtran}
\bibliography{paper_I_references}
\end{document}